\documentclass[10pt,a4paper]{article}
\usepackage[a4paper,centering,scale=.75]{geometry}
\usepackage[T1]{fontenc}
\usepackage{amsmath,amsthm,mathtools,newpxtext,newpxmath,euscript}
\usepackage{microtype,xcolor,tikz,booktabs,caption,enumitem,needspace}
\usetikzlibrary{arrows.meta,calc,positioning}
\usepackage{tikz-cd}
\definecolor{ink}{HTML}{152B40}
\definecolor{sea}{HTML}{00645F}
\definecolor{hmLineGreen}{HTML}{1F4E79}
\definecolor{hmLineMidBlue}{HTML}{577C9E}
\definecolor{hmLineLightBlue}{HTML}{8FAAC2}
\definecolor{mist}{HTML}{E8F4F0}
\definecolor{muted}{HTML}{41566B}
\definecolor{line}{HTML}{AAC5C2}
\usepackage[colorlinks,linkcolor=red!50!black,citecolor=green!50!black,urlcolor=blue!75!black,pdfencoding=auto,psdextra]{hyperref}
\hypersetup{pdfauthor={Rongge Xu},pdftitle={Microscopic–Macroscopic Correspondence for Higher Morita Theory},pdfsubject={Junctions, exterior operations and relative tensor products on marked lattices}}
\usepackage{bookmark}
\bookmarksetup{depth=3}
\theoremstyle{definition}
\newtheorem*{central}{Correspondence theorem}
\newtheorem{prp}{Proposition}[section]
\newtheorem{lem}[prp]{Lemma}
\newtheorem{cor}[prp]{Corollary}
\newtheorem{dfn}[prp]{Definition}
\newcommand{\CC}{\EuScript C}
\newcommand{\fZ}{\mathfrak{Z}}
\newcommand{\CS}{\EuScript S}
\newcommand{\hindAux}[4]{\vcenter{\hbox{$#1 #2$}}#3\vcenter{\hbox{$#1 #4$}}}
\newcommand{\hind}[3]{\mathchoice{\hindAux{\scriptstyle}{#1}{#2}{#3}}{\hindAux{\scriptstyle}{#1}{#2}{#3}}{\hindAux{\scriptscriptstyle}{#1}{#2}{#3}}{\hindAux{\scriptscriptstyle}{#1}{#2}{#3}}}
\newcommand{\vind}[3]{\overset{#1}{\underset{#3}{#2}}}
\DeclareRobustCommand{\otc}[1]{\mathbin{\vcenter{\hbox{\tikz{
  \node[draw,circle,line width=.42pt,inner sep=.6pt,minimum size=11pt]
   {$\scriptscriptstyle #1$};}}}}}
\DeclareRobustCommand{\vfus}[3]{\mathord{\vcenter{\offinterlineskip
 \halign{\hfil$\textstyle##$\hfil\cr #1\cr\noalign{\kern1.2pt}#2\cr
 \noalign{\kern1.2pt}#3\cr}}}}
\newcommand{\Jcat}{\hind{A_1}{\vind{B_1}{\CC}{B_2}}{A_2}}
\newcommand{\Hcat}{\hind{A_1}{\CC}{A_2}}
\newcommand{\profile}[4]{\hind{#1}{\vind{#2}{\CC}{#3}}{#4}}
\newcommand{\TT}{\mathcal T}
\newcommand{\LL}{\mathcal O}
\newcommand{\Tot}{\mathcal D}
\newcommand{\DD}{\mathsf D}
\newcommand{\PP}{\mathsf P}
\newcommand{\FF}{\mathsf F}
\newcommand{\RR}{\mathsf R}
\newcommand{\ki}{\boldsymbol i}
\newcommand{\kj}{\boldsymbol j}
\newcommand{\ot}{\otimes}
\newcommand{\one}{\mathbf1}
\newcommand{\im}{\operatorname{im}}
\newcommand{\End}{\operatorname{End}}
\newcommand{\Hom}{\operatorname{Hom}}
\newcommand{\Irr}{\operatorname{Irr}}
\newcommand{\Mat}{\operatorname{Mat}}
\newcommand{\tr}{\operatorname{tr}}
\newcommand{\Tr}{\operatorname{Tr}}
\newcommand{\field}{\mathbb C}
\newcommand{\Mod}{\operatorname{Mod}}
\newcommand{\step}[1]{\par\smallskip\noindent\emph{#1.}\enspace\ignorespaces}
\newcommand{\figstart}{\par\medskip\noindent\begin{minipage}{\linewidth}\centering}
\newcommand{\figend}{\end{minipage}\par\medskip}
\tikzset{every picture/.style={line cap=round,line join=round,>=Stealth,font=\small},wall/.style={draw=ink,line width=1.3pt},gridline/.style={draw=muted,line width=.65pt},upper/.style={draw=sea,line width=1pt},lower/.style={draw=hmLineMidBlue,line width=1pt},port/.style={rectangle,draw=ink,line width=.8pt,fill=white,inner sep=3pt}}
\setlist[enumerate]{leftmargin=1.85em,label=\textup{(\roman*)},itemsep=3pt,topsep=3pt,parsep=0pt}
\newcommand{\HH}{\mathcal H}
\newcommand{\Hz}{\mathcal H_0}
\newcommand{\id}{\mathrm{id}}
\newcommand{\Mrt}{\EuScript{M}\mathrm{rt}}
\newcommand{\M}{\Mrt_{E_2}^{\mathrm{sep}}}
\newcommand{\Mic}{\mathrm{Mic}}
\newtheorem{thm}[prp]{Theorem}
\newtheorem*{mainthm}{Reconstruction theorem}
\colorlet{fog}{mist}
\newcommand{\CB}{\EuScript B}
\newcommand{\CN}{\EuScript N}
\newcommand{\CD}{\EuScript D}
\newcommand{\W}{\mathcal W}
\newcommand{\Pairs}{\mathcal P}
\newcommand{\Wh}{\widehat W}
\newcommand{\Ph}{\widehat P}

\newcommand{\rgt}{\mathrel{\triangleright}}
\newcommand{\lft}{\mathrel{\triangleleft}}
\newcommand{\loc}{\mathrm{loc}}
\newcommand{\rel}{\mathrm{rel}}
\newcommand{\T}{\ot_{B_s}}
\newtheorem{expl}[prp]{Example}
\title{Microscopic--Macroscopic Correspondence\\for Higher Morita Theory}
\author{Rongge Xu\thanks{\href{mailto:rongge@tsinghua.edu.cn}{\texttt{rongge@tsinghua.edu.cn}}}\\[4pt]
\normalsize Yau Mathematical Science Center, Tsinghua University, Beijing, China}
\date{}
\makeatletter
\renewcommand{\@maketitle}{%
  \begin{center}
    {\LARGE \@title\par}
    \vskip 1.15em
    {\large\begin{tabular}[t]{c}\@author\end{tabular}\par}
  \end{center}}
\renewcommand*\l@subsection{\@dottedtocline{2}{1.5em}{2.8em}}
\makeatother
\begin{document}
\pdfbookmark[0]{Microscopic--Macroscopic Correspondence for Higher Morita Theory}{title}
\maketitle

\begin{abstract}
We realize and reconstruct separable $2$-Morita theory using a commuting-projector string-net Hamiltonian for regions, domain walls and point defects.
For prescribed condensable regions and separable walls, fillings and operations extending across a regular collar recover the category of bi-bimodules.
The adjoint of the spin inclusion at a cut is the weighted composition $x\ot y\mapsto xW_by$.
Sewing two openings recovers the relative tensor products over a wall algebra and over a condensable algebra.
Comparing two sewings of the same sample determines the positive braided interchange, including its phase.
Realization and reconstruction are inverse up to natural unitary isomorphisms compatible with sewing.

Under a simultaneous tensor presentation hypothesis, three ordered boundary interval algebras and their embeddings determine the fusion category up to unitary monoidal equivalence, without a designated unit projection.
We reconstruct the separable $2$-Morita tricategory from oriented vacuum data supplemented by all modifications passing local projection and deletion tests, all intertwiners and the prescribed completions.

For periodic finite-width strips of commuting projections between unchanged string-net vacua, assume nonzero constrained spaces on finite windows.
The extendible supports reduce to a regular wall after blocking precisely when the folded open-interval dimensions are uniformly bounded.
We give sufficient conditions for quasi-local transport of sewing maps and a quantitative obstruction to lifting a bulk loop to a prescribed gapped boundary.
\end{abstract}

\begingroup
\setcounter{tocdepth}{2}
\pdfbookmark[1]{Contents}{contents}
\tableofcontents
\endgroup
\clearpage

\section{Introduction}\label{sec:main}

Two point defects can fuse by shortening the domain wall segment between them.
If the points lie on parallel walls, one can instead shrink the intervening region.
For four points arranged in a rectangle, the two orders of fusion leave the same exterior.
What identifies the two resulting spaces of states?

We use the separable part of the $2$-Morita tricategory of Xu and Yang \cite[Def.~3.8, Thm.~3.20]{XY}.
A condensable algebra $B$ describes a region, an algebra $A$ with two central actions describes a wall, and a bi-bimodule describes a junction of two walls.
The two fusions are relative tensor products over $A$ and over $B$.
Their interchange is induced by a positive crossing of the two middle factors.
Our problem is to recover these maps from the microscopic constraints, including the choice of crossing.
Even on a one-dimensional space this choice can be detected by comparing two sewings.

For Levin--Wen models \cite{LW}, Kitaev and Kong describe point defects by bimodule functors and fusion along a wall by composition \cite[(34)]{KK}.
Bridgeman and Barter use annular representations to compute defect fusion in both directions and obtain associators from changes of intertwiner bases \cite[Defs.~13--14 and~31]{BB}.
For a fixed bulk, Yue, Wang and Lan describe walls, point defects and their maps by separable algebras, bimodules and intertwiners in the condensation completion.
The braiding induces the interchange \cite[\S II A, (5)--(7)]{YWL}.
For walls given by bimodule categories $\EuScript M,\EuScript N$ over fusion categories $\EuScript U,\EuScript V$, Jia and Tan identify the defect tube representations with $\operatorname{Fun}_{\EuScript U|\EuScript V}(\EuScript M,\EuScript N)^{\mathrm{op}}$, including intertwiners \cite[Prop.~4.7 and Thm.~4.10]{JT}.
Their factorization maps split a defect through a specified intermediate boundary or wall \cite[(3.30), (4.14)--(4.15)]{JT}.

In the absence of walls, Bols and Kj{\ae}r relate interval gluing to the lattice projection and show how Drinfeld insertions on punctured disks extend across a compatible cut \cite[Lemmas~4.12 and~6.7]{BK1}.

Here we cut a common spin system with marked regions, walls and junctions.
We keep the inclusions of constrained Hilbert spaces with all ordered edge labels and multiplicities at each cut.
In bi-bimodule coordinates the adjoint of inclusion on the entire tensor product is
\[
                    x\ot y\longmapsto x W_b y ,
\]
where $x,y$ are composable maps and $W_b$ is a positive invertible weight on the intermediate rim $b$.
Compatibility with extension means that applying an operation before sewing agrees with applying its extension afterwards.
Since $W_by$ ranges over all collar maps, the operation must be postcomposition by an intertwiner.
By substitution, the two orders of fusion on a rectangle give coordinates on the same space of operations.
In clockwise cut order the half-braiding moves the southwest label positively past the northeast label.
This gives the interchange of \cite[(24)]{XY} on the spin spaces.
Multiplying the comparison by a nontrivial phase on a nonzero channel would preserve its range projection but spoil the equality of the two sewings.

\subsection{A junction in the toric code}

In the Higher Morita string-net model a \emph{mark} is an algebraic label attached to a lattice vertex.
Regular marks fill the regions and the wall segments.
At a junction we can first leave a hole and then test which ordinary bimodules can fill it.
The two paths around the hole will impose the two defining equations of a bi-bimodule.
Take $\CC=\fZ(\mathrm{Vec}_{\mathbb Z_2})$.
Write $m^\alpha e^k$ for the simple of grade $k\in\mathbb Z_2$ and character $t\mapsto(-1)^{\alpha t}$.
Thus $\beta_{e,m}=1$ and $\beta_{m,e}=-1$.
Fix
\[
 A_1=A_2=B=\one\oplus e,\qquad B_1,B_2\in\{\one,B\}.
\]
The maps from the upper and lower condensable algebras $B_1,B_2$ into each wall algebra are the unit or the identity.
Scale the group multiplication $m_B$ by $1/\sqrt2$ and the unit $h_B$ by $\sqrt2$.
Leave the junction site empty.
\figstart
\begin{tikzpicture}[x=1cm,y=1cm]
\foreach \t in {0,1}{
\begin{scope}[shift={(7.55*\t,0)}]
\fill[mist](-2.68,.49) rectangle (2.68,1.58);
\fill[hmLineLightBlue!25](-2.68,-.49) rectangle (2.68,-1.58);
\draw[upper](-1.55,0)--(-1.55,1.04)--(1.55,1.04)--(1.55,0);
\draw[lower](-1.55,0)--(-1.55,-1.04)--(1.55,-1.04)--(1.55,0);
\ifnum\t=0
\draw[dashed,muted](-1.55,0)--(1.55,0) (0,-1.04)--(0,1.04);
\draw[ink,densely dashed,fill=white](-.43,-.36) rectangle (.43,.36);
\node[text=muted] at (0,0){\small hole};
\node[text=sea] at (2.17,1.04){$W_u$};
\node[text=hmLineGreen] at (2.17,-1.04){$W_d$};
\else
\draw[gridline](0,-1.04)--(0,1.04);
\draw[wall](-1.55,0)--(1.55,0);
\node[above] at (-.86,0){$X_L$};\node[above] at (.86,0){$X_R$};
\node[port] at (0,0){$J_{\alpha,s}$};
\node[text=sea] at (-.83,.68){$\scriptstyle(-1)^\alpha$};
\fi
\foreach \x in {-1.55,0,1.55}{
\fill[sea] (\x,1.04) circle(2.7pt);\fill[hmLineMidBlue] (\x,-1.04) circle(2.7pt);}
\foreach \x in {-1.55,1.55}{\fill[ink] (\x,0) circle(3.3pt);}
\node at (-2.17,0){$A_1$};\node at (2.17,0){$A_2$};
\node[text=sea] at (-2.17,1.04){$B_1$};\node[text=hmLineGreen] at (-2.17,-1.04){$B_2$};
\end{scope}}
\draw[->,gridline] (3.02,0)--(4.53,0) node[midway,above]{ fill};
\end{tikzpicture}

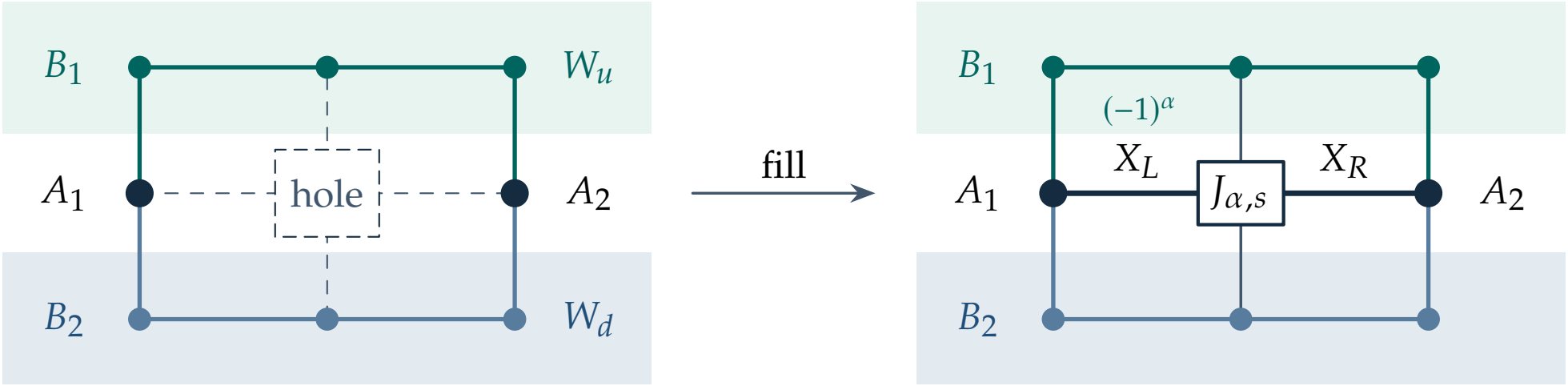
\captionof{figure}{Two paths connect the same wall sites.
Filling the hole creates four faces.
Only the northwest face has the junction at its southeast corner.
Outer half-edges are omitted.}\label{fig:paths}
\figend
Each half-edge carries a bit.
The four bits sum to a grade of the mark ($0$ for $\one$, $0$ or $1$ for $B$).
Match the two halves of each link.
Let $X_l$ flip the matched bit before imposing parity.
Only parity-preserving products act on the spins.

On a regular $B$ bond, $m_B^\dagger h_B=|00\rangle+|11\rangle$ gives two transfers, with $1/\sqrt2$ from each action.
A unit bond acts trivially.
On a regular face both loop labels have equal weight.
The projectors of \S\ref{sec:grid} reduce to
\[
 D_l=\tfrac12(1+X_l)\quad\text{on a regular $B$ bond},\qquad
 P_f=\tfrac12(1+X_{\partial f}),\qquad X_{\partial f}=\prod_{l\in\partial f}X_l .
\]

On the punctured square let $W_u,W_d$ be the products of the four flips along the upper and lower paths in Figure~\ref{fig:paths}.
Each internal vertex sees two flips, and both endpoints are $B$ sites.
Both operators preserve the required parities and commute with the local projectors even after adding an outer layer.
If the adjacent region is labeled by $B$, all four edges carry $B$ bonds, forcing the path eigenvalue to be $+1$.

Before imposing the matching equations, the simple $B$--$B$ bimodules are $J_{\alpha,s}$ with $\alpha,s\in\mathbb Z_2$.
Suppressing the common normalization, their bases satisfy
\[
 |v_k|=m^\alpha e^k,\qquad L_ev_k=v_{k+1},\qquad R_ev_k=(-1)^s v_{k+1}.
\]
Indeed $L_e$ identifies the two components of each orbit and the commuting involution $L_eR_e^{-1}$ splits the remaining multiplicity space into its two characters.

Place the ordinary bimodule $J_{\alpha,s}$ at the center.
Use one bond per edge, taking the upper action from the left and the lower from the right.
The right bond transfers $e$ with sign $(-1)^s$, so the horizontal constraints give $X_L=1$ and $X_R=(-1)^s$.
The face operator moves the southeast mark across its north bit $t$ and reverses this move after the flip.
Only the northwest face has $J_{\alpha,s}$ at that corner.
The flip takes $t$ to $t+1$, so
\[
 2P_{\rm NW}-1=(-1)^{\alpha t}(-1)^{\alpha(t+1)}X_{\partial{\rm NW}}
               =(-1)^\alpha X_{\partial{\rm NW}} .
\]
Multiplying the two face equations on each side cancels the common vertical link, giving
\[
 W_u X_L X_R=(-1)^\alpha,\qquad W_d X_L X_R=1.
\]
Consequently the two path eigenvalues are
\begin{equation}\label{eq:toric}
 W_u=(-1)^{\alpha+s},\qquad W_d=(-1)^s .
\end{equation}
For $J=J_{\alpha,s}$ the upper comparison moves $e$ by $\beta^{-1}_{J,e}$, the lower by $\beta^{-1}_{e,J}$.
For a condensed side the corresponding equation $W=1$ is exactly
\[
 L_e=(-1)^\alpha R_e\quad\text{above},\qquad L_e=R_e\quad\text{below}.
\]
Thus the spin checks themselves impose the two bi-bimodule equations.

To check sufficiency it remains to exhibit a common state for each allowed choice of signs.
With outer bits zero, the only dependencies among the unsigned flips come from faces whose four edges carry $B$ bonds.
Every other face contains an outer horizontal edge on which no other flip acts.
The middle vertical bond above the mark has sign $(-1)^\alpha$ from the north bit of the target, and the one below has sign $(-1)^s$ from the source action, whenever present.
Comparing the northeast face with its four bonds gives $\alpha+s=0$ when $B_1=B$.
The southwest face gives $s=0$ when $B_2=B$.
The northwest and southeast comparisons, when present, are identities.
For consistent signs, averaging the all-zero configuration over the signed flips gives a nonzero state, since no negative identity occurs.
\begin{center}
\renewcommand{\arraystretch}{1.12}\begin{tabular}{@{}ccll@{}}
\toprule
$B_1$&$B_2$&Required path values&Simple bi-bimodules\\
\midrule
$\one$&$\one$&none&$J_{0,0},J_{0,1},J_{1,0},J_{1,1}$\\
$\one$&$B$&$W_d=1$&$J_{0,0}=B,\quad J_{1,0}=Y$\\
$B$&$\one$&$W_u=1$&$J_{0,0},J_{1,1}$\\
$B$&$B$&$W_u=W_d=1$&$J_{0,0}$\\
\bottomrule
\end{tabular}
\end{center}
With only the lower constraint the sectors are $B$ and $Y=m\oplus em$.
The upper path distinguishes them by a minus sign.
Each condensation alone leaves two sectors, but selects a different pair of ordinary bimodules.
Appendix~\ref{app:empty} counts them directly at the empty rim.

\subsection{The correspondence}

Let $\CS$ be a unitary fusion category and $\CC=\fZ(\CS)$ its unitary Drinfeld center.
We write $\bar X$ for the image of $X$ in $\CS$.
The half-braiding moves $\bar X$ to the right past an edge label $i$, and $\beta_{X,Y}$ uses this move with $i=\bar Y$.
Take connected commutative separable algebras $B_1,B_2$ in $\CC$ and separable wall algebras $A_1,A_2:B_1\to B_2$ with the central actions of \S\ref{sec:matches}.
Write $\Jcat$ for the category of $A_1$--$A_2$ bimodules on which the two restrictions from each $B_i$ agree after the prescribed crossing \cite[Def.~3.4, (19)]{XY}.
The upper and lower indices record these equations.
Morphisms are bimodule intertwiners in $\CC$.
The bimodules are \emph{unpointed}, with no chosen map from $\one$.
We use the simultaneous normalizations of Lemma~\ref{lem:dag}.

For a patch $P$ let $\HH(P)$ be its spin Hilbert space and $\Hz(P)$ the common $+1$ eigenspace of its local projectors.
A complete cut $b$ retains every tuple of exposed edge labels and all multiplicity spaces.
Adding a regular layer $bc$ around $P$ gives an isometric inclusion
$\iota_P:\Hz(P\cup bc)\hookrightarrow\Hz(P)\ot\Hz(bc)$ by grouping spins.
Put $\Pi_P=\iota_P\iota_P^\dagger$.
For $P,Q$ with the same exterior we use the operations
\begin{equation}\label{eq:op}
 \LL(P,Q)=\{O:\Hz(P)\to \Hz(Q)\mid \Pi_Q(O\ot1)=(O\ot1)\Pi_P\}.
\end{equation}
This asks that $O$ and its adjoint preserve the constrained spaces on adding the collar.
Let $\DD_M$ be a disk with the given bi-bimodule $M$ at its junction, and $\PP_a$ a patch with an opening at $a$ and regular exterior $ab$.
Set $\TT_a=\LL(\PP_a,\PP_a)$.
The tube algebra acts on fillings by precomposition, hence on the \emph{right}.
We use finite modules with the adjoints of the projection model in \S\ref{sec:rt}.

Use rectangular patches with complete cuts.
For the first product separate two openings by a regular wall segment, and for the second by a strip of the common region.
Repeated cuts must admit a common aligned refinement with a regular collar and a spare layer at each substitution, as specified in \S\ref{sec:ops}.
\pdfbookmark[3]{Correspondence theorem}{theorem}
\begin{central}
For these labels and patches the following statements hold.
\begin{enumerate}
\item \emph{Realization and reconstruction.}
The link, face and bond terms $Q_e,P_f,D_e$ in \eqref{eq:H} are commuting orthogonal projections on at most four spins each.
For a bi-bimodule $M$ and clockwise exterior word $W$, the constrained Hilbert space of $\DD_M$ is unitarily isomorphic to $\Hom_{\CS}(\one,\bar M W)$.
Open regular probes detect the four actions.
The complete rim determines a generator $G_a$ by \eqref{eq:gen}, with
\[
 \TT_a\simeq\End_{\Jcat}(G_a),\qquad
 \Jcat\ \underset{\RR_a}{\overset{\FF_a}{\rightleftarrows}}\ \Mod(\TT_a),
\]\[
 \FF_a(M)=\LL(\PP_a,\DD_M)\simeq\Hom_{\Jcat}(G_a,M).
\]
The identification of algebras is a $*$-isomorphism.
The equivalence with finite right modules identifies $\LL(\DD_M,\DD_N)$ with $\Hom_{\Jcat}(M,N)$ and preserves adjoints.
Buffered measurements give $Z(\TT_a)$, and exact exterior states detect the same simples under the conditions of \S\ref{sec:states}.
\item \emph{Two compositions.}
Let $Q_{a,d}$ have openings $a,d$, and let $\PP_f$ have one opening enclosing the two in the same exterior.
On $\LL(\PP_f,Q_{a,d})$ the two input tube algebras act on the left and the output tube algebra acts on the right.
Tensoring with this bimodule over the two input algebras defines $\star_T$ in \eqref{eq:binary}.
For composable $X,Y$ there is a natural unitary isomorphism
\[
 \FF_a(X)\star_T\FF_d(Y)\simeq\FF_f(X\ot_T Y),\qquad
 T=\begin{cases} A_2&\text{along a wall},\\ B_2&\text{across a region}.\end{cases}
\]
This identification intertwines the exterior actions.
An unbroken wall realizes the regular bi-bimodule, the identity 2-morphism.
Substitution gives the balanced associators and unitors.
For $M,N$ in the top row and $P,Q$ in the bottom row of Figure~\ref{fig:square}, let $A_2,A_5$ be the two intervening walls and $B_2$ the intervening region.
Writing a circled label for the corresponding relative tensor product, the change from columns to rows is the interchange of \cite[Thm.~3.20, (24)]{XY},
\[
 \vfus{M}{\otc{B_2}}{P}\otc{A_{25}}\vfus{N}{\otc{B_2}}{Q}
 \ \xrightarrow{\ \chi\ }\
 \vfus{M\otc{A_2}N}{\otc{B_2}}{P\otc{A_5}Q},
 \qquad A_{25}=\vfus{A_2}{\otc{B_2}}{A_5},
\]
induced by $1_M\ot\beta_{P,N}\ot1_Q$.
These maps obey the rectangular coherence laws of \S\ref{sec:coh}.
\item \emph{Round trips and independence.} Splitting projections defines $\RR_a$.
Both round trips carry natural unitary comparisons satisfying the triangles and respecting extension, substitution and the preceding coherence maps.
The correspondence is invariant under addition of complete regular layers, the framed refinements of \S\ref{sec:disk} and changes of complete rim.
Algebra isomorphisms with transported incidences preserve the linear calculus as in \S\ref{sec:limits}.
\end{enumerate}
\end{central}
Part (ii) recovers two binary functors.
Identifying the output categories with balanced Deligne products is a separate assertion of \cite[Thms.~3.67 and~3.71]{XY} under the hypotheses recalled in \S\ref{sec:limits}.

Each simple bi-bimodule occurs in the complete rim $G_b$ (\S\ref{sec:collar}).
On the summand indexed by the exposed tuple $\kj$ the weight $W_b$ acts by $\kappa_{\kj}$ of \eqref{eq:cap}.
With $x:G_b\to M$, $y:G_c\to G_b$, the sewing formula $xW_by$ and invertibility of $W_b$ force every operation in \eqref{eq:op} to be postcomposition by a unique intertwiner (Proposition~\ref{pr:sew} and Lemma~\ref{lem:ops}).
The same weight occurs for two openings, so substitution compares the two products in a common space (Propositions~\ref{pr:two} and~\ref{pr:sub}).
For $\CS=\mathrm{Vec}_{\mathbb Z_3}$ place charges of grade and character $1$ at the southwest and northeast corners and units elsewhere.
The comparison on this one-dimensional channel is $e^{2\pi i/3}$, whereas reversing the crossing gives its conjugate (\S\ref{sec:coh}).
\subsection{Reconstruction from the vacuum}

When the exterior varies, we can infer the labels from either of two oriented vacuum experiments.
The first records the compressed algebras $I_n$ on $n=1,2,3$ consecutive boundary slots with their ordered, translated embeddings.
Assume they admit a simultaneous tensor presentation $I_n\simeq\End_{\CS}(X^{\ot n})$ with $X$ containing every simple.
Theorem~\ref{thm:threeintervals} recovers $\CS$ up to unitary monoidal equivalence without being given the presentation or a projection for the tensor unit.
The two overlapping copies of $I_2$ in $I_3$ determine the change between fusion bases.
Two slots do not suffice in general.
The second experiment retains uncondensed vacuum disks with complete cuts and the inclusions for aligned sewings, including the four-opening comparison.

For a regular bond projection $P$ on $T\ot T$ we test for a map $b:\one\to T$ such that $P(b\ot1)=P(1\ot b)$ is an isomorphism from $T$ onto $\im P$.
After normalization the adjoint of this isometry gives the multiplication.
Deleting a regular neighbor in the same way gives the action on a wall or a point.
Commutation and the two triangular tests on open patches imply associativity, centrality and the matching equations (\S\ref{sec:tests}).
Rebracketing three walls gives an algebra isomorphism between the two stacks.
To obtain the required point between them, pull back the left action on the target wall along this isomorphism.
Evaluating these graph bi-bimodules supplies the higher comparisons (\S\ref{sec:coherence}).

\Needspace{9\baselineskip}
\pdfbookmark[3]{Reconstruction theorem}{reconstruction}
\begin{mainthm}
Use either oriented vacuum experiment of \S\ref{sec:registers}, with disjoint tensor products and all modifications passing the tests of \S\ref{sec:tests}.
Include all local intertwiners, finite multiplicities, orthogonal splittings, block sums of walls with common endpoints, sums of parallel points including the zero point, and the changes of presentation of \S\ref{sec:coherence}.
Require connected regions and nonzero walls.
Identify maps that agree on all constrained open probes.
Write $\Mic(\CC)$ for this completion and $\CC$ for the recovered braided category.
Let $\M(\CC)$ be the $2$-Morita tricategory \cite[Def.~3.8, Thm.~3.20]{XY} restricted to condensable algebras, nonzero separable wall algebras, unpointed bi-bimodules and their intertwiners.
There is a linear triequivalence, with unitary local comparisons in normalized presentations,
\[
                         \Mic(\CC)\ \simeq\ \M(\CC).
\]
\end{mainthm}

Even an exact vacuum does not specify which modifications are available.
Section~\ref{sec:bounds} gives bounds on representatives and a criterion for smaller collections.
Theorem~\ref{thm:strip} recognizes a regular wall without a prescribed algebra or insertion.
For periodic finite-width strips under the hypotheses of \S\ref{sec:finitewidth}, uniform boundedness of the folded dimensions on open intervals characterizes reduction of the extendible supports to a regular wall after blocking.
This identifies constrained spaces and their inclusions, leaving the full Hamiltonian undetermined.
With all such strips, finite commuting replacements and all folded intertwiners one recovers the hom bicategory at the vacuum (Corollary~\ref{cor:fold}).

Varying the charge absorbed through the walls at a fixed junction recovers the matching centers and their maps to the wall centers (Theorem~\ref{mc:thm:main}).
Section~\ref{sec:doubles} illustrates the two compositions in the toric code and the double of $S_3$.

Transport requires control of the boundary (\S\ref{sec:phase}).
For a layer-exchange loop in a bilayer toric code, any closed lift to the prescribed boundary has minimum gap $\gamma_L=o(L^{-1/3+\epsilon})$ for every $\epsilon>0$ (Theorem~\ref{thm:nolift}).
The boundary interactions in a strip of fixed width may be noncommuting, subject to uniform range and $C^1$ bounds.
Theorem~\ref{thm:simul} gives sufficient conditions for transporting physical sewings by a common quasi-local evolution.

\section{Bi-bimodules and the Higher Morita string-net model}\label{sec:input}
We use the wall and bi-bimodule conventions of \cite[Defs.~3.1--3.4, (19)]{XY}.
Juxtaposition is tensor product, $1$ denotes an identity, $\one$ the tensor unit and $d_i$ the positive spherical dimension of $i\in\CS$.
We suppress associators.
Our realization of the abstract braided category uses
\[
 \gamma_i^X:\bar X i\longrightarrow i\bar X,\qquad
 \beta_{X,Y}=\gamma^X_{\bar Y}.
\]
The Drinfeld center convention in \cite[Def.~2.15 and Prop.~2.40]{XY} takes a half-braiding $i\bar X\to\bar X i$.
Identifying the two conventions by inverting half-braidings reverses the braiding.
We apply the braided definitions of \cite[\S3.1]{XY} directly to $(\CC,\beta)$ with the crossing displayed above.

\subsection{Wall algebras and the two matching equations}\label{sec:matches}
A wall algebra $A:B_1\to B_2$ is a unital $E_1$-algebra with algebra maps $i^A_1:B_1\to A$, $i^A_2:B_2\to A$.
Its upper and lower actions satisfy
\begin{align}
 u_A=m_A(i^A_1\ot1)&=m_A(1\ot i^A_1)\beta^{-1}_{A,B_1},\label{eq:cent}\\
 d_A=m_A(1\ot i^A_2)&=m_A(i^A_2\ot1)\beta^{-1}_{B_2,A}.\label{eq:centd}
\end{align}
For instance, for a multiplicative action $\mu:B\ot A\to A$ restricting to $1_A$ along the unit of $B$, put $i=\mu(1\ot h_A)$.
The product of the two inclusions in this order is the identity on $BA$, so $\mu=m_A(i\ot1)$.
In the other order their product is $\beta_{A,B}$, hence $m_A(1\ot i)=\mu\beta_{A,B}$.
In vector spaces this says $i(b)a=ai(b)$.
For $AB$ the reversed product is $\beta_{B,A}$, giving the second inverse crossing in \eqref{eq:centd}.
For the universal formulation of these actions and the relation to the full center see \cite[Def.~2.13, Prop.~2.39 and Thm.~3.4]{XY}.
Conversely in $m_A(u_A\ot u_A)$ pass the second upper input through the first wall input by \eqref{eq:cent} backwards.
This gives $\beta_{A,B_1}$ in the product on $B_1 A$.
For $m_A(d_A\ot d_A)$ use $m_A(i^A_2\ot1)=d_A\beta_{B_2,A}$, giving the product on $A B_2$.
Associativity gives the mixed law.

For parallel wall algebras set $a_k=i^{A_k}_1$, $b_k=i^{A_k}_2$.
An ordinary bimodule $(M,l_M,r_M)\in\Hcat$ is a bi-bimodule in $\Jcat$ precisely when
\begin{align}
 u^l_M=l_M(a_1\ot1)&=r_M(1\ot a_2)\beta^{-1}_{M,B_1}=u^{r,-}_M
 &&\text{on } B_1 M,\label{eq:upper}\\
 d^r_M=r_M(1\ot b_2)&=l_M(b_1\ot1)\beta^{-1}_{B_2,M}=d^{l,-}_M
 &&\text{on } M B_2.\label{eq:lower}
\end{align}
Write $u_M,d_M$ for the common values.
The equations identify the two restrictions on each side \cite{KMRS}, as in \cite[(19)]{XY}.
All $\CC$-maps intertwining $l,r$ are 3-morphisms, since naturality then preserves $u,d$.
No pointing or further choice of actions is required.

\step{Matching centers}
Fix the ordinary bimodule $M$ and let $s=l,r$ denote the upper and lower sides.
Write $\beta^l_{X,Y}=\beta^{-1}_{Y,X}$ and $\beta^r_{X,Y}=\beta_{X,Y}$.
The one-sided center $Z_1^s(A)$ represents maps $f:X\to A$ satisfying $m_A(f\ot1)=m_A(1\ot f)\beta^s_{X,A}$.
In a modular tensor category, two condensable algebras occur as the left and right centers of an indecomposable separable algebra precisely when their local module categories are braided equivalent \cite[Thm.~1.1]{XY25}.
At a junction, the matching center $S^s(M)=Z_{\rel}^s(A_1,M,A_2)$ represents pairs of one-sided central maps $f_i:X\to A_i$ for which the two paths from $XM$ to $M$ agree.
\[
\begin{tikzcd}[column sep=3em,row sep=1.85em]
 XM \arrow[rr,"{f_1\ot1}"] \arrow[d,"{\beta^s_{X,M}}"'] && A_1M \arrow[d,"{l_M}"] \\
 MX \arrow[r,"{1\ot f_2}"'] & MA_2 \arrow[r,"{r_M}"'] & M
\end{tikzcd}
\]
The matching center is a commutative algebra with projections to the two wall centers \cite[Def.~3.6, Lemmas~3.10 and~4.10]{XY}.
For the prescribed endpoint maps, \eqref{eq:upper} and \eqref{eq:lower} say exactly that $B_1$ and $B_2$ map to the respective matching centers by unique algebra lifts \cite[Thm.~3.11, (20)--(23)]{XY}.
In \S\ref{sec:centers} we realize these paths by absorbing a probe through either adjacent wall.

For the microscopic actions we use $s=u,d$ for the sides denoted by $l,r$ in the center notation.
To treat both paths with inputs on the left, put $(B_u,B_d)=(B_1,B_2)$, $(a_k^u,a_k^d)=(a_k,b_k)$ and
\begin{equation}\label{eq:routes}
 c_X^u=\beta^{-1}_{X,B_1},\quad c_X^d=\beta_{B_2,X},\qquad
 \lambda_s=l_X(a_1^s\ot1),\quad \rho_s=r_X(1\ot a_2^s)c_X^s .
\end{equation}
Thus $(u^l_X,u^{r,-}_X)=(\lambda_u,\rho_u)$ and $(d^{l,-}_X,d^r_X)=(\lambda_d,\rho_d)\beta^{-1}_{B_2,X}$ componentwise.
For a wall algebra $A$ denote its two maps by $a_A^u,a_A^d$.
Both centrality identities read $m_A(a_A^s\ot1)=m_A(1\ot a_A^s)c_A^s$.

Connected means $\dim\Hom(\one,B)=1$, and separability means multiplication has a bimodule section.
Semisimplicity ensures tensoring preserves the coequalizers below.
For these algebras we retain all bi-bimodules and their intertwiners.
Proposition~\ref{th:sharp} relates separability to the commutation of regular quotient projections.

\subsection{Orthogonal balances and matching}\label{sec:balances}
\begin{dfn}[Normalization, {\cite{CHJP}}, \S3.1]\label{df:q}
Use special dagger Frobenius algebras $T$ with $mm^\dagger=1$ and $m^\dagger$ a $T$-bimodule map.
Write $\eta=h_T$ for the unit and put $e_T=m^\dagger\eta$.
Normalized left and right actions $v,w$ are coisometries satisfying
\[
 v^\dagger=(1\ot v)(e_T\ot1),\qquad
 w^\dagger=(w\ot1)(1\ot e_T).
\]
In particular $me_T=\eta$ and $(m\ot1)(1\ot e_T)=(1\ot m)(e_T\ot1)=m^\dagger$.
\end{dfn}

\begin{lem}[Simultaneous normalization, using {\cite{GYZ}}, Thm.~4.13]\label{lem:dag}
For separable algebras one may choose these presentations for the algebras and their ordinary bimodules, transporting the central maps.
Then all the restricted actions above are automatically normalized.
\end{lem}
\begin{proof}
Apply \cite[Defs.~3.3, 4.2 and Thm.~4.13]{GYZ} to the algebras.
The isomorphisms need not be unitary and the incidence maps need not be isometries.
Transport along algebra isomorphisms preserves both centrality identities by naturality.
For normalized modules the cup formulas imply that intertwiners are closed under adjoint.
This includes free bimodules, by the Frobenius law.
Every bimodule splits algebraically from $A_1 X A_2$ by inserting the two separability cups and acting with the inner legs.
The two splittings are compatible by mixed associativity.
The orthogonal range projection of the resulting intertwining idempotent $b$ lies in the same endomorphism algebra by functional calculus on $bb^\dagger$.
Restriction to this range gives both normalized actions simultaneously.

For a route $v=\lambda_s$ or $\rho_s$, give $B_s X$ the $A_1$--$A_2$ actions $(1\ot l)((c^s_{A_1})^{-1}\ot1)$ and $1\ot r$.
The crossed action is coisometric by unitarity and its adjoint has the cup formula by naturality with the cup of $A_1$.
Both routes are natural bimodule maps.
Indeed,
\begin{equation}\label{eq:slide}
 v(1\ot l)=l(1\ot v)(c^s_{A_1}\ot1),\qquad v(1\ot r)=r(v\ot1).
\end{equation}
For $\lambda_s$ use centrality and the mixed law, and for $\rho_s$ move the crossing through the action and use the mixed law and centrality on $A_2$.
Commutativity of $B_s$ gives the converted action law.
Thus $h=vv^\dagger$ is a bimodule map, $hv=v(1\ot h)$, and
\[
 h^2=v(1\ot v)(1\ot v^\dagger)v^\dagger=v(mm^\dagger\ot1)v^\dagger=h.
\]
Unitality makes $h$ invertible, so $h=1$.
Any coisometric action $v$ is the quotient of the free module by a reducing kernel.
Indeed the kernel splits by separability and its orthogonal projection is linear by the preceding argument.
Its complement $v^\dagger v$ is therefore module linear.
Thus $v^\dagger$ identifies the action with a restriction of the free one, giving the cup formula.
This also applies to $d^{l,-}_X,d^r_X$ since conversion is unitary.
\end{proof}

\begin{lem}[Separable balance, {\cite{CHJP}}, Def.~3.18 and Rem.~3.19]\label{lem:bond}
For a normalized right $T$-action $w$ on $X$ and left $T$-action $v$ on $Y$, set
\begin{equation}\label{eq:bond}
 E_T(X,Y)=(w\ot v)(1\ot e_T\ot1)
 =(w\ot1)(1\ot v^\dagger)=(1\ot v)(w^\dagger\ot1).
\end{equation}
This is $q^\dagger q$ for a coisometry $q:XY\to X\ot_T Y$ coequalizing $w\ot1,1\ot v$.
On a regular neighbor it is the action Gram matrix, for instance $E_T(T,Y)=v^\dagger v$.
\end{lem}
\begin{proof}
The last two expressions are adjoints and coincide by the cup formulas.
Moving a multiplier from one leg of $e_T$ to the other proves $E_T(w\ot1)=E_T(1\ot v)$.
Conversely any balanced map $b$ has $b E_T=b$ by moving one leg and using $me_T=\eta$.
Taking $b=E_T$ gives idempotence and the same criterion proves the coequalizer property.
The regular formula follows by the cup identity for $v^\dagger$ and the module law.
\end{proof}

Already for a bimodule section $\sigma$ the tensor $\sigma\eta$ is a separability idempotent.
The same sliding and cancellation prove the balanced quotient before choosing a metric.
Normalization makes the resulting idempotent orthogonal, so $H_T=1-E_T$ penalizes exactly its complement.
For $T=\field[\mathbb Z_2]$ with generator $g$ this reads
\[
 E_T(x\ot y)=\tfrac12(x\ot y+xg\ot gy),\qquad \im E_T\simeq X\ot_T Y .
\]

\begin{prp}[Maximal matching summand]\label{pr:match}
For an ordinary bimodule $X\in\Hcat$, the two operators
\begin{equation}\label{eq:p}
 p_s=\lambda_s(1\ot\rho_s)(e_{B_s}\ot1)=\lambda_s\rho_s^\dagger
\end{equation}
are commuting orthogonal projections in $\End_{\Hcat}(X)$.
Their product selects the largest bi-bimodule summand.
For either directional pair $(v,w)=(u^l_X,u^{r,-}_X)$ or $(d^{l,-}_X,d^r_X)$ one has
\begin{equation}\label{eq:over}
 vw^\dagger=p_s,\qquad (v^\dagger v)(w^\dagger w)=v^\dagger p_s v=(w^\dagger w)(v^\dagger v).
\end{equation}
\end{prp}
\begin{proof}
By \eqref{eq:slide} both routes intertwine the same actions on $B_sX$ from Lemma~\ref{lem:dag}, so $\rho_s^\dagger$ intertwines in the reverse direction.
For a bimodule map $f:X\to Y$, apply naturality of $\rho_s$ to $f^\dagger$ and take adjoints to get $(1\ot f)\rho_{s,X}^\dagger=\rho_{s,Y}^\dagger f$.
Thus $p_s$ is a natural bimodule endomorphism.
Suppress the index.
By associativity and the cup identity,
\[
 \lambda(1\ot p)
 =\lambda(1\ot\rho)\big((m\ot1)(1\ot e)\ot1\big)
 =\lambda(1\ot\rho)\big((1\ot m)(e\ot1)\ot1\big)
 =p\rho=\rho(1\ot p).
\]
Thus the image matches.
On any matching submodule $p$ acts as the identity by $me=\eta$.
This proves maximality and idempotence.
As a product of contractions this idempotent is orthogonal.
Indeed contractivity on $x+ty$ for $x$ in the range, $y$ in the kernel and every scalar $t$ forces $x\perp y$ in each matrix block.
Naturality at the other bimodule projection gives commutation.
The common unitary conversion in $d^{l,-}_X,d^r_X$ cancels.
Since $vw^\dagger=p_s$, the squared norm of $(v^\dagger-w^\dagger)p_s$ vanishes.
Consequently $(v^\dagger v)(w^\dagger w)=v^\dagger p_s w=v^\dagger p_s v$, and taking adjoints gives the other order in \eqref{eq:over}.
\end{proof}

\noindent In particular, $p=p_up_d$ is a natural orthogonal projector on ordinary $A_1$--$A_2$ bimodules.
This category is finite semisimple.
Indeed every object splits from a free object on a finite sum of simples, and the normalized free endomorphism algebras are finite dimensional and dagger closed.
Thus $\Jcat$ consists of whole simple blocks.
A bimodule map to a bi-bimodule factors uniquely through $p$.
We use this factorization to construct the generator associated to a puncture.

\subsection{The lattice Hamiltonian}\label{sec:grid}
Place one spin at each vertex of a finite open square grid and complete missing directions by free half-edges.
Label the regions by condensable algebras and the intervening wall segments by wall algebras $A_j$ with those endpoints.
On a wall row the marks are bi-bimodules $M_j:A_j\Rightarrow A_{j+1}$.
An unbroken segment carries the regular bi-bimodule of its wall algebra.
Inside a region labeled by $B$, the identity 1-morphism and its regular bi-bimodule are both represented by $B$.
Thus a disk with a single junction has wall row $A_1,\ldots,A_1,M,A_2,\ldots,A_2$, with regular $B_1$ above and $B_2$ below.
We impose only constraints supported in the patch.
A hole exposes the incident half-edges without adding a face through the opening.
The zero bi-bimodule denotes a formal zero summand.
It can be represented on nonzero auxiliary spins by a zero local projection, with zero constrained space.
Statements about ground states and gaps above zero presuppose a nonzero constrained space.

\subsubsection{Spins, links and faces}
\begin{dfn}[Marked vertices and sewing, cf.\ {\cite{Kir}}, Lem.~5.3 and \S7, {\cite{CGHP}}, \S3.2]\label{df:spin}
A site carries a fixed mark $X\in\CC$.
With $i_N,i_E,i_S,i_W$ independent outward simple labels in $\CS$, take the Hilbert space
\[
 \mathcal H_v=\bigoplus_{i_N,i_E,i_S,i_W}
 \Hom_{\CS}(\one,\bar X\, i_N i_E i_S i_W),\qquad
 \langle a,b\rangle\,1_{\one}=a^\dagger b,\qquad \HH(P)=\bigotimes_{v\in P}\mathcal H_v.
\]
$Q_e$ selects dual labels at the ends of an internal edge.
On this subspace, sew two disks by cyclically writing their words as $R i$ and $i^* T$ and applying
\begin{equation}\label{eq:sew}
 \bigoplus_i\Hom(\one,Ri)\ot\Hom(\one,i^*T)\longrightarrow\Hom(\one,RT),
 \qquad a\ot b\longmapsto\sqrt{d_i}\,(1_R\ot\operatorname{ev}\ot1_T)(a\ot b).
\end{equation}
Use standard spherical dualities, with evaluation on $i i^*$ here.
An ordinary slot rotates by pivotal cyclicity.
Moving the mark forward across a slot $i$ uses $\gamma_i^X$, and moving it back uses its inverse.
Keep the indicated lifts of these moves, since a full turn of a framed mark need not be trivial.
\end{dfn}

\begin{lem}[Two-site operator]\label{lem:local}
Orient edges east and south.
To apply $f\in\End_{\CC}(XY)$ to the source and target marks, shift them by the following numbers of forward slots before sewing.
\[
 \begin{array}{c|cc|l}
  &\text{source }X &\text{target }Y&\text{positions}\\ \hline
 E&1&0& X\text{ before }E,\quad Y\text{ after }W\\
 S&2&1& X\text{ before }S,\quad Y\text{ after }N
 \end{array}
\]
Cyclically start the sewn word with $\bar X\bar Y$, apply $\bar f$ there and undo the sewing and shifts.
This defines a $*$-representation on $Q_e$.
Extend by zero on $1-Q_e$.
The result commutes with every link check and acts on two spins.
An endomorphism of a single mark acts directly on that site.
\end{lem}
\begin{proof}
The partial trace of an inner product over $R$ gives a scalar on the simple $i$, equal to the original inner product divided by $d_i$.
Cutting the inner product of two sewn vectors this way shows that unequal simple channels are orthogonal and that the squared norm before the factor $\sqrt{d_i}$ is the product of squared norms divided by $d_i$.
Resolving $R^*$ into simples gives completeness.
Thus sewing, cyclic rotation and the specified shifts are unitary.
The operation changes only the common half-edge labels and preserves their match.
It leaves all other labels fixed.
\end{proof}

\begin{dfn}[Filling an ordinary face, cf.\ {\cite{Kir}}, Thm.~3.9, {\cite{CGHP}}, Eq.~(17)]\label{df:face}
Leave a hole inside the face.
On matching perimeter links cut one edge $i$ and sew the remaining perimeter tree.
Move the marks to the outside of the annulus without winding around the hole.
Concretely, before sewing the square, shift only its southeast mark one slot forward across its north leg.
This moves the unique mark in an interior corner out of the face.
The two cut ends are adjacent on the inside.
Bending one end gives the chart
\[
 \bigoplus_i \Hom_{\CS}(i,W i),\qquad
 \langle f,g\rangle=\sum_i\operatorname{tr}_i(f_i^\dagger g_i).
\]
Here $W$ contains the exterior slots and marks, and traces are unnormalized.
With $\mathcal D^2=\sum_i d_i^2$, the face operator is $P_f=F^\dagger F$, extended by zero on a failed perimeter match, where
\begin{equation}\label{eq:fill}
 F(f)=\mathcal D^{-1}\sum_i\sqrt{d_i}\operatorname{ptr}_i(f_i)\ \in\Hom_{\CS}(\one,W),
 \qquad (F^\dagger h)_i=\mathcal D^{-1}\sqrt{d_i}\,(h\ot1_i).
\end{equation}
$\operatorname{ptr}_i$ closes the last strand with the input.
\end{dfn}

\subsubsection{Local commuting projections}
For each eastward edge use Lemma~\ref{lem:local} with the balancing projector $E_A$ for the shared wall algebra, using $r,l$.
For a southward edge use $E_B$ for the intervening condensable algebra, using $d,u$.
Write $D_e$ for the resulting bond projector.
We call the local projectors checks.
For an ordinary bimodule $X$ use $u^l_X,d^r_X$ and impose the two site projectors $p_u,p_d$ to select its maximal bi-bimodule summand.
For bi-bimodule labels the Hamiltonian is
\begin{equation}\label{eq:H}
 H=\sum_e(1-Q_e)+\sum_f(1-P_f)+\sum_e(1-D_e).
\end{equation}
Thus $\Hz(P)=\ker H(P)\subseteq\HH(P)$.
\begin{prp}[Commutation]\label{pr:spin}
The checks in \eqref{eq:H} and the optional site projectors for ordinary bimodules are commuting orthogonal projections on the full spin Hilbert space.
\end{prp}
\begin{proof}
Each check preserves every link sector.
An edge changes only its matched pair and a face changes only matched perimeter labels.
On a joint link sector where any link required by a pair of operators fails, at least one member vanishes there.
On the remaining sectors the two-cut calculation of Lemma~\ref{lem:fill} puts adjacent face contractions on independent pairs, and carries an edge operator and its adjoint through the filling.
Lemma~\ref{lem:wedge} and Proposition~\ref{pr:comm} check all incident edges using the mixed action law and the signs in \eqref{eq:routes}.
These calculations in Appendix~\ref{app:local} impose no vacuum or balance in advance.
\end{proof}
Frustration freeness means $\Hz(P)\ne0$.
Indeed the energy is the sum of squared norms of the rejected components.
With unit coefficients the spectrum is integral.
If the constrained Hilbert space is nonzero, the gap to any positive energy is at least one.
For a fixed exterior word the constrained Hilbert space may vanish.
The proof uses distinct corners and the fact that two different faces of the open grid share at most one edge.

\section{Realization and reconstruction at a junction}\label{sec:junction}
With the junction mark in place we can evaluate a filled rectangle by sewing its rows or its columns.
Removing the mark leaves an opening.
The operations that extend across its collar will recover the category of possible fillings.

\subsection{Sewing a filled rectangle}\label{sec:disk}
A horizontal seam carries the intervening wall algebra.
A vertical seam carries the condensable algebra labeling the intervening region.
To compare the two orders of elimination we need the evaluation maps themselves, including their phases.
We first specify the maps with only $Q,P$ imposed.
Keep the gap immediately before the north slots.
Sew a row west to east, then sew the rows north to south, restoring this gap after every merge.
The mark of a block is the ordered product of its marks.
All exposed slots survive.
With labels fixed on the internal links, the weight multiplying the resulting spherical contraction is
\begin{equation}\label{eq:weight}
 \Tot^{-\#\{\text{ordinary faces}\}}\prod_{e\ {\rm internal}}\sqrt{d_{i_e}} .
\end{equation}
Along an unmarked interval of $r$ links there are $r-1$ intervening faces.
The factor $\Tot^{1-r}\prod_\nu\sqrt{d_{i_\nu}}$ in \eqref{eq:weight} is the one obtained by solving the gluing identity of Bols and Kj{\ae}r \cite[Lemma~4.12, (36)]{BK1} for the projected spin map.

\begin{lem}[Sewing an interval]\label{lem:int}
When two blocks meet along $r\geq1$ links, first reduce those slots to one matched channel $k$ and then sew $k$.
The reduction is the adjoint of the isometry
\begin{equation}\label{eq:refine}
 a\ot b\longmapsto
 \sum_{\boldsymbol x,\,t:k\hookrightarrow x_1\cdots x_r}
 \Tot^{1-r}\sqrt{\frac{\prod_\nu d_{x_\nu}}{d_k}}\,
 ((1\ot t)a)\ot(((t^\dagger)^\vee\ot1)b),
\end{equation}
where $a:\one\to Rk$, $b:\one\to k^*T$ and $t$ runs over orthonormal simple inclusions.
Its range consists precisely of matched links with the $r-1$ intervening faces in the vacuum.
\end{lem}
\begin{proof}
With $N_{\boldsymbol x}^k=\dim\Hom(k,x_1\cdots x_r)$, rigidity and multiplicativity of dimensions imply
\begin{equation}\label{eq:dim}
 \sum_{\boldsymbol x}\big(\prod_\nu d_{x_\nu}\big)N_{\boldsymbol x}^k
 =\Tot^{2r-2}d_k .
\end{equation}
Indeed $[s]\sum_x d_x[x]=d_s\sum_xd_x[x]$ in the fusion ring.
Orthogonality at the two ends now gives an isometry.
For two links, filling the bigon between them contracts both pairs with weight $\sqrt{d_xd_y}/\Tot$ by \eqref{eq:fill}.
Resolve $1_{xy}=\sum_{k,t}tt^\dagger$ and divide by the weight $\sqrt{d_k}$ of the final sewing.
This is exactly the adjoint of \eqref{eq:refine} for $r=2$.
Iterating, all intermediate dimension factors cancel and all intermediate inclusions form a complete basis.
The commuting face projections therefore give the stated range.
This proves \eqref{eq:weight} by joining blocks.
For an adjacent exterior face, evaluating the union before or after the reduction gives the same map by the same cancellation of $\sqrt{d_k}$ and resolution of $1$.
Composing each evaluation with its adjoint in the order $F^\dagger F$ shows that the reduction intertwines the adjacent face projectors on the constrained subspace.
\end{proof}
\subsubsection{Changing the order of sewing}
\figstart
\begin{tikzpicture}[x=1cm,y=1cm]
\fill[mist](-3.88,.79)rectangle(3.88,1.39);
\fill[hmLineLightBlue!25](-3.88,-1.39)rectangle(3.88,-.79);
\foreach \y/\a/\b/\c/\d/\e in {.79/1/M/2/N/3,-.79/4/P/5/Q/6}{
\draw[wall](-3.88,\y)--(3.88,\y);
\foreach \x/\idx in {-3.02/\a,0/\c,3.02/\e}{\node[fill=white] at (\x,\y){$A_{\idx}$};}
\node[port] at (-1.55,\y){$\b$};\node[port] at (1.55,\y){$\d$};}
\node at (0,1.23){$B_1$};\node at (0,0){$B_2$};\node at (0,-1.23){$B_3$};
\draw[gridline,->](4.21,0)--(5.39,0) node[midway,above]{$C$};
\begin{scope}[shift={(6,0)}]
\foreach \x/\entry/\exit in {0/M/M,1/P/N,2/N/P,3/Q/Q}{
\node at (\x,1.06){$\entry$};
\node at (\x,-1.06){$\exit$};}
\draw[gridline,->](0,.72)--(0,-.72);
\draw[gridline,->](3,.72)--(3,-.72);
\draw[lower,->](2,.72) to[out=-90,in=90] (1,-.72);
\draw[upper,->,preaction={draw=white,line width=4.5pt}](1,.72) to[out=-90,in=90] (2,-.72);
\end{scope}
\end{tikzpicture}

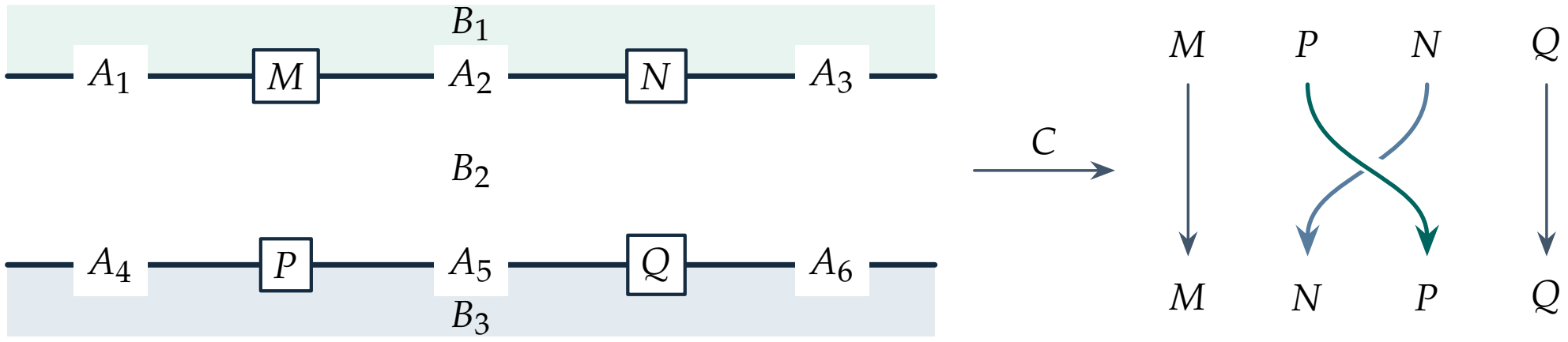
\captionof{figure}{Positive interchange on a rectangle, with $(M,N,P,Q)=(M_1,M_2,M_3,M_4)$ in \cite[Fig.~4, (24)]{XY}.
Stacking across the region labeled by $B_2$ gives wall algebras $A_{ij}=A_i\ot_{B_2}A_j$ for $ij=14,25,36$.
Changing from column to row order crosses $P$ over $N$.}\label{fig:square}
\figend
\begin{lem}[The framed square]\label{lem:square}
For $M,N$ above $P,Q$ the change of disk evaluation from column order to row order is
\begin{equation}\label{eq:shuffle}
 C=1_M\ot\beta_{P,N}\ot1_Q:MPNQ\longrightarrow MNPQ .
\end{equation}
In either order the two tests internal to the first merges act on their own mark pairs.
These statements hold for blocks with bundled exterior slots.
\end{lem}
\begin{proof}
After horizontal sewing the forward shift of the left mark cancels against returning the pair through the left north word.
Only the right mark moves backwards through that word.
For vertical sewing the lower mark moves forward through its north inputs and back with the pair through the upper north and east words.
Sliding through evaluation makes this a backward move through the upper north, east and sewn south words.
These rules follow from the shifts in Lemma~\ref{lem:local}, with no change of lift.

Apply the rules in both orders.
The movements of $Q$ through the south slot of $M$ and the north slot of $P$ cancel at evaluation.
Its remaining backward moves are through the north, east and south of $N$ and the north of $M$ in the restored boundary order.
The move of $N$ through the north of $M$ is common.
The difference for $P$ is passing the east slot $i$ of $M$ or the remaining word $W$ of $N$.
Bend the northeast vertex to $f:i\to\bar N W$.
The inverse hexagon and naturality give
\[
 (1_{\bar N}\ot(\gamma^P_W)^{-1})(f\ot1_{\bar P})
 =(\gamma^P_{\bar N}\ot1_W)(1_{\bar P}\ot f)(\gamma^P_i)^{-1}.
\]
Thus the surviving factor from columns to rows is $\beta_{P,N}$, including its phase.
Both contractions have weight \eqref{eq:weight}.
A coupon on the first sewn pair passes its return slides by naturality.
For longer words the hexagon concatenates these slides and \eqref{eq:refine} resolves the common interval.
Bracketings within a row or a column agree by the same concatenation.
Refining the cuts to a rectangular grid and exchanging adjacent row and column merges therefore compares the evaluations with all coupons present.
\end{proof}

\subsubsection{Relative tensor products and interchange}
For the square abbreviate $A=A_2$, $A'=A_5$, $B=B_2$.
In column order the vertical bond projectors are $E_B(M,P)$ and $E_B(N,Q)$.
By Lemma~\ref{lem:square} the horizontal bond projectors are the row balances conjugated by $C$.
Equivalently the two vertical cups have the following actions in row order, before any balances are imposed.
\begin{equation}\label{eq:rows}
\begin{array}{c|cc}
 & MN & PQ\\ \hline
 \text{west}&(d_M\ot1)(1\ot\beta_{B,N}^{-1})&u_P\ot1\\
 \text{east}&1\ot d_N&(1\ot u_Q)(\beta_{P,B}^{-1}\ot1)
\end{array}
\end{equation}
Indeed moving the western cup across $N$ trades one crossing for the inverse on the other leg by naturality at $e_B$.
Moving the eastern cup across $P$ gives the other inverse.

\step{A square detects matching}
Let $X\in\Hcat$ be an ordinary bimodule.
In the two squares
\[
 \begin{pmatrix}B_1&B_1\\ X&A_2\end{pmatrix},
 \qquad \begin{pmatrix}A_1&X\\ B_2&B_2\end{pmatrix}
\]
use the horizontal quotients $(m_{B_1},r_X)$ and $(l_X,m_{B_2})$.
Use \eqref{eq:rows} with $B=B_1$ and $B=B_2$, respectively.
In the first square, the top actions become regular by commutativity.
The bottom ones descend to $u^l_X$ by the mixed law and $u^{r,-}_X$ by naturality at $r_X$ and upper centrality on $A_2$.
In the second square the bottom actions are regular and the top ones descend to $d^{l,-}_X,d^r_X$ by lower centrality and the mixed law.
The remaining two bond projectors have product $v^\dagger p_s v$ by \eqref{eq:over}.
Since all contractions intertwine $p_s$, the two squares constrain the mark to $\im(p_up_d)$ even with one bond per edge.
An isolated row leaves all of $X$.

\step{Horizontal composition}
Return to Figure~\ref{fig:square}.
Take the horizontal quotients
\[
 p:MN\to M\otc{A_2} N=M\ot_A N,\qquad
 s:PQ\to P\otc{A_5}Q=P\ot_{A'}Q .
\]
The row quotients identify the two columns of actions in the sense that
\begin{align*}
 p(d_M\ot1)(1\ot\beta^{-1}_{B,N})&=p(1\ot d_N),&
 s(u_P\ot1)&=s(1\ot u_Q)(\beta^{-1}_{P,B}\ot1).
\end{align*}
For the first equality transfer the restriction of $r_M$ across the $A$-balance and apply lower matching on $N$.
For the second transfer the restriction of $l_Q$ through $A'$ and use upper matching on $P$.
For $X=M\ot_A N$ the mixed law gives $l_X(1\ot p)=p(l_M\ot1)$ and $r_X(p\ot1)=p(1\ot r_N)$, and similarly below.
Transferring the two endpoint inputs in the same way across the seam and combining the crossings by the hexagons proves the new matches.
The actions are coisometric by precomposition with the coisometric quotient.
Thus either vertical test becomes the single $B$-balance on the row quotients.

\step{Vertical composition}
Take the left column $M\in\Jcat$, $P\in\profile{A_4}{B_2}{B_3}{A_5}$.
The vertical quotients are
\[
 q=q_{MP}:MP\to Z=\vfus{M}{\otc{B_2}}{P}=M\ot_B P,
 \qquad q_{ij}:A_i A_j\to A_{ij}=\vfus{A_i}{\otc{B_2}}{A_j}.
\]
The two actions on $Z\in\profile{A_{14}}{B_1}{B_3}{A_{25}}$ are determined by
\begin{align}
 l_Z(q_{14}\ot q)&=q(l_M\ot l_P)(1\ot\beta_{A_4,M}\ot1),\label{eq:stackl}\\
 r_Z(q\ot q_{25})&=q(r_M\ot r_P)(1\ot\beta_{P,A_2}\ot1).\label{eq:stackr}
\end{align}
For regular inputs the composite wall algebra $T=A_{25}=A\ot_B A'$ with quotient $a:AA'\to T$ has
\begin{equation}\label{eq:wall}
 m_T(a\ot a)=a(m_A\ot m_{A'})(1\ot\beta_{A',A}\ot1),\qquad
 h_T=a(h_A\ot h_{A'}).
\end{equation}
Its incidences are $a(a_A^u\ot h_{A'})$ and $a(h_A\ot a_{A'}^d)$.
Appendix~\ref{app:desc} proves descent, both outer matches and normalization directly.
In particular these are the products of \cite[Props.~3.14 and~3.16]{XY} in the specified presentations.

\begin{prp}[Interchange on the disk]\label{pr:vert}
Let $q_{NQ}:NQ\to Z'=N\ot_B Q$ be the other column quotient and put $K=q_{MP}\ot q_{NQ}$.
After both column balances the product of the horizontal checks is $E_T(Z,Z')$.
Let $q_c,q_r$ be the final coisometries for the column and row decompositions.
The positive crossing $C$ of \eqref{eq:shuffle} descends through the two quotients as follows.
\begin{equation}\label{eq:chi}
\begin{tikzcd}[column sep=3.6em,row sep=2em]
 MPNQ \arrow[r,"{C=1_M\ot\beta_{P,N}\ot1_Q}"] \arrow[d,"{q_c}"'] &
 MNPQ \arrow[d,"{q_r}"] \\
 (M\ot_B P)\ot_T(N\ot_B Q) \arrow[r,"{\chi}"'] &
 (M\ot_A N)\ot_B(P\ot_{A'}Q)
\end{tikzcd}
\end{equation}
The induced map $\chi=q_r Cq_c^\dagger$ is unitary and intertwines both outer wall algebra actions.
\end{prp}
\begin{proof}
By \eqref{eq:identity} in Appendix~\ref{app:desc}, followed by \eqref{eq:stackl}--\eqref{eq:stackr},
\[
 K C^\dagger(E_A\ot E_{A'}) C K^\dagger
 =(r_Z\ot1)(1\ot aa^\dagger\ot1)(1\ot l_{Z'}^\dagger)=E_T(Z,Z').
\]
The product preserves $K^\dagger K$ by the incident-edge identities of Appendix~\ref{app:local}.
These hold on the marks themselves, or can be detected by varying all open exterior labels.
Applying the horizontal calculation as well gives $q_c^\dagger q_c=C^\dagger q_r^\dagger q_r C$.
This proves \eqref{eq:chi} and unitarity.
For the left exterior action move the crossing of the lower left algebra with $M$ through $C$.
By naturality the result crosses that algebra with $M$ and then $N$, exactly the hexagon for $MN$.
On the right the crossing of $Q$ with the upper right algebra similarly extends to $PQ$.
Precompose with the quotient maps to obtain the two intertwining equations, hence both endpoint restrictions.
All maps are central.
\end{proof}

\subsubsection{Strips, disks and open probes}
Sew adjacent rows in pairs down each column and apply $q_{MP}$ on each vertical bond subspace.
The faces in the strip are now bigons.
Remove each by the adjoint in \eqref{eq:refine} and return the mark through the north slots to its gap.
Proposition~\ref{pr:vert} gives the new horizontal bond.
The outer vertical contacts act by $u_M$ and $d_P$ on representatives.
In the transpose construction sew across each row first, move the pair back across the first north word, and use the single balance obtained from \eqref{eq:rows}.
Adjacent vacuum checks are transported by Lemma~\ref{lem:int}.
These maps are isometries on the joint range of the link projectors, bond projectors on the sewn edges and vacuum projectors on the eliminated faces.
At the two ends retain the old slots, or retain all splitting multiplicities when recoupling them.
The construction identifies the product of the parallel projectors.

Now collapse each row of $\DD_M$.
Regular unitors are the actions by Lemma~\ref{lem:bond}, reducing the wall row to $M$ and the adjacent rows to $B_1,B_2$.
Vertical absorption leaves $M$.
Consequently
\begin{equation}\label{eq:disk}
 \Hz(\DD_M;W)\simeq\Hom_{\CS}(\one,\bar M W).
\end{equation}
All exterior slides use $\gamma^M$ by naturality.
For an ordinary bimodule with site projectors first split $p$ on the mark.
Naturality restricts every incident action and adjoint, so the same formula holds with $\im p$.
For $f:M\to N$ the spin map at the marked vertex sends a site tensor $t$ to $(\bar f\ot1)t$.
In \eqref{eq:disk} it acts by the same postcomposition on the exterior word.
The dual of any constituent of $\bar M$, padded by units, gives a nonzero probe when $M\ne0$.

For a regular left neighbor the projector $v^\dagger v$ determines the action $v$ by $(\eta^\dagger\ot1)v^\dagger v=v$, and likewise on the right.
Thus equality of the two corresponding projectors is equivalent to equality of their actions.
Varying the exterior simple labels tests maps faithfully by $\Hom_{\CS}(i,-)$.
Contracting the regular legs shows that a morphism in $\CC$ acting on one mark intertwines the four bonds on all probes exactly when it is a bi-bimodule map.
The converse also uses dagger closure.
For example, trivial bonds alone cannot distinguish central structures on the same underlying object.

\step{Four-fold junctions}
The same square calculation applies when the north and south walls act independently.
In west, north, east and south order take $A_1:B_1\to B_4$, $A_2:B_1\to B_2$, $A_3:B_2\to B_3$, $A_4:B_4\to B_3$.
Write $\bar\beta_{U,V}=\beta^{-1}_{V,U}$ and give $A^{\mathrm{op},-}$ multiplication $m_A\bar\beta_{A,A}$.
On $X$ take left actions $l,u$ of $A_1,A_2^{\mathrm{op},-}$ and right actions $r,d$ of $A_3,A_4^{\mathrm{op},-}$, respectively.
Put $t=u\beta_{X,A_2}$ and $s=d\beta_{A_4,X}$.
Require $(l,r),(u,d),(l,t),(u,r),(s,r),(l,d)$ to be bimodule actions.
Restrict along the incident maps from $B_i$, denoting this by $|_i$.
The remaining conditions for a quadrimodule in $\profile{A_1}{A_2}{A_4}{A_3}$ are the four equations $v_i=w_i$ below \cite[Def.~3.9]{XY}.
\[
 \begin{array}{ccc}
 B_1&A_2^{\mathrm{op},-}&B_2\\[3pt]
 A_1&X&A_3\\[3pt]
 B_4&A_4^{\mathrm{op},-}&B_3
 \end{array}
 \qquad\qquad
 \begin{array}{c|ccc}
 i&\text{input}&v_i&w_i\\ \hline
 1&B_1X&u|_1&l|_1\\
 2&B_2X&u|_2&r|_2\,\bar\beta_{B_2,X}\\
 3&XB_3&d|_3&r|_3\\
 4&XB_4&d|_4&l|_4\,\bar\beta_{X,B_4}
 \end{array}
\]

\begin{prp}[Four matching equations from a regular collar]\label{pr:four}
In $\CC=\fZ(\CS)$ use the displayed disk with homogeneous quadrants, regular actions along each wall and $u_A,d_A$ across it, reading edges east and south.
Assume normalization as in Definition~\ref{df:q}, including the vertical opposites.
For these marks assume the full spin charts of Lemmas~\ref{lem:local}, \ref{lem:fill} and~\ref{lem:wedge} and, before balance, the sewing identities of Lemmas~\ref{lem:int} and~\ref{lem:square} with coupons on the first merged pairs and positive crossing \eqref{eq:shuffle}.
Then \eqref{eq:H} with the two middle vertical balances over $A_2^{\mathrm{op},-},A_4^{\mathrm{op},-}$ selects the largest quadrimodule summand $pX$.
For each exterior $W$ the constrained space is unitarily isomorphic to $\Hom_{\CS}(\one,\overline{pX}W)$.
No site projection is needed to enforce any of the four equations.
\end{prp}
\begin{proof}
For incident bonds the four incoming--outgoing pairs commute by the mixed laws.
For the other two pairs, $(l,t)$ and $(s,r)$ give by naturality
\[
 u(1\ot l)=l(1\ot u)(\beta^{-1}_{A_1,A_2}\ot1),\qquad
 r(d\ot1)=d(r\ot1)(1\ot\beta_{A_4,A_3}).
\]
These crossings move the two legs of the other cup together in the last two charts of Lemma~\ref{lem:wedge}, as in Proposition~\ref{pr:comm}.
Thus all checks commute on the full spin space.

In the vacuum chart let $q$ contract some bonds coisometrically and let $\sigma$ insert the deleted units, so $q\sigma=1$.
Any remaining bond $E$ commutes with $q^\dagger q$ and descends as $qEq^\dagger=qE\sigma$.
Contract the six horizontal bonds by Lemma~\ref{lem:bond}, leaving $A_2^{\mathrm{op},-} X A_4^{\mathrm{op},-}$.
On the unit section the two middle vertical bonds cross only units off their column, giving the Grams of $u,d$ and hence the quotient $d(u\ot1)$ onto $X$.

For this composite $q$, insert units everywhere except at $X$.
The remaining vertical bond $E_i$ in each corner $B_i$ gives $p_i=qE_i\sigma=v_iw_i^\dagger$.
Indeed each end of the $B_i$ cup reaches $X$ through the endpoint inclusion on a regular unit.
Only the northeast and southwest routes cross $X$, giving the two inverse crossings in the table by \eqref{eq:rows}.
Thus the upper cups give $v_i(1\ot w_i)(e_{B_i}\ot1)$ and the lower cups give $v_i(w_i\ot1)(1\ot e_{B_i})$.
The restricted actions satisfy the cup identities by Lemma~\ref{lem:dag} applied on the incident side and naturality under conversion.

Each $p_i$ intertwines all four actions.
Turning both routes by the same unitary crossing preserves $v_iw_i^\dagger$.
For $1,3$ use the left routes $(u|_1,l|_1)$ and $(s|_3,r|_3\beta_{B_3,X})$.
By endpoint centrality and the pair laws both routes commute with $t,r$ and slide past $l,s$ as in \eqref{eq:slide}, with $\bar\beta_{B_1,A_j}$ at $1$ and $\beta_{B_3,A_j}$ at $3$ for $j=1,4$.
For $2$ the right routes $t|_2,r|_2$ commute with $l,s$ and slide through $t,r$ by $\bar\beta_{A_2,B_2},\beta_{A_3,B_2}$ respectively.
For $4$ the left routes $s|_4,l|_4$ commute with $t,r$ and slide through $l,s$ by $\beta_{B_4,A_1},\bar\beta_{B_4,A_4}$ respectively.
Thus both routes intertwine the same actions, giving the claim by dagger closure as in Proposition~\ref{pr:match}.

The $p_i$ are commuting orthogonal projections by descent.
Coisometry gives $p_i(v_i-w_i)(v_i-w_i)^\dagger p_i=0$, hence $p_i v_i=p_i w_i$ and $p=\prod_i p_i$ has all four matches.
Conversely each $p_i$ is the identity on a matching summand.
Since $q$ contracts by the four actions, $pq=q(1\ot p\ot1)$ with $p$ acting at the central site.
Thus the joint bond projection $q^\dagger p q$ already has range in the central site projection, with all exterior slots retained.
\end{proof}

\begin{expl}[The four tests in the toric code]\label{ex:four}
For $\CS=\mathrm{Vec}_{\mathbb Z_2}$ we verify the sewing assumptions of Proposition~\ref{pr:four} directly.
At $m^ae^b$ the slots satisfy $n+e+s+w=b$.
A face flip has sign $(-1)^{a_{\rm SE}}$.
A bond entry on $XY$ of change $m^\alpha e^k$ at both ends flips the common bit by $k$.
Conjugating by the shifts of Lemma~\ref{lem:local} gives exponents $\alpha n_X$ eastward and $\alpha(n_X+e_X+n_Y)+k a'_Y$ southward, with $a'_Y$ the final character.
The change under a face flip is $\alpha$ exactly at a southeast endpoint, canceling the face sign change.
Comparing two incident entries gives zero except for $W,N$ and $E,S$, with differences $\alpha_W k_N$ and $\alpha_S k_E$ canceled by the two crossings above.
All flips preserve link matches.
Horizontal and vertical merges have exponents $a_Y n_X$ and $a_Y(n_X+e_X+s_X)$ from returning to the north gap.
On a square the column and row exponents therefore differ by $a_P b_N$ in \eqref{eq:shuffle}, and flipping its four internal bits changes either exponent by $a_Q$.
The formulas persist under bundling by side totals, so successive exchanges of row and column merges let us evaluate any face or bond first.
At fixed exterior and marks, the parity equations leave precisely the face cycles free when total parity agrees, by elimination along a spanning tree.
The signed sum with weight $2^{-1/2}$ per face thus evaluates the vacuum isometrically, giving $2^{-(r-1)/2}$ on $r$ merged links of fixed total.

For a simultaneous test take $(B_1,B_2,B_3,B_4)=(B_e,B_m,B_e,B_m)$ with $B_x=\one\oplus x$.
We give the unscaled tables.
For a support group $H$ divide products and generator actions by $\sqrt{|H|}$, multiply units by $\sqrt{|H|}$ and transport the inclusions accordingly.
Use basis inclusions into four wall algebras supported on $D=\{1,e,m,me\}$.
On $A_1,A_2$ multiply $m^ae^b$ and $m^ce^d$ with sign $(-1)^{bc}$, and on $A_3,A_4$ use ordinary multiplication, giving \eqref{eq:cent}--\eqref{eq:centd}.
On a basis vector $|a,b,c\rangle$ of label $m^ae^b$, let $X_j,Z_j$ flip bit $j$ and measure its sign, respectively, and take
\[
\begin{array}{c|cccc}
 &l&u&r&d\\ \hline
 e& X_b&X_b&Z_c X_b&Z_c X_b\\
 m& X_a X_c Z_b&X_a&X_a&X_a X_c
\end{array}
\]
The unscaled shifts are unitary, so their adjoints are the inverses with the phases prescribed by the cups.
Turning gives $t_e=Z_aX_b,t_m=X_a,s_e=Z_cX_b,s_m=X_aX_cZ_b$, so the six pairs commute and the four comparisons hold.
With zero exterior bits the four vectors with $b=0$ survive.
Changing any nonempty subset of the signs of $u_e,r_m,r_e,d_m$ preserves the pair laws but reverses exactly the corresponding comparisons.
For each reversed comparison the two generator actions differ by twice a unitary in the unscaled table.
Consequently none of the other fifteen choices admits a state, using only links, faces and bonds.
\end{expl}

\subsection{Collar reduction at an opening}\label{sec:collar}
We now remove the prescribed mark.
The two paths of Figure~\ref{fig:paths} become two projections on a free bimodule.
To derive them we keep the channel around the opening unfilled throughout the reduction.

For comparison, in one orientation the ordinary tube morphism space is
\[
 \bigoplus_{i\in\Irr\CS}\Hom_{\CS}(Xi,iY).
\]
Composition stacks two tubes and decomposes the through label.
The endomorphisms of the sum of the simple objects form the tube algebra.
In $\mathrm{Vec}_{\mathbb Z_2}$ only $X=Y$ contributes for simples, and each diagonal block is $\field[\mathbb Z_2]$.
Thus the algebra is $\field^4$ with the four bulk sectors.
Here $\TT_a$ is defined by the physical extension of a hole with a prescribed exterior.
The exposed slots and incident walls affect its matrix blocks.

A cut surrounds a nonempty rectangle of sites meeting the wall row in a nonempty interval.
Each successive cut leaves at least one full regular layer on all four sides.
Keep the gap before the north slots of a flattened disk.
For a tuple $\ki=(i_1,\ldots,i_r)$ put $i=i_1\cdots i_r$.
The cap's clockwise outward word is $i^*$, with the order reversed under duality.
Outer slots $j^*$ bend to an input $j$.
Tuples are separate even for isomorphic words.
Our trace metric on maps out of $j$ is $\langle f,g\rangle=\tr_j(f^\dagger g)$ with unnormalized spherical trace.

Choose orthonormal bases in $\Hz(ab),\Hz(bc),\Hz(ac)$ from \eqref{eq:H}.
Grouping spins gives the inclusion matrix.
Commuting with all matrix entries of $\iota\iota^\dagger$ in the second factor computes $\TT_a$ by \eqref{eq:op}.
This requires no site or label in the hole.

\subsubsection{The channel before bonds}
Let $I$ be left adjoint to forgetting $\CC\to\CS$.
We use the spherical induction formula \cite[Thm.~8.2]{Kir}
\begin{align}
 \overline{I(i)}&=\bigoplus_{t\in\Irr\CS}t i t^*,&
 \widehat a_t&=\frac{\sqrt{d_t}}{\Tot}
 (1\ot\mathrm{ev}_{tt^*})((\gamma_t^Z)^{-1}\ot1)(1\ot a\ot1),
 \qquad a:i\to\bar Z.\label{eq:mate}
\end{align}
Here $\widehat a:I(i)\to Z$ is the mate and $\mathrm{ev}_{tt^*}$ closes $tt^*$.
The unit $\eta^I_i$ is $\Tot$ times the trivial-summand inclusion, since taking that component of the mate gives $a/\Tot$.

\begin{lem}[Separating cap]\label{lem:cap}
With only $Q,P$ imposed, a collar in a fixed framed order of marks $Y_L,\text{hole},Y_R$ has unitary coordinates
\[
 \Hom_{\CS}(j,\overline{Y_L I(i)Y_R}).
\]
Sewing in a cap with tensor $(a\ot1_{i^*})\mathrm{coev}_i$ and filling the new ordinary faces acts by
\begin{equation}\label{eq:cap}
 f\longmapsto \kappa_{\ki}(1\ot\overline{\widehat a}\ot1) f,\qquad
 \kappa_{\ki}=\Tot^{1-r}\prod_\nu\sqrt{d_{i_\nu}}.
\end{equation}
No bond is imposed on or into this cap.
\end{lem}
\begin{proof}
Peel ordinary faces along a dual tree rooted at the exterior and excluding the opening, parents first.
For each face cut its edge toward the parent, sew the remaining perimeter, contract the cut pair by the face coisometry and undo the tree sewing.
This deletes that pair unitarily on the subspace satisfying the link and face constraints.
The erased edge meets no remaining ordinary face on its other side.
The two-cut proof in Appendix~\ref{app:local} transports all other vacuum checks.
This deletion is used only for $Q,P$.

The connected graph left by this procedure has cycle rank one by Euler's formula.
Cut its cycle at $t$, sew the tree and gather the marks with the specified lifts.
The remaining slots at the opening read $t i t^*$, without a vacuum weight on $t$.
Bending the outer slots gives the trace metric and summing $t$ gives the stated space.

Attaching a disk along $r$ links creates $r$ faces, including the corner faces.
The links and the last cut contribute $(\prod\sqrt{d_{i_\nu}})\sqrt{d_t}$.
The faces contribute $\Tot^{-r}$.
What remains is $t\bar Zt^*$, and returning $Z$ to the gap uses $(\gamma^Z_t)^{-1}$ before closure.
This proves \eqref{eq:cap}.
A one-vertex cap can equally be expanded into a rectangle by the inverse $Q,P$ disk chart with all other marks trivial.

Take $Z=I(i)$, $a=\eta^I_i$.
The result is a nonzero scalar times the identity.
Thus testing by caps separates the entire open space.
In particular, moving the channel forward through a spectator $s$ has to be $\gamma_s^{I(i)}$.
After testing, the two filled diagrams differ by $\gamma_s^Z$, and
$(1_s\ot\widehat a)\gamma_s^{I(i)}=\gamma_s^Z(\widehat a\ot1_s)$.
The unit cap proves uniqueness.
Inverse slides follow by reversal.
This also fixes the comparison with the block charts of \S\ref{sec:disk}.
\end{proof}

\subsubsection{The two paths around the opening}
Give $H_i=A_1 I(i) A_2$ its free $A_1$--$A_2$ bimodule structure.
With $\jmath_i$ an isometric inclusion set
\begin{equation}\label{eq:gen}
 \jmath_i:G_i=\im(p_u^{H_i}p_d^{H_i})\hookrightarrow H_i,\qquad
 G_a=\bigoplus_{\ki\text{ on }a}G_i .
\end{equation}
For $Z\in\Jcat$ write $t_Z:A_1 Z A_2\to Z$ for the commuting two-sided action, and put
\begin{equation}\label{eq:adj}
 \Phi_j^Z:\Hom_{\CS}(j,\bar Z)\xrightarrow{\sim}\Hom_{\Jcat}(G_j,Z),
 \qquad f\longmapsto t_Z(1_{A_1}\ot\widehat f\ot1_{A_2})\jmath_j .
\end{equation}
This is a linear bijection by induction, free bimodule adjunction and factorization through $p$.
For brevity set
$\mathcal K_b(Z)=\bigoplus_{\kj}\Hom_{\CS}(j,\bar Z)$ with trace metric.
The sum of \eqref{eq:adj} over tuples gives $\Phi_b^Z:\mathcal K_b(Z)\simeq\Hom_{\Jcat}(G_b,Z)$.
In general this coordinate does not carry the ordinary matrix trace metric.

\begin{prp}[Collar reduction]\label{pr:collar}
There is a unitary $\Hz(ab)\simeq\mathcal K_b(G_a)$ with blocks
$\Hz(ab)(\ki,\kj)\simeq\Hom_{\CS}(j,\bar G_i)$.
The four exposed actions are those of $G_i$.
\end{prp}
\begin{proof}
Extend the four sides of the excision to the outer cut, forming eight nonempty blocks as in Figure~\ref{fig:collar}.
Internally collapse each by the disk calculation, with its exposed slots intact.
The middle side blocks, even with extra regional rows, become regular $A_1,A_2$.
The other blocks become $B_1$ above and $B_2$ below.
A four-block corner would meet the missing rectangle.
Thus every remaining ordinary face lies on a single interface and Lemma~\ref{lem:int} reduces each such interval.
The remaining graph is the eight-cycle, including for a one-site hole.
\figstart
\begin{tikzpicture}[x=.89cm,y=.73cm]
\begin{scope}
\fill[mist](-2.55,.65) rectangle (2.55,1.92);
\draw[gridline](-2.55,-1.92) rectangle (2.55,1.92);
\foreach \x in {-1,1} {\draw[gridline,dashed](\x,-1.92)--(\x,1.92);}
\foreach \y in {-.65,.65} {\draw[gridline,dashed](-2.55,\y)--(2.55,\y);}
\draw[sea,thick,fill=white](-1,-.65) rectangle (1,.65);
\foreach \x in {-1.77,0,1.77}{\node[text=sea] at (\x,1.3){$B_1$};\node[text=hmLineGreen] at (\x,-1.3){$B_2$};}
\draw[wall](-2.55,0)--(-1,0) (1,0)--(2.55,0);
\node[fill=white] at (-1.77,0){$A_1$};\node[fill=white] at (1.77,0){$A_2$};
\node[text=sea] at (0,0){$a$};
\end{scope}
\draw[->,gridline](2.95,0)--(4.15,0);
\begin{scope}[shift={(6.65,0)}]
\draw[upper](-1.8,0)--(-1.8,1.3)--(1.8,1.3)--(1.8,0);
\draw[lower](-1.8,0)--(-1.8,-1.3)--(1.8,-1.3)--(1.8,0);
\foreach \x in {-1.8,0,1.8}{\node[fill=white,text=sea] at (\x,1.3){$B_1$};\node[fill=white,text=hmLineGreen] at (\x,-1.3){$B_2$};}
\node[fill=white] at (-1.8,0){$A_1$};\node[fill=white] at (1.8,0){$A_2$};
\node at (0,0){$I(i)$};
\end{scope}
\draw[->,gridline](9.05,0)--(10.25,0);
\begin{scope}[shift={(12.45,0)}]
\node[port] at (0,0){$A_1\,I(i)\,A_2$};
\draw[upper,->](-1.25,.03) to[bend left=70] (1.25,.03);
\draw[lower,->](-1.25,-.03) to[bend right=70] (1.25,-.03);
\node[text=sea] at (0,1.48){$p_u$};\node[text=hmLineGreen] at (0,-1.48){$p_d$};
\end{scope}
\end{tikzpicture}

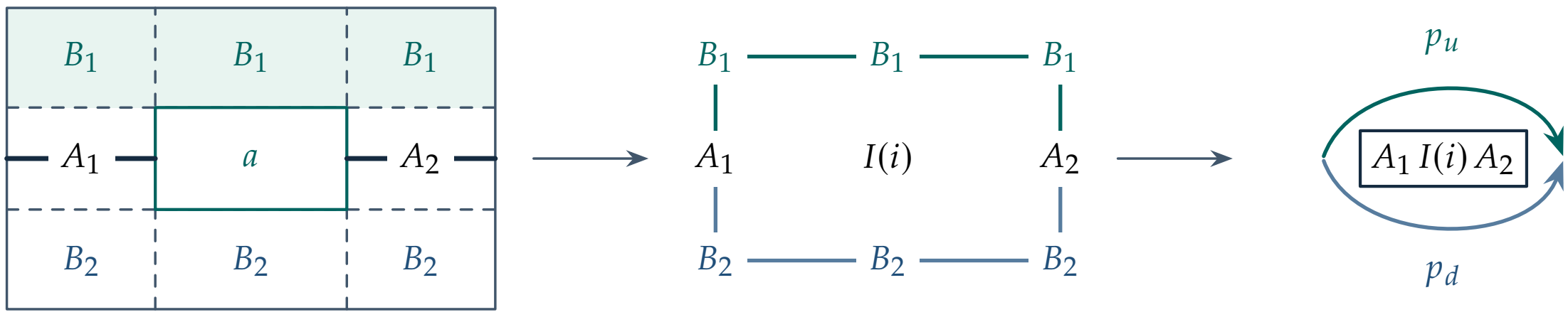
\captionof{figure}{The eight-block reduction.
The induced channel records the unfilled cycle.
Neither path has an edge to the test cap.
After one absorption on each side, the remaining two tests select $G_i$.}\label{fig:collar}
\figend

To compute the surviving bonds, test in the refined disk with an auxiliary cap $Z$.
This transports coupons without deleting a bond or moving through an unfilled face.
Along the upper and lower rows multiply the regular marks.
Products of parallel horizontal projectors give precisely the regular bond by Proposition~\ref{pr:vert}.
At a vertical contact the parallel projectors coincide after row balance by \eqref{eq:rows}.
Write $Y=A_1 Z A_2$.
We are left with $B_1 Y B_2$ in row order.

The two upper contacts on $B_1Y$ have actions $\lambda_u$ and
\[
 (1_{A_1 Z}\ot u_{A_2})(\beta^{-1}_{A_1 Z,B_1}\ot1_{A_2})=\rho_u .
\]
Indeed the second leg travels across the prefix $A_1 Z$ by the east entry of \eqref{eq:rows} applied successively.
Upper centrality on $A_2$ supplies the remaining crossing.
Below, the west entry carries the lower leg backwards through the suffix $Z A_2$, giving
$(d_{A_1}\ot1_{Z A_2})(1_{A_1}\ot\beta_{B_2,Z A_2}^{-1})=\lambda_d\beta_{B_2,Y}^{-1}$.
The eastern contact gives $1_{A_1 Z}\ot d_{A_2}=\rho_d\beta_{B_2,Y}^{-1}$.
These expressions use no action of $Z$.

The four bond projectors have the form $v^\dagger v$ for the respective actions $v$.
Opposite absorptions commute by Corollary~\ref{cor:both}.
For either directional pair $v,w$, absorb the regular input by $v$ and compress the other projector.
The result is
\[
 v(w^\dagger w)v^\dagger=p_s^2=p_s .
\]
Equivalently, with $w_{A_1}^s=m_{A_1}(1\ot a_1^s)$ and $v_{A_2}^s=m_{A_2}(a_2^s\ot1)$, expanding \eqref{eq:p} gives
\[
 p_s^Y=(w_{A_1}^s\ot1_Z\ot v_{A_2}^s)(1_{A_1 B_s}\ot c_Z^s\ot1_{A_2})(1_{A_1}\ot e_{B_s}\ot1_{Z A_2}).
\]
The two cup legs cross $A_1$ together and cancel by centrality and naturality.
This displays the opposite signs of the two paths.

The formulas are natural in $Z$.
Testing with the unit cap of Lemma~\ref{lem:cap} cancels its nonzero scalar and identifies the remaining projectors on $H_i$.
Restriction to their joint range is unitary with the inherited metric.
To test an exposed action, leave a neighboring regular block uncontracted.
At the west or east, multiplication on the outside factor of $A_1 I(i) A_2$ restricts to $G_i$ since $p$ is a bimodule map.
A top or bottom attachment gives the corresponding restriction, independently of its end by matching.
The same statements hold for adjoints by the orthogonal splittings.
This proves the assertion on all exterior slots.
\end{proof}

\subsection{Physical sewing and the adjoint of inclusion}\label{sec:seam}
Cutting a sample into two collars gives an isometry.
We need its adjoint on the entire tensor product, including vectors violating the constraints at the cut.
At a cut $b$ use the same restored gap from either side with dual reversed slots.
Let $W_b$ be the positive invertible operator on $G_b$ equal to $\kappa_{\kj}1$ on its $\kj$ summand.
For a closed rim the last cut contributes $\sqrt{d_t}/\Tot$ to the induction mate \eqref{eq:mate}, leaving the interval factor of \cite[Lemma~4.12]{BK1} in $W_b$.
This weight need not be central in $\End_{\Jcat}(G_b)$.

\begin{prp}[Physical sewing]\label{pr:sew}
Let the inner sample be an open collar with target $Z=G_a$ or a filled disk with target $Z=M$.
In the coordinates $\Hz(P)\simeq\mathcal K_b(Z)$, the adjoint of inclusion into $\Hz(P)\ot \Hz(bc)$ is given in linear coordinates by
\begin{equation}\label{eq:seam}
 \mu_Z=\iota_P^\dagger,\qquad
 \mu_Z(x\ot y)=xW_b y,\qquad
 \Pi_P=\mu_Z^\dagger\mu_Z,
 \quad x:G_b\to Z,\quad y:G_c\to G_b .
\end{equation}
Adjoints use the physical metrics.
The same proof applies to a reduced interior whose ordered collapse agrees with concatenation at the two wall ends and whose exposed actions are those of $Z$.
\end{prp}
\begin{proof}
Define $\widetilde\mu$ by the right-hand formula.
We prove independently that it inverts inclusion on its image and that it is a coisometry.
Together these properties determine the map even on the orthogonal complement of the image.

\step{Evaluation on the constrained Hilbert space}
Expand a vector of $\Hz(P\cup bc)$ in the tensor product $\Hz(P)\ot \Hz(bc)$.
Only equal seam tuples occur by the link tests.
On unequal tuples the proposed product also vanishes by the direct sum in \eqref{eq:gen}.
For an equal tuple take the coordinates $f:j\to\bar Z$, $h:k\to\bar G_j$.
In the open case work at fixed inner tuple $\ki$ with $Z=G_i$.
Attach the induction unit cap there, without any incident bonds.
By Proposition~\ref{pr:collar}, reducing the inner sample in this disk gives $f$ with the scalar $\kappa_{\ki}$.
For an actual filled disk use \eqref{eq:disk} and no scalar.

We can postpone the two wall balances at $b$ while evaluating the seam on this joint range.
To see why no regional bond is lost, start at each intersection of the seam with the wall.
On the adjacent filled square the wall bond and the two bonds internal to the pieces form a tree.
Multiplying on the wall and absorbing the two regional leaves reduces this tree to the same regular wall as the full square, for every exterior word.
The full range is contained in the tree range and has the same dimension by \eqref{eq:disk}, hence the two agree.
Propagate along the seam in both directions, using the preceding seam bond in place of the wall bond.
Within one region the tree reduces to the regular regional label, also at a turn.
Thus after imposing the two wall bonds the other seam bonds are redundant.
This argument only compares constrained ranges.
Sew all matched seam links and fill all ordinary seam faces now.
In the outer free chart the inner disk is a cap for $b$ with tensor $f$.
By \eqref{eq:cap} the ordinary seam contraction gives
\[
 \kappa_{\kj}(1_{A_1}\ot\widehat f\ot1_{A_2})\jmath_j h
 \quad\text{in } A_1 Z A_2 ,
\]
with forgetful bars suppressed.
Naturality of $p$ passes the outer matching projection through this free map.
Each of the $r$ seam links and $r$ faces occurs once.
Combining two slots $x,y$ through $z\hookrightarrow xy$ changes the ratio of the fine and coarse $\kappa$'s by $\Tot^{-1}\sqrt{d_xd_y/d_z}$, exactly \eqref{eq:refine}.

In the open case the terminal word before wall multiplication is $A_1^{\rm out} A_1^{\rm in} I(i) A_2^{\rm in} A_2^{\rm out}$.
Thus the terminal contraction is $t_Z$, the restriction of $m_{A_1}\ot1\ot m_{A_2}$ by bimodule linearity.
For a filled disk it is the two actions on $M$.
In both cases $t_Z^\dagger t_Z$ is the product of the two incident bond projectors by the mixed law and dagger closure.
Its adjoint lands in the bi-bimodule summand of $A_1 Z A_2$ selected by $p$ since it is a bimodule map with source in $\Jcat$.

To compare this order with direct collapse of the larger sample, refine the capped disk along both cuts.
Within every regular row concatenate the ordered products by associativity.
An upper attachment can move past a wall factor by $u_A\beta_{A,B_1}=m_A(1\ot a_A^u)$, a lower one by $d_A\beta_{B_2,A}=m_A(a_A^d\ot1)$.
Repeating moves all attachments to the chosen ends.
Opposite attachments commute and changing the block order uses Lemma~\ref{lem:square}.
Both evaluations therefore give the same ordered products, cap path and weight \eqref{eq:weight}.
No choices of phases remain.
Cancel the common innermost cap scalar if present.
The result is $\kappa_{\kj}\overline{\Phi_j^Z(f)}h$.
After taking mates this is exactly $xW_b y$.
Summing the expansion gives $\widetilde\mu\iota_P=1$.

\step{Norm on the whole tensor product}
For simple $\alpha\in\Jcat$ put $V_{Z,\alpha}=\Hom_{\Jcat}(\alpha,Z)$ with its scalar metric, $V_{b,\alpha}=V_{G_b,\alpha}$ and $D_{b,\alpha}=\mathcal K_b(\alpha)$.
Decomposing the target by orthonormal simple inclusions gives unitarily
\begin{equation}\label{eq:blocks}
 \mathcal K_b(Z)=\bigoplus_{\alpha} V_{Z,\alpha}\ot D_{b,\alpha}.
\end{equation}
The proposed contraction kills unequal blocks.
On equal ones it acts identically on the two outer factors and contracts $D_{b,\alpha}\ot V_{b,\alpha}$ by
\[
 (d,v)\longmapsto F_d W_b v\in\End(\alpha)=\field,\qquad F_d=\Phi_b^\alpha(d),
\]
where $\Phi_b$ denotes the tuple sum.
Its squared norm, obtained by summing first over an orthonormal basis of $V_{b,\alpha}$, is the scalar of
\begin{equation}\label{eq:norm}
 \sum_{\kj,\,d}\kappa_{\kj}^2 F_d F_d^\dagger=1_\alpha ,
\end{equation}
with $d$ a trace-orthonormal basis at tuple $\kj$ and $F_d$ supported there.

Indeed $F_d \jmath_j^\dagger=t_\alpha(1\ot\widehat d\ot1)$ on that summand by factorization through $p$.
Decompose $j$ and $\bar\alpha$ by simple isometries $v:x\to j$, $u:x\to\bar\alpha$.
Take $d=uv^\dagger/\sqrt{d_x}$.
Since $I(v)$ is isometric and $\sum_{\kj}\kappa_{\kj}^2N_{\kj}^x=d_x$ by \eqref{eq:dim}, the middle sum between $t_\alpha$ and $t_\alpha^\dagger$ becomes $\sum_{x,u}\widehat u\widehat u^\dagger$.
In channel $t$ of \eqref{eq:mate}, summing $uu^\dagger$ gives the identity, the half-braiding cancels and the closed strand contributes $d_t$.
The result is $d_t^2/\Tot^2$ times the identity.
Sum over $t$ and use $t_\alpha t_\alpha^\dagger=1$.
This proves \eqref{eq:norm} for every block.

Thus $\widetilde\mu\widetilde\mu^\dagger=1$.
Expanding $(\iota_P-\widetilde\mu^\dagger)^\dagger(\iota_P-\widetilde\mu^\dagger)$ gives zero.
This proves \eqref{eq:seam} on the entire space.
\end{proof}

In particular, successive sewings give $xW_b yW_c z$ in either order.
In trace coordinates, a bi-bimodule map $h$ acts by postcomposition with $\bar h$, and its adjoint by postcomposition with $\bar h^\dagger$.
This will identify extensions without assuming any preferred scalar metric on abstract modules.

\medskip
\noindent\textbf{Remark} (A non-scalar sewing weight).
Take $\CS=\mathrm{Rep}(S_3)$, all region and wall algebras trivial, and a complete rim $b$ with four slots.
Then $G_b=\bigoplus_{\kj}I(j)$ by \eqref{eq:gen}.
The simples $\one,\mathrm{sgn},V$ have dimensions $1,1,2$, so $\Tot=\sqrt6$.
On a tuple with $k$ copies of $V$, \eqref{eq:cap} gives $\kappa_k=2^{k/2}/6^{3/2}$.
Summing the multiplicity of $\one$ in $j$ over all such ordered four-tuples gives
\[
                 (m_0,m_1,m_2,m_3,m_4)=(8,0,24,8,3).
\]
Indeed, for $k=0$ eight tuples have even sign parity.
For $k>0$ there are $\binom{4}{k}2^{4-k}$ tuples, each contributing $0,1,1,3$ for $k=1,2,3,4$ respectively, since $V\ot V\simeq\one\oplus\mathrm{sgn}\oplus V$ and $V\ot\mathrm{sgn}\simeq V$.
On the $43$-dimensional vacuum multiplicity space $V_{b,\one}=\Hom_{\CC}(\one,G_b)$, postcomposition by $W_b\in\End_{\CC}(G_b)$ therefore has four distinct eigenvalues.
The corresponding tube block is $\End(V_{b,\one})\simeq\Mat_{43}(\field)$.
For trace-orthonormal rows $d:j\to\one$, \eqref{eq:adj} gives $F_d=\widehat d$ on the corresponding summand.
By \eqref{eq:mate} we have $F_dF_{d'}^\dagger=\delta_{d,d'}1_{\one}$ since $\sum_t d_t^2/\Tot^2=1$.
Hence \eqref{eq:norm} reads
\[
             \Tr_{V_{b,\one}}(W_b^2)=\sum_k m_k\kappa_k^2
                      =\frac{8+96+64+48}{216}=1 .
\]

\subsection{Bi-bimodules and their intertwiners}
Call a reduction of $P$ to $X$ compatible with extension if it identifies the spaces at $b,c$ with $\mathcal K_b(X),\mathcal K_c(X)$ unitarily and carries the adjoint of inclusion to \eqref{eq:seam}.
Disks and one-hole samples have this property by Proposition~\ref{pr:sew}.

\begin{lem}[All operations]\label{lem:ops}
For every complete rim $b$, $G_b$ contains every simple bi-bimodule in $\Jcat$ as a summand.
For two interiors with common exterior and compatible reductions to $X,Y$,
\begin{equation}\label{eq:allops}
 \Hom_{\Jcat}(X,Y)\xrightarrow{\ \sim\ }\LL(P,Q),\qquad h\longmapsto [x\mapsto h x]
\end{equation}
preserves compositions and daggers.
The extended operation is given by the same $h$.
\end{lem}
\begin{proof}
Choose a constituent of $\bar\alpha$ for a simple $\alpha$, padding all other rim slots by units.
By \eqref{eq:adj} some $G_j\to\alpha$ is nonzero and splits.
In particular $G_b,G_c$ both detect every simple.
For $O$ in \eqref{eq:op} set $O'=\mu_Y(O\ot1)\mu_X^\dagger$.
Since $\mu_Y\Pi_Q=\mu_Y$, the projector equation \eqref{eq:op} gives the commutative square below and its counterpart for $O^\dagger$.
\[
\begin{tikzcd}[column sep=4em,row sep=1.9em]
 \mathcal K_b(X)\ot\Hz(bc) \arrow[r,"{O\ot1}"] \arrow[d,"{\mu_X}"'] &
 \mathcal K_b(Y)\ot\Hz(bc) \arrow[d,"{\mu_Y}"] \\
 \mathcal K_c(X) \arrow[r,"{O'}"'] & \mathcal K_c(Y)
\end{tikzcd}
\]
Evaluating on $x\ot y$ gives $O'(xW_b y)=O(x)W_b y$.
Absorb the invertible $W_b$ into the arbitrary right factor to obtain
\[
 O'(xy)=O(x)y,\qquad x:G_b\to X,\quad y:G_c\to G_b .
\]
If $x$ lies in a single simple block, taking $y$ in all other blocks forces $O(x)$ to stay in that block.
There take $x=E_{ij}$ and $y=E_{kl}$ in rectangular matrix coordinates.
For $k\ne j$ one obtains zero column $k$ in $O(E_{ij})$.
For $k=j$ the result is $O'(E_{il})$, so the remaining column is independent of $j$ for fixed $i$.
Thus $O$ and $O'$ are left multiplication by a unique $h$, including when a target block vanishes.
Conversely $h$ and $h^\dagger$ act by postcomposition on the trace coordinates and preserve the corresponding sewing kernels by \eqref{eq:seam}.
This gives \eqref{eq:op}, including its adjoint.
\end{proof}

In particular $\TT_a=\End_{\Jcat}(G_a)$ in the chosen coordinates.
The zero category gives the zero algebra with just the zero unital module.
A primitive projection cuts out one simple copy, whereas a minimal central projection measures its whole isomorphism class.

For each opening put $\FF_a(M)=\LL(\PP_a,\DD_M)$.
Composition makes this a right $\TT_a$-module.
Under \eqref{eq:allops} it is $\Hom_{\Jcat}(G_a,M)$ with precomposition on the right.
It carries the $\TT_a$-valued inner product $v^\dagger w$.
Every $M$ splits from a sum of copies of $G_a$, so this functor is fully faithful by evaluation on free sums and restriction to summands.
All finite right modules occur, since every such module over a sum of matrix algebras is a summand of a free module.
We shall give the inverse directly on spins in \S\ref{sec:rt}.

The ordinary center $Z(\TT_a)$ and the exact exterior states are described in Appendix~\ref{sec:states}.

\section{The two Morita compositions and their coherence}\label{sec:compositions}
To compute compositions we use the operations themselves, retaining the full matrix blocks.
Operations from a patch with one opening to a patch with two determine how a pair of fillings composes.

\subsection{Composition from a pair of openings}\label{sec:ops}
A type specifies two condensable algebras and two parallel wall algebras.
Write $\alpha,\delta$ for input types and $\gamma$ for the output type.
Subscripts on $G,\Hom,\TT$ indicate this type when needed.
Fix the following geometry.

\begin{enumerate}
\item Horizontally, use the top row of Figure~\ref{fig:square} with a regular wall segment labeled by $A=A_2$ between the openings.
A straight cut separates two one-hole rectangles with complete collars.
\item Vertically, use the left column with a strip labeled by $B=B_2$ between the openings.
The cut runs between two full regular $B$ rows.
The comparison opening crosses both wall rows.
Keep both rows in the exterior of both samples.
\item In either case the comparison sample $\PP_f$ has one hole surrounding the input area.
Its outer cut and the adjacent labels agree exactly with those of the two-hole sample $Q=Q_{a,d}$.
All cuts retain complete free profiles, including at strip ends.
For repeated operations require aligned subdivisions into these rectangles, with room for each tested collar and a further regular layer separating it from the next boundary.
For a comparison of decompositions require a common such refinement.
\end{enumerate}
In particular a thin intervening strip need not supply the vertical experiment.

\figstart
\begin{tikzpicture}[x=1cm,y=1cm]
\foreach \x in {0,5.25,10.5}{
 \begin{scope}[shift={(\x,0)}]
 \fill[mist](-2.1,-1.22)rectangle(2.1,1.22);
 \filldraw[fill=white,draw=muted](-1.89,-1.02)rectangle(1.89,1.02);
 \draw[gridline](-2.1,-1.22)rectangle(2.1,1.22);
 \end{scope}}
\draw[wall](-1.89,0)--(1.89,0);
\draw[dashed,sea,thick](0,-1.02)--(0,1.02);
\foreach \x/\a in {-.98/a,.98/d}{\draw[sea,fill=white](\x-.4,-.34)rectangle(\x+.4,.34);\node at (\x,0){$\a$};}
\node[above,fill=white] at (0,.08){$A_2$};
\foreach \x in {5.25,10.5}{
\begin{scope}[shift={(\x,0)}]
\foreach \y in {-.56,.56}{\draw[wall](-1.89,\y)--(1.89,\y);}
\end{scope}}
\draw[dashed,sea,thick](3.36,0)--(7.14,0);
\foreach \y/\a in {.56/a,-.56/d}{\draw[sea,fill=white](4.74,\y-.26)rectangle(5.76,\y+.26);\node at (5.25,\y){$\a$};}
\node[fill=white] at (4.05,0){$B_2$};
\draw[sea,fill=white](9.87,-.82)rectangle(11.13,.82);\node at (10.5,0){$f$};
\node at (0,-1.58){ Wall seam};
\node at (5.25,-1.58){ Region seam};
\node at (10.5,-1.58){ Comparison for the stack};
\draw[upper,->](8.27,0)--(7.48,0) node[midway,above]{$O$};
\end{tikzpicture}

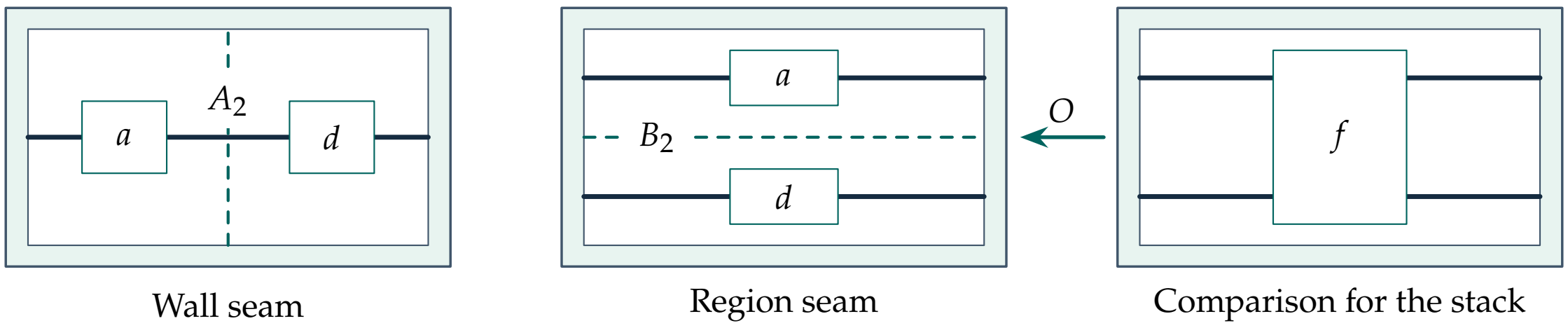
\captionof{figure}{The two cuts for composition and the comparison opening.
For vertical composition an operation maps the right sample to the middle one.
It extends by the identity on the shaded collar.}\label{fig:two}
\figend

\subsubsection{Sewing a pair of openings}
\begin{lem}[Stacked exterior]\label{lem:stack}
For the two rows of \eqref{eq:stackl}--\eqref{eq:stackr}, a collar crossing the stack has the one-hole reduction and sewing law for wall algebras $A_{14},A_{25}$ over $B_1,B_3$, with all original rim slots.
\end{lem}
\begin{proof}
On both side strips remove intervening regular $B$ rows by absorption.
Collapse the columns of the two remaining wall rows using the vertical bond constraints and vacuum bigons of \S\ref{sec:disk}.
By Proposition~\ref{pr:vert} consecutive columns have the $T$-bond, with $T=A_{14}$ on the west and $T=A_{25}$ on the east.
Write $a$ for the respective quotient.
Upper and lower contacts survive by \eqref{eq:stackl}--\eqref{eq:stackr}.
The top and bottom strips carry the regular labels $B_1$ and $B_3$.
This gives exactly the eight-block computation with bundled slots at the two ends.

To check extension, cut both side strips also at the intermediate rim.
After the column quotients the two seam projectors have product $E_T$, by the same compression with $aa^\dagger=1$.
The terminal wall multiplication is \eqref{eq:wall} on both sides of this cut.
Resolving the bundled slots across the cut multiplies the coarse coefficient by the factor in \eqref{eq:refine}, equal to the ratio of the corresponding $\kappa$'s.
The resulting contraction is thus the original weighted seam on the retained tuples.
This proves compatibility under extension, including the corners.
The argument iterates on longer regular stacks.
\end{proof}

\begin{prp}[Two-hole reduction]\label{pr:two}
For the input cuts $a,d$, the two-hole sample has a reduction compatible with extension to
\[
 Z=G_{\alpha,a}\ot_T G_{\delta,d}\quad\text{of type }\gamma,\qquad
 T=A_2\ \text{horizontally},\quad T=B_2\ \text{vertically}.
\]
The output categories are $\profile{A_1}{B_1}{B_2}{A_3}$ along the wall and $\profile{A_{14}}{B_1}{B_3}{A_{25}}$ across the region.
\end{prp}
\begin{proof}
Fix both inner tuples and call the two reduced marks $X,Y$.
First keep every slot of the common interval free in the two one-hole reductions.
The intervening $r$ links introduce $r-1$ ordinary faces.
Apply the adjoint of \eqref{eq:refine} before sewing the last channel.
This gives the ordered product $XY$ and weight $\Tot^{1-r}\prod_\nu\sqrt{d_{x_\nu}}$, with no face around either hole.

We justify transport of these operations and of the remaining bonds together.
Test by independent induction unit caps inside the two holes.
The product of their two nonzero scalar factors cancels between the two orders of evaluation.
With these caps in place the interval calculation takes place in an ordinary subdivided disk.
Keeping a neighboring regular strip until the end gives the free west and east actions restricted by $p$, and the upper and lower actions of Proposition~\ref{pr:collar}.
Moving an attachment to the opposite end uses exactly the prefix or suffix crossing in \eqref{eq:rows}, followed by the matching equation.
These are coefficient identities in the interval expansions.
Intertwining holds on the direct sum over matched interval labels, and for adjoints by the orthogonal splittings.
A bond may change the matched tuple.
Thus the interval vacuum and link reduction above transports the exposed bonds on the actual open channels.

Horizontally the retained wall edge gives $E_A(X,Y)$.
The tree argument of Proposition~\ref{pr:sew} propagates from this bond along the filled interval, so the neighboring regional bonds impose no further condition.
For a stack retain all wall edges before compressing their product.
Propagation in the opposite direction could lose a constraint.
With unit endpoints and wall algebra $A=\Mat_2(\field)$, the region bond is trivial but the wall projector has rank four in dimension sixteen.

Vertically, adjacent seam tests coincide after the two horizontal row balances by \eqref{eq:rows}.
Evaluate one at an end.
The operator in the sewn chart is
\[
 E_B(X,Y)=
 \big((\lambda_d^X\beta_{B,X}^{-1})\ot\lambda_u^Y\big)(1_X\ot e_B\ot1_Y).
\]
The lower left algebra has to pass $X$ to act on $Y$.
The left order $A_1 A_4 X Y$ becomes $A_1 X A_4 Y$ by $1\ot\beta_{A_4,X}\ot1$.
On the right, $X Y A_2 A_5$ gives $1\ot\beta_{Y,A_2}\ot1$.
These are the framed changes of Lemma~\ref{lem:square}, giving the actual maps \eqref{eq:stackl}--\eqref{eq:stackr}.

Quotienting by the surviving balance therefore gives $\mathcal K_b(X\ot_T Y)$.
At a larger cut the two independent caps still separate.
Contracting the interface first and then concatenating the outer wall products gives the same evaluation as direct reduction by the framed square, the outer-action descents just proved and the slot cancellation of Lemma~\ref{lem:stack}.
This is the concatenation hypothesis of Proposition~\ref{pr:sew}.
Its norm calculation applies to every simple summand of $X\ot_T Y$.
Thus extension uses the same $W_b$.
Sum over the two inner tuples to conclude.
\end{proof}

\subsubsection{Composition functors and identity bi-bimodules}
Write $H_1=G_{\alpha,a}$, $H_2=G_{\delta,d}$ and $F=G_{\gamma,f}$.
By Lemma~\ref{lem:ops} the actual operation space is
\begin{equation}\label{eq:pants}
 \mathcal B_T=\LL(\PP_f,Q)\simeq\Hom_{\gamma}(F,H_1\ot_T H_2).
\end{equation}
The two disjoint inner rims act on the left by postcomposition, the comparison rim on the right by precomposition.
Indeed retaining each inner collar in the interval calculation lets its matrix pass through the exposed actions and thus the balance.
Put $E=\End(H_1)\ot_{\field}\End(H_2)$.
The microscopic product of right modules is
\begin{equation}\label{eq:binary}
 V\star_T W=(V\ot_{\field} W)\ot_E\mathcal B_T .
\end{equation}
For $X,Y$ of types $\alpha,\delta$ respectively, the comparison $\FF_a(X)\star_T\FF_d(Y)\to\FF_f(X\ot_T Y)$ is
\begin{equation}\label{eq:eval}
 (v\ot w)\ot h\longmapsto(v\ot_T w)h .
\end{equation}
It is balanced, an isomorphism on $H_1,H_2$ by free evaluation, and therefore an isomorphism on all sums and retracts.
The inner product of two images is
$h^\dagger((v^\dagger v')\ot_T(w^\dagger w'))h'$, exactly the internal Hilbert-module inner product.
This proves unitarity, also for zero outputs.
On maps the defining identity
\[
 (k\ot_T l)q=q'(k\ot l)
\]
and its counterpart for adjoints follow from intertwining the balances.
Precomposing with $q$ proves identity, composition and naturality.
This recovers both binary functors with their original 3-morphisms.

Let $D^0_A$ be a rectangle with an unbroken wall labeled by $A$ and no opening or distinguished junction.
Regular multiplication and absorption give $\Hz(D^0_A)=\mathcal K_b(A)$ by \eqref{eq:disk}, and the terminal map in \eqref{eq:seam} is the iterated regular product.
Hence
\begin{equation}\label{eq:unit}
 \LL(\PP_f,D^0_A)\simeq\Hom_{\profile{A}{B_1}{B_2}{A}}(G_f,A).
\end{equation}
This nullary operation recovers the regular bi-bimodule of $A$, the identity 2-morphism.
For the vertical units use the homogeneous rectangles without openings.
The regular algebras $B_1,B_2$ are the prescribed identity 1-morphisms.

\subsection{Substitution and coherence}\label{sec:coh}
Two decompositions of a patch can leave different intermediate openings.
We compare them by inserting operations into the same spin sample.
This step identifies the actual change of coordinates, including its phase.

\begin{prp}[Substitution on constrained Hilbert spaces]\label{pr:sub}
In the aligned families of \S\ref{sec:ops}, one can insert operations directly on the constrained Hilbert spaces.
Suppose the outer operation has two intermediate openings with generators $H_1,H_2$, and the inserted interiors reduce to $Z_1,Z_2$.
Then substitution induces the isomorphism
\begin{multline}\label{eq:sub}
 \big(\Hom(H_1,Z_1)\ot_{\field}\Hom(H_2,Z_2)\big)
 \ot_{\End(H_1)\ot_{\field}\End(H_2)}
 \Hom(F,H_1\ot_T H_2)\\
 \xrightarrow{\ \sim\ }\Hom(F,Z_1\ot_T Z_2),\qquad
 (h_1\ot h_2)\ot h\longmapsto(h_1\ot_T h_2)h .
\end{multline}
The hom spaces refer to the respective categories of bi-bimodules.
\end{prp}
\begin{proof}
Choose disjoint subrectangles around the two intermediate openings with exactly the comparison samples required by the two inserted operations.
Leave a tested regular collar and a spare layer at each support.
If $O$ satisfies \eqref{eq:op}, $O\ot1$ and $O^\dagger\ot1$ map the constrained Hilbert spaces of the enlarged patches into one another.
Indeed the tested extension includes every check meeting the replaced interior, and checks farther away act on unchanged tensor factors.
Thus the adjoint of the restricted map is the restriction of the adjoint.
The same reasoning at a further cut proves the extension equation there.

The resulting spin map is
$(O_1\ot O_2\ot1)O_{\rm out}$.
It and its adjoint pass the next extension.
A rim operation moved across the intermediate cut gives the same composite by ordinary composition on that factor, which proves the balancing.
In the collar coordinates we have
\[
 \mu_{Z_i}(O_i\ot1)=(h_i)_*\mu_{H_i}.
\]
Here $(h_i)_*$ is postcomposition.
The equality accounts for every intermediate weight, also for stacks.
The intertwiners $h_1,h_2$ respect the two actions at the common seam.
Hence $q'(h_1\ot h_2)$ is $T$-balanced and descends through $q$.
\[
\begin{tikzcd}[column sep=3.2em,row sep=1.85em]
 & H_1 H_2 \arrow[r,"{h_1\ot h_2}"] \arrow[d,"q"'] & Z_1 Z_2 \arrow[d,"{q'}"]\\
 F \arrow[r,"h"'] & H_1\ot_T H_2 \arrow[r,"{h_1\ot_T h_2}"'] & Z_1\ot_T Z_2
\end{tikzcd}
\]
Reading the bottom row gives precisely the substituted operation in \eqref{eq:sub}.
In the refined sample one can first collapse each subrectangle, then sew the interval.
Proposition~\ref{pr:two} applies with the reduced targets since it only uses their exposed actions, the cap evaluation and compatibility with extension.
For nested openings use the product of the independent unit caps at the leaves.
This inductively identifies the whole final operation space by Lemma~\ref{lem:ops}.

Finally \eqref{eq:sub} is free evaluation for $Z_i=H_i$.
Both sides respect finite sums and retracts separately in $Z_1,Z_2$, so fullness of the two intermediate generators proves bijectivity.
No factorization of an arbitrary output as a binary product has been used.
The same argument allows one unchanged input or a no-hole insertion.
\end{proof}

\subsubsection{Associativity, units and interchange}

A map on a horizontal tensor product factors through either iterated quotient exactly when it balances every seam.
Apply the coequalizer property successively, using commutation of adjacent left and right actions.
In a stack the same argument works because the outer endpoint actions descend.
Apply the argument also to the wall algebras in the stack.
The rebracketing is multiplicative by \eqref{eq:wall} and the hexagons.
After this identification the coisometries have the same initial projection.
The associator is the unique unitary agreeing on representatives.
It intertwines the exterior actions by \eqref{eq:stackl}--\eqref{eq:stackr} and the hexagons.
The two paths around a pentagon agree before quotienting and hence on the quotient.
Proposition~\ref{pr:sub} identifies these maps with the changes of nested spin evaluations.

\step{Unit constraints}
Inserting \eqref{eq:unit} gives the quotient against a regular neighbor.
The unitor $T\ot_T X\to X$ is induced by the left action $v$, with inverse $q(h_T\ot1)$ by unitality and balancing.
It is unitary since $v^\dagger v=q^\dagger q$.
The right formula uses $w$ and $q(1\ot h_T)$.
Vertically the same argument uses $u,d$ and the wall unitors.
Before quotienting a word with a regular middle factor, the two triangle paths are the two balanced actions.
Identity 3-cells are the identity operations.

\step{Interchange}
Use a common four-hole refinement with the same stacked exterior.
Proposition~\ref{pr:sub} identifies both iterated products of operations with $\LL(\PP_f,Q_{\rm four})$.
For free generators, reducing the inputs gives the shuffle \eqref{eq:shuffle} before quotienting.
By Proposition~\ref{pr:vert} the column coordinate $h$ becomes $\chi h$ in row coordinates.
Naturality and splitting projections give the comparison on all inputs and intertwiners.

For a larger rectangular array, expand crossings of bundles by the hexagons.
In a monotone passage from column order to row order each inverted pair crosses positively exactly once.
On both a $2\times3$ and a $3\times2$ rectangle the two paths exchanging a merge with interchange are therefore reduced words of the same shuffle.
Numbering adjacent crossings from the left and reading in time order, the two words are $(2,4,3)$ and $(4,2,3)$ for two rows, and $(3,2,4)$ and $(3,4,2)$ for three rows.
Reduced expressions of a permutation are related by distant commutations and the length-three braid relation.
These hold for the actual braids, so the maps agree before descent.
The argument applies to every common monotone rectangular refinement.
Reverse comparisons are inverses.
In unit diagrams naturality carries unit insertions through crossings, leaving the same actions by balancing.
Surjectivity of the quotient maps proves the corresponding diagrams after descent.
This does not identify arbitrary braids with the same permutation.

\subsubsection{Homogeneous regions}
For $A_1=A_2=B_1=B_2=B$ with identity incidences, the lower equation gives $l=r\beta_{B,X}$ and the upper becomes the locality equation $r\beta_{B,X}\beta_{X,B}=r$.
Conversely the first formula defines a commuting left action by commutativity of $B$.
Thus one recovers the category $\CC_B^{\rm loc}$ of local right modules.
Insert the regular unit at the northwest and southeast corners of the square.
Under the unitors, \eqref{eq:chi} induces the positive local braiding on the other two entries.
For general $M\in\Jcat$, the homogeneous patches realize the upper and lower actions
\[
 (X,M,Y)\longmapsto (X\ot_{B_1} M)\ot_{B_2} Y,
 \quad X\in\CC_{B_1}^{\rm loc},\quad Y\in\CC_{B_2}^{\rm loc}.
\]
The two balances commute by the mixed law on $M$.
The stack associator preserves the exterior actions by \eqref{eq:stackl}--\eqref{eq:stackr}, giving the mixed module constraint.
No braiding on the category of bi-bimodules is needed.

\step{The direction of interchange}
The toric code cannot distinguish a scalar sign from its inverse.
In $\fZ(\mathrm{Vec}_{\mathbb Z_3})$ set all wall and condensable algebras equal to $\one$ and write $(g,a)$ for grade $g$ and character $t\mapsto\omega^{at}$, with $\omega=e^{2\pi i/3}$.
Then $\beta_{(g,a),(h,b)}=\omega^{ah}$.
Put $M=Q=\one$, $P=N=(1,1)$.
Every balance is the identity.
For an outward word $W$ of grade $1$, \eqref{eq:shuffle} acts on the one-dimensional disk space by $\omega$ from columns to rows.
The inverse crossing would give $\omega^{-1}$.
Here the two sewings identify the \emph{same} channel with the same input and output labels, so a change of basis of that channel cancels from their ratio.

\subsection{The two round trips}\label{sec:rt}
Removing the core leaves the same opening for every bi-bimodule of the given type.
The operations filling it determine which bi-bimodule was realized at the junction.

\subsubsection{Cutting and filling}

\begin{prp}[Cutting off a core]\label{pr:core}
Take a prescribed interior with all holes and nonregular marks strictly inside $a$, and exterior $ab$ regular.
Take $b$ far enough that no check at $b$ meets the spins inside $a$.
The same matrix projection cuts out the interior at every larger exterior.
In particular
\[
 \Hz(P)=e(\field^n\ot \Hz(ab)),\qquad
 \LL(\PP_a,P)\simeq e\TT_a^n,\qquad e=e^2=e^\dagger\in\Mat_n(\TT_a).
\]
\end{prp}
\begin{proof}
Let $\field^n$ be the tensor product of the remaining spins inside $a$ in an orthonormal basis.
On $\field^n\ot \Hz(ab)$ take $e$ to be the product of all still missing checks, including those crossing $a$.
They preserve this subspace by full commutation.
The extension at $b$ before imposing $e$ is $1_n\ot\Pi_{abc}$ with $\Pi_{abc}$ the open-collar extension projector.
All its new checks avoid the inner spins and commute with those defining $e$.
Therefore $[e\ot1,1_n\ot\Pi_{abc}]=0$, so each entry of $e$ satisfies \eqref{eq:op} on the open collar.
On the larger collar the same projection cuts out the constrained Hilbert space.
By Lemma~\ref{lem:ops} each entry extends by the same left matrix at every further cut.

For two such corners $e,f$, extend an operation by zero between the ambient sums of open spaces.
Since the corner projections reduce the extension tests, the enlarged map intertwines those tests exactly when the restricted one does.
Taking entries gives precisely $f\Mat_{m\times n}(\TT_a)e$.
The free rank-one source gives the stated module.
Changing the basis inside $a$ only conjugates the presentation.
\end{proof}

\begin{cor}[Finite commuting cores]\label{prop:cores}
Proposition~\ref{pr:core} holds for an arbitrary finite replacement, including ancillas, if all annular checks are retained, the remaining checks commute with them and each other, and a test at $b$ and beyond misses all changed support and inner spins.
Conversely every projection $e\in\Mat_n(\TT_a)$ is realizable if finitely many seam checks may be grouped into a bounded term.
\end{cor}
\begin{proof}
The entrywise argument above uses precisely these hypotheses.
Take $F=\field^n$ and $O=\PP_a$ in the converse.
Conversely extend $e$ by zero on the orthogonal complement of the constrained patch space.
It commutes with internal checks, which are identity on that patch and preserve its complement.
For a realization by individual commuting terms near the outside of this patch one must take care.
The extension equation only gives commutation with a \emph{joint} seam projection.
Use a complete outer layer, and replace the finitely many checks crossing $b$ by their joint product multiplied also by the internal and collar projectors defining the two factors of the test.
This is one bounded projection on the larger patch.
It commutes with the extended $e$ by the test on the two constrained factors and vanishes on their complement.
All untouched checks strictly beyond the support of $e$ commute with it and with the product.
Keeping the internal and collar checks leaves the common range unchanged.
Move the comparison cut beyond the merged term.
On the annulus $ac$ the projection is now $(1_F\ot\iota_O)^\dagger(e\ot1)(1_F\ot\iota_O)$, with any extra buffer added by extension.
The constrained spaces agree on every larger patch.
This proves bounded-patch realization without claiming commutation with the original individual seam terms.
\end{proof}
\subsubsection{The unit and counit}
Use the projection model $e\TT_a^n$ of finite right modules with its $\TT_a$-valued inner product.
An algebraic module alone carries no specified scalar metric.
For $V=e\TT_a^n$ split $e$ on $G_a^{\oplus n}$ by an isometry $s_e:X_e\hookrightarrow G_a^{\oplus n}$.
Define
\begin{equation}\label{eq:split}
 \RR_a(V)=X_e,\qquad \RR_a(k)=s_f^\dagger k s_e
 \quad(k\in f\Mat_{m\times n}(\TT_a)e).
\end{equation}
This uses the fixed exterior identification of $\TT_a$.
It recovers the half-braiding and the actions by restriction in $\CC$.
An abstract matrix algebra alone would not specify them.
The same projection in Proposition~\ref{pr:core} acts by postcomposition in the trace charts.
Thus $\bar s_e^\dagger$ gives a unitary
\begin{equation}\label{eq:spinrt}
 e \Hz(ab)^{\oplus n}\longrightarrow \mathcal K_b(X_e)\simeq \Hz(\DD_{X_e}).
\end{equation}
It intertwines every outer inclusion since both postcomposition and its adjoint pass through \eqref{eq:seam}.
It carries each operation $k$ to \eqref{eq:split}.
For a stack the disk uses the composite wall algebras of \S\ref{sec:ops}.

\begin{prp}[The two triangles]\label{pr:tri}
The unit $\eta_V:V\to\FF_a\RR_a(V)$ and counit $\varepsilon_M:\RR_a\FF_a(M)\to M$ are natural unitaries in these coordinates.
They satisfy
\[
 \FF_a(\varepsilon_M)\,\eta_{\FF_a(M)}=1,\qquad
 \varepsilon_{\RR_a(V)}\,\RR_a(\eta_V)=1 .
\]
\end{prp}
\begin{proof}
For a column $v$ put $j_v=s_e^\dagger v:G_a\to X_e$.
Then $j_v^\dagger j_w=v^\dagger w$ and $v\mapsto j_v$ is bijective with inverse $h\mapsto s_e h$.
This is $\eta_V$.
Moreover $\RR_a(k)j_v=j_{kv}$, and the columns jointly span since $\sum_i j_{e e_i}j_{e e_i}^\dagger=1$ for the standard columns $e_i$.

\Needspace{5\baselineskip}Define $\varepsilon_M$ by $\varepsilon_M j_h=h$ for $h:G_a\to M$.
To see existence choose an isometry $i:M\hookrightarrow G_a^{\oplus n}$ by fullness of the generator.
In the presentation $h\mapsto ih$ the projection is $e=ii^\dagger$ and $\varepsilon_M=i^\dagger s_e$, a unitary.
Its defining equality gives independence of the presentation under the induced identifications and naturality in $M$.
That equality is the first triangle.
Apply the second composite to $j_v$ to get $\varepsilon_{\RR_a(V)} j_{\eta_V(v)}=j_v$, proving the other.
\end{proof}

For a normalized marked disk the counit also acts on each local spin containing the mark.
Its unitarity, centrality and action linearity conjugate the shifts, face and bond checks there.
In the other direction \eqref{eq:spinrt} identifies the constrained Hilbert spaces and their extension maps.
Replacing the removed core by a disk need not reproduce its unconstrained Hilbert space or excited spectrum.

\subsubsection{Compatibility with composition}
Apply \eqref{eq:split} to the module comparison \eqref{eq:eval} after the units $v\mapsto j_v$, $w\mapsto j_w$, and then apply the counit.
The resulting unitary is determined on columns by
\[
 \RR_f(V\star_T W)\longrightarrow\RR_a(V)\ot_T\RR_d(W),
 \qquad j_{(v\ot w)\ot h}\longmapsto (j_v\ot_T j_w)h .
\]
 Applying the counits sends $(j_v\ot_T j_w)h$ to $(v\ot_T w)h$ when $V=\FF_a(M)$ and $W=\FF_d(N)$.
For a no-hole disk, evaluation sends $j_h$ to $h:F\to A$, exactly the counit on $A$.
These columns span, so both triangles are compatible with insertion.
Associativity of ordinary composition and naturality of $\chi$ then give compatibility with all the comparisons above.

\subsection{Refinements and changes of presentation}\label{sec:limits}

Enlargement preserves the matrix by Lemma~\ref{lem:ops}.
Tree recoupling, complete slot resolutions and vacuum interval moves preserve the identifications of constrained Hilbert spaces by \eqref{eq:sew}, \eqref{eq:refine} and transport of incident checks.
A change to another complete rim $a'$ gives the two bimodules $\Hom(G_{a'},G_a)$ and $\Hom(G_a,G_{a'})$.
Composition identifies their balanced products with the regular bimodules, first on free sums and then on retracts.
This gives a Morita equivalence.
Concretely $v\ot k\mapsto vk$ changes $\FF_a(M)$ to $\FF_{a'}(M)$.
This respects \eqref{eq:eval}, \eqref{eq:sub} and evaluation by associativity.
Refining a rim need not preserve its matrix sizes.
A corner detects exactly the simples on its central support.

\step{Algebra presentations}
Transport all incidences along algebra isomorphisms in $\CC$, pull back actions along their inverses and normalize by Lemma~\ref{lem:dag}.
Naturality preserves the signs and the mixed laws.
The isomorphisms $\phi_{A_1}\ot1_{I(i)}\ot\phi_{A_2}$ identify the maximal bi-bimodule summands by maximality in both directions.
These tuplewise identifications respect $W_a$.
For isomorphisms $s_X$ from transported objects to their normalized representatives the product comparison is characterized before quotienting by
\[
 c\,q'(s_X\ot s_Y)=s_{X\ot_TY}\,q .
\]
Both sides represent the same balancing relation after change of variables.
The formula with regular factors identifies presentations of the composite wall algebras.
Precomposing with the quotient maps proves compatibility with the actions, unitors, associators and shuffle.
These identifications also preserve \eqref{eq:adj} by transport of the free actions, hence the linear round trips.
For each simple bi-bimodule $\alpha$ the multiplicity $\dim V_{a,\alpha}=\sum_{\ki}\dim\Hom_{\CS}(i,\bar\alpha)$ is unchanged.
Thus the corresponding rim algebras are $*$-isomorphic after choosing orthonormal multiplicity bases.
A nonunitary transport need not itself preserve adjoints or conjugate the spin projectors unitarily.

This completes the proof of the correspondence theorem.
Equation~\eqref{eq:binary} recovers the two binary composition functors by tensoring modules over the finite algebra $E$.
For a non-degenerate braided finite tensor category over an algebraically closed field and condensable endpoints, Xu and Yang \cite[\S3.4.1, Thms.~3.67 and~3.71]{XY} prove that the induced functors from the corresponding balanced Deligne products are equivalences, assuming also $A_2\ne0$ in the horizontal case.
Here we use the specialization to the non-degenerate braided fusion category $\CC=\fZ(\CS)$.
The microscopic argument is independent of those equivalences.

\section{Reconstruction of the separable \texorpdfstring{$2$}{2}-Morita tricategory}\label{sec:vacuum}
Morita equivalence of rim algebras supplies no inverse 1-morphisms between the condensable algebras.
To vary the exterior we must also determine which modifications describe regular regions and walls.

\subsection{The oriented vacuum experiment}\label{sec:registers}
We now recover the ambient braided category before assigning any defect labels.
Both constructions below retain the orientation of transport, which fixes the positive crossing.

\subsubsection{Transport on an interval}
Keep the intervals of one, two and three slots and the ordered translated inclusions of their compressed algebras $I_n$.
Assume the simultaneous tensor presentation in Theorem~\ref{thm:threeintervals} of Appendix~\ref{sec:intervals}.
Neither the fusion category $\CS$ nor its unit projection is supplied.
The theorem recovers the associator from the relative position of the two overlapping two-slot algebras.
It also finds a vacancy $p$ and its motion $w$.
\begin{dfn}[Local Hilbert-space factor with transport]\label{df:register}
Such a factor (briefly a register) consists of a projection $q\in M_k(I_1)$ and a partial isometry $v\in M_k(I_2)$ moving it one slot.
Matrix indices are external multiplicities, carried along unchanged.
Require
\begin{align}
 v^\dagger v&=q\ot 1,\qquad vv^\dagger=1\ot q,\qquad
 v(q\ot p)=(1_k\ot w^\dagger)(q\ot p),\nonumber\\
 v_n(q\ot a)&=(a\ot q)v_n\quad(a\in I_n,\ n=1,2),\qquad
 v_1=v,\quad v_2=(1\ot v)(v\ot1).
\label{eq:transport}
\end{align}
In the first line $1_k$ is on the multiplicity index.
A map to $(q',v')$ is a rectangular matrix $f=q'fq$ over $I_1$ with $v'(f\ot1)=(1\ot f)v$.
Equalities use actual compressed operators.
Thus a register can move through any one- or two-slot operation of the unmodified system.
\end{dfn}

\begin{prp}\label{prop:transport}
These tests recover the unitary center, with positive crossing the restriction of the moving register's transport to the register it passes.
\end{prp}
\begin{proof}
Use the presentation in the proof of Theorem~\ref{thm:threeintervals} where $p$ is a unit and $w$ just moves it.
The support $q$ selects a summand $Z$ of $Y^{\oplus k}$.
The one-slot test gives natural unitaries $\gamma_x:Zx\to xZ$ for simples $x$ and the vacancy test makes $\gamma_{\one}=1$.
Apply the two-slot test to each entry $z\one\to xy$, obtaining
\[
 (1_x\ot\gamma_y)(\gamma_x\ot1_y)(1_Z\ot t)=(t\ot1_Z)\gamma_z
 \qquad(t:z\to xy).
\]
These entries span the simple inclusions, proving the half-braiding identity.
Conversely the identity and naturality give every test.
The rectangular matrices are exactly the morphisms preserving these transports.
Every central object fits in some amplification because $Y$ contains all simples.
To juxtapose two registers move the right one first and then the left one.
Pack their support into a one-slot amplification by the splitting bases of \S\ref{sec:intervals}, padding with $p$.
This is the tensor product half-braiding.
The packing can equivalently be calculated with $R^*L$ from that section.
Restriction of $\gamma$ gives $\beta_{Z,W}=\gamma^Z_{\bar W}$, where a bar forgets the transport.
The half-braiding laws and naturality give the two hexagons.
All comparisons of packings are changes of isometric splitting.
\end{proof}
This procedure uses the cut and the observable inclusions.
The geometry specifies which motion is positive.
It gives a finite alternative in this class to passage to the boundary DHR category \cite[Example 6.6]{JNPW}, \cite[Theorem C]{Jones}.
It does not identify general infinite-volume intertwiners with finite-spin operators.

\subsubsection{Transport from disks}
Alternatively keep the uncondensed vacuum patches of \S\ref{sec:grid}, their exposed slots and the actual inclusions on adding complete layers, including the aligned operations with up to four openings.
No defect label is supplied.
Form \eqref{eq:op}, split the opening algebra, use \eqref{eq:binary} for both products and the no-hole patch for the unit.
In the proof of the correspondence theorem take every exterior algebra to be $\one$.
Then $G_a$ is the sum of the induced rim words.
Physical composition with $W_b$ and Proposition~\ref{pr:sub} identify the two operations with tensoring in $\fZ(\CS)$.
Putting units in the northeast and southwest positions of \eqref{eq:chi} identifies the products.
Putting them in the northwest and southeast positions then reads off $\beta_{P,N}$, with its phase.
This argument uses only the already proved fixed-exterior result.

In either description write $\CC$ for the resulting braided category.
A register in the disk description is a projection on a finite amplified opening.
Tensoring, splitting, composition and equality below take place in these operations, including on every spectator channel.
The two experiments for the same input give braided equivalent categories, without a preferred labeling of their projections.
\subsection{Algebras and actions from local projections}\label{sec:tests}

No multiplication, action or algebra map enters the tests.
Write $1$ for a wire's identity, and $P_{12},Q_{23}$ for operations extended to three ordered registers.
Brackets denote commutators.
Every bond is an orthogonal projection in the corresponding register operations.
The tests are performed with each regular leg still open.

\subsubsection{Regularity and deletion}
\begin{dfn}[Regular bond and deletion]\label{df:deletion}
On a register $T$ choose a repeatable bond $P_T\in\End(TT)$ satisfying
\begin{equation}\label{eq:regular}
 [P_{12},P_{23}]=0,\qquad
 P_T(b\ot1)=P_T(1\ot b)=s:T\longrightarrow\im P_T
 \quad(s\text{ invertible}),
\end{equation}
for some $b:\one\to T$.
The equations defining the space of candidate $b$'s are linear.
One tests for full rank there, block by block simultaneously, for instance by checking that the product of the relevant determinants is not the zero polynomial once the sizes agree.
We call a solution \emph{normalized} if $s^\dagger s=1$, $ss^\dagger=P_T$, using the ambient codomain.
Lemma~\ref{lem:reg} proves existence given an invertible insertion.
Denote its insertion by $\eta_T$.
It need not have norm one.

A contact $D$ on $TX$ passes the deletion test on $T$ if
\begin{equation}\label{eq:deletion}
 j=D(\eta_T\ot1),\qquad j^\dagger j=1_X,\qquad jj^\dagger=D.
\end{equation}
Use $j=D(1\ot\eta_T)$ for a contact on $XT$.
Thus insertion followed by projection identifies $X$ isometrically with the whole range of $D$.
Use one normalized insertion per material.
The independence of choices is proved below.

\end{dfn}
\begin{dfn}[Local tests for a region, wall and point]\label{df:tests}
Use the following constraints in ordered local charts.
\step{Regions}
Require \eqref{eq:regular}, $\dim\Hom(\one,B)=1$ and $\beta_{B,B}P_B\beta_{B,B}^\dagger=P_B$.
Repeat the same bond in both lattice directions, in their ordered charts.

\step{Wall rows}
Between $B_1,B_2$ choose a nonzero regular $(A,P_A)$.
For each $B=B_s$, $s=u,d$, choose $D_A^s$ on $BA$.
Its test from the opposite side is
\[
 \widetilde D_A^s=c_A^s D_A^s(c_A^s)^\dagger\quad\text{on }AB .
\]
The paths $c^s$ are fixed by \eqref{eq:routes}.
Test deletion on $B$ and require
\begin{equation}\label{eq:walltests}
 [P_B\ot1,1\ot D_A^s]=0,\qquad
 [D_A^s\ot1,1\ot P_A]=0,\qquad
 [P_A\ot1,1\ot\widetilde D_A^s]=0.
\end{equation}
The words are $BBA,BAA,AAB$.
Deletion on the opposite side follows by naturality at $\eta_B$.
There is no test imposing trivial mutual monodromy between the two regions.

\step{Point replacements}
On a row changing from $A_1$ to $A_2$, choose a register $X$ and bonds $D_{\rm W}$ on $A_1 X$, $D_{\rm E}$ on $X A_2$.
Test deletion of $A_1,A_2$ respectively, and require
\begin{equation}\label{eq:pointtests}
 [P_{A_1}\ot1,1\ot D_{\rm W}]=[D_{\rm W}\ot1,1\ot D_{\rm E}]=[D_{\rm E}\ot1,1\ot P_{A_2}]=0
\end{equation}
on the respective words $A_1 A_1 X,A_1 X A_2,X A_2 A_2$.
For each side $s$, test for a contact $D_X^s$ on $BX$ passing deletion on $B$.
Write $\widetilde D_X^s=c_X^sD_X^s(c_X^s)^\dagger$.
Suppress $s$ in the next two tests.
Require inclusion of projection ranges
\begin{align}
 (D_{A_1}\ot1)(1\ot D_{\rm W})&\ \le\ (c_{A_1}\ot1)^\dagger(1\ot D_X)(c_{A_1}\ot1)
 &&\text{on }B A_1 X,\label{eq:triL}\\
 (D_{\rm E}\ot1)(1\ot\widetilde D_{A_2})&\ \le\
 (1\ot c_{A_2})(\widetilde D_X\ot1)(1\ot c_{A_2})^\dagger
 &&\text{on }X A_2 B.\label{eq:triR}
\end{align}
The two factors on each left side commute as proved below.
Equivalently one can test inclusion of their common range directly.
The extra edge may remove no state.
This formulation allows the vertical contact to be unknown.
It will be unique whenever it exists.

\end{dfn}
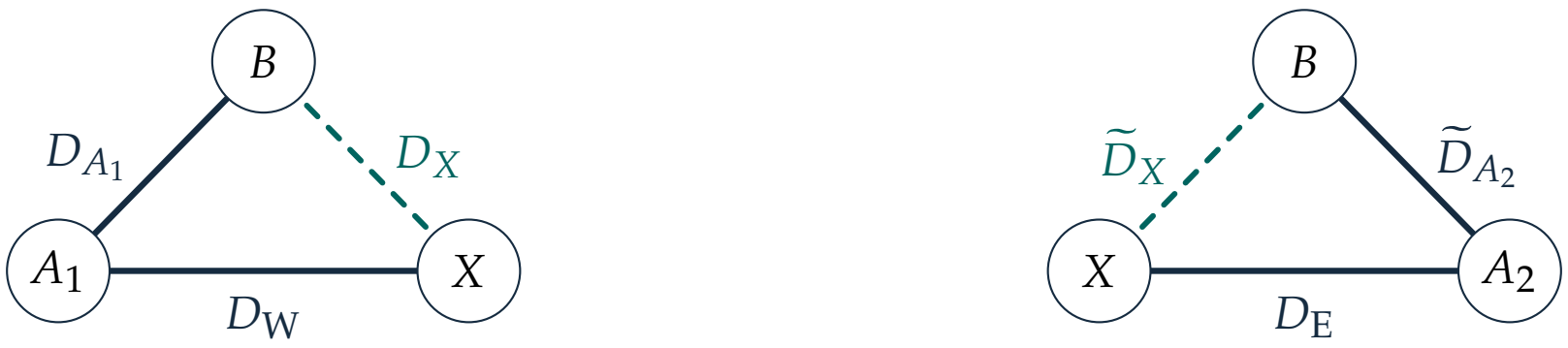
\begin{center}
\begin{tikzpicture}[x=1cm,y=1cm,>=Stealth,every node/.style={font=\small},line cap=round]
\foreach \i/\top/\a/\b/\leg in {0/B/A_1/X/0,7.1/B/X/A_2/1}{
\begin{scope}[xshift=\i cm]
\coordinate (t) at (1.4,1.43);
\coordinate (l) at (0,0);\coordinate (r) at (2.8,0);
\draw[ink,line width=1.2pt] (l)--(r);
\ifnum\leg=0
\draw[ink,line width=1.2pt](t)--(l);
\draw[sea,dashed,line width=1.1pt](t)--(r);
\node[left,ink] at (.61,.78){$D_{A_1}$};
\node[right,sea] at (2.17,.78){$D_X$};
\node[below,ink] at (1.4,-.05){$D_{\rm W}$};
\else
\draw[ink,line width=1.2pt](t)--(r);
\draw[sea,dashed,line width=1.1pt](t)--(l);
\node[left,sea] at (.61,.78){$\widetilde D_X$};
\node[right,ink] at (2.17,.78){$\widetilde D_{A_2}$};
\node[below,ink] at (1.4,-.05){$D_{\rm E}$};
\fi
\foreach \j/\name in {t/\top,l/\a,r/\b}
\node[draw=ink,fill=white,circle,minimum size=7mm,inner sep=1pt] at (\j){$\name$};
\end{scope}}
\end{tikzpicture}

\parbox{.91\linewidth}{\small\color{muted}The solid edges form a tree.
Test the dashed contact after carrying the regional register past the intervening wall site.
The orientation of that transport depends on which side of the row is probed.}
\end{center}

\step{Local operations}
For fixed exterior allow all vacuum maps $f:X\to X'$ intertwining the incident projections, for example $D_{\rm W}'(1\ot f)=(1\ot f)D_{\rm W}$.
These are linear maps including their adjoints, with ordinary composition.
The identities for vertical contacts will be redundant.
The tests define a class of finite matrices before any closure under composition of materials is asserted.

\subsubsection{Multiplication and actions from deletion}
\begin{lem}[Regular bond]\label{lem:reg}
Condition \eqref{eq:regular} is equivalent to $P=m^\dagger m$ for a unital special dagger Frobenius algebra on $T$.
For a normalized insertion one has
\[
 m=(\eta_T^\dagger\ot1)P=(1\ot\eta_T^\dagger)P,\qquad
 mm^\dagger=1,\qquad
 (m\ot1)(1\ot m^\dagger)=m^\dagger m=(1\ot m)(m^\dagger\ot1).
\]
\end{lem}
\begin{proof}
First allow a nonisometric $s$.
Put $n=s^{-1}P$, with the inverse defined on $\im P$.
It has two-sided unit $b$ and $P=sn$.
Set $S=n\ot1$.
Commutation shows $S P_{23}=S P_{23}P_{12}$, so this map factors through $S$.
Evaluate on the section $b\ot1\ot1$ to get
\begin{equation}\label{eq:SP}
                         S P_{23}=P S .
\end{equation}
Consequently $nS=nS P_{23}$ factors through $1\ot n$.
Evaluate on $1\ot b\ot1$ to obtain $nS=n(1\ot n)$.
This proves associativity without assuming a rule for deleting three sites.

Taking the adjoint of \eqref{eq:SP} and applying $1\ot n$ gives
$F=FP$ for $F=(1\ot n)(n^\dagger\ot1)$.
Since $F(1\ot b)=n^\dagger$ and $P=P(1\ot b)n$, it follows that $F=n^\dagger n$.
The adjoint supplies the other Frobenius equation.
Thus $h=nn^\dagger$ is positive invertible and $hn=n(h\ot1)=n(1\ot h)$, by associativity and Frobenius.
The same transport law holds for functions of $h$ by finite spectral calculus.
Hence
\[
               m=h^{-1/2}n,\qquad \eta_T=h^{1/2}b
\]
is unital, associative, special and Frobenius.
For example both sides of the first Frobenius equation reduce to $n^\dagger h^{-1}n$.
This is $P$ since $n$ has kernel $\ker P$.
Thus $P(\eta_T\ot1)=m^\dagger=P(1\ot\eta_T)$.
For any normalized solution the first construction already has $h=1$.

Conversely these formulas give the insertion.
Frobenius and associativity give $P_{12}P_{23}=((m\ot1)^\dagger m^\dagger)m(1\ot m)$, the Gram of the triple product, which is self-adjoint.
This proves commutation.
\end{proof}

\begin{lem}[Contacts]\label{lem:act}
Deletion on $TX$ and $[P_T\ot1,1\ot D]=0$ recover a left action $v=(\eta_T^\dagger\ot1)D$.
With $e_T=m_T^\dagger\eta_T$,
\begin{equation}\label{eq:cup}
 vv^\dagger=1,\quad v^\dagger v=D,\qquad
 v^\dagger=(1\ot v)(e_T\ot1).
\end{equation}
The right versions hold with the wires in reverse order.
Commutation of an incoming and an outgoing contact at $X$ forces mixed associativity.
Conversely actions satisfying these normalization identities and the corresponding action laws give the stated commutations.
\end{lem}
\begin{proof}
Deletion makes $v$ a unital coisometry with Gram $D$.
As in \eqref{eq:SP},
\[
 D(m_T\ot1)=(m_T\ot1)(1\ot D).
\]
Precompose by $1\ot\eta_T\ot1$ to get $D=(m_T\ot1)(1\ot v^\dagger)$.
Its adjoint applied to $\eta_T\ot1$ gives \eqref{eq:cup}.
Substitution into the preceding display yields $v^\dagger v(m_T\ot1)=v^\dagger v(1\ot v)$, and cancellation proves the action law.
For a left and a right bond insert the two outside units into their commuting product.
The orders give $(v^\dagger\ot1)w^\dagger=(1\ot w^\dagger)v^\dagger$.
Conversely the Gram of the combined action is the product of the two Grams.
Indeed $v^\dagger$ intertwines the right action by \eqref{eq:cup} and mixed associativity, and likewise for $w^\dagger$.
This applies also when one of the actions is regular.
\end{proof}

Exchange invariance of a regional bond gives $\beta_{B,B}m_B^\dagger=m_B^\dagger$ by applying it to $\eta_B\ot1$ and using the second insertion.
The converse follows from commutativity and unitarity.
This recovers precisely the regional products.

\subsubsection{Endpoint actions and the triangle criterion}
Fix a side $s$ and abbreviate $c=c^s$.
Apply Lemma~\ref{lem:act} to $D_A$ on $BA$.
Write $v=(\eta_B^\dagger\ot1)D_A$ and $w=vc_A^{-1}$, the contraction of $\widetilde D_A$ on $AB$.
The second test in \eqref{eq:walltests} gives $v(1\ot m_A)=m_A(v\ot1)$.
The third gives $w(m_A\ot1)=m_A(1\ot w)$ by the same outer-unit calculation, which needs only deletion for the two contacts.
With
\[
             a=v(1\ot\eta_A)=w(\eta_A\ot1)
\]
these laws give $v=m_A(a\ot1)$ and $w=m_A(1\ot a)$.
This proves \eqref{eq:cent}--\eqref{eq:centd}.
The $B$-action law evaluated at $\eta_A$ proves $a m_B=m_A(a\ot a)$, and $a\eta_B=\eta_A$.
The upper left and lower right actions commute by associativity.
The signs enter solely in moving the same probe across the row.

\begin{prp}[Triangle criterion]\label{prop:triangle}
For horizontal bonds satisfying the point tests, a contact passing deletion and both triangles exists for a given side if and only if $\lambda_s=\rho_s$ in \eqref{eq:routes} holds on that side.
It is unique.
\end{prp}
\begin{proof}
Lemma~\ref{lem:act} supplies $l,r$.
Define $\lambda=l(a_{A_1}\ot1)$, $\rho=r(1\ot a_{A_2})$, initially with different domain orders.
Thus $\lambda_s=\lambda$ and $\rho_s=\rho c_X$ in \eqref{eq:routes}.
In the left triangle the coisometry
\[
 W=l(v_{A_1}\ot1)=\lambda(1\ot l)
\]
has Gram $(D_{A_1}\ot1)(1\ot D_{\rm W})$.
Indeed $v_{A_1}^\dagger$ is right $A_1$-linear by the cup formula and right linearity of $v_{A_1}$.
Hence $(v_{A_1}^\dagger\ot1)D_{\rm W}=(1\ot D_{\rm W})(v_{A_1}^\dagger\ot1)$.
This proves the Gram formula and commutation.
Also $WW^\dagger=1$ implies $\lambda\lambda^\dagger=1$.
In the right triangle the same argument gives $W'=r(1\ot w_{A_2})=\rho(r\ot1)$ with the second tree Gram and $\rho\rho^\dagger=1$.

Write $v_X=(\eta_B^\dagger\ot1)D_X$, $w_X=v_Xc_X^{-1}$.
The left inclusion says $(c_{A_1}\ot1)W^\dagger$ is fixed by $1\ot D_X$.
Cap the first leg by $\eta_{A_1}^\dagger$.
Naturality of $c$ and $(\eta_{A_1}^\dagger\ot1)l^\dagger=1$ leave $D_X\lambda^\dagger=\lambda^\dagger$.
Since $\lambda$ is unital, contraction by $\eta_B^\dagger$ gives $v_X\lambda^\dagger=1$.
The two coisometries coincide, as follows by expanding $(v_X-\lambda)(v_X-\lambda)^\dagger$.
The right inclusion applied to $(1\ot c_{A_2}^{-1})(W')^\dagger$, followed by the right cap $\eta_{A_2}^\dagger$, gives $w_X=\rho$.
Hence $\lambda=\rho c_X$.

Conversely take $D_X=\lambda^\dagger\lambda$.
Unitality and coisometry give deletion.
Centrality and the action laws imply
\[
 W=l(1\ot\lambda)(c_{A_1}\ot1),\qquad
 W'=r(\rho\ot1)(1\ot c_{A_2}^{-1}).
\]
Taking Grams and using $\lambda=\rho c_X$ proves the inclusions.
The forward direction fixed the only possible $D_X$.
\end{proof}

Intertwining $D_{\rm W},D_{\rm E}$ implies intertwining $l,r$ by capping.
The converse follows by \eqref{eq:cup} applied to source and target, so adjoints also intertwine.
Restrictions along the incidence maps give both vertical tests.
Thus the maps passing the local tests are exactly the 3-morphisms.
Restricting operations to unitaries would lose even the zero endomorphism of a nonzero simple junction.

\subsubsection{Existence and the choice of insertion}\label{sec:normal}
\begin{cor}[Local recognition]\label{cor:recognition}
The tests recover exactly the normalized presentations in \S\ref{sec:balances}, and every algebraic cell there has such a presentation up to isomorphism.
For fixed normalized exterior the operation category is equivalent as a dagger category to the normalized bi-bimodules.
\end{cor}
\begin{proof}
Lemmas~\ref{lem:reg} and \ref{lem:act} give the products and actions, and Proposition~\ref{prop:triangle} identifies both restrictions.
Conversely use Lemma~\ref{lem:dag} to normalize all actions simultaneously.
Put $P_T=m_T^\dagger m_T$ and take the action Grams as contacts.
The unit gives deletion, the mixed action laws and the cup formulas give the commutators, and the converse in Proposition~\ref{prop:triangle} supplies the last inclusions.
Capping and the cup formulas identify the full spaces of maps in both directions.
\end{proof}
\step{Changing the normalized insertion}
Suppose $m,m'$ come from the same regular projection.
Then $z=m(m')^\dagger$ is unitary and
\[
 m'=z^\dagger m,\qquad z=m(\eta'\ot1)=m(1\ot\eta'),\qquad
 z\eta=\eta',\qquad m'(z\ot z)=zm .
\]
Indeed the two expressions for $z$ follow from the units of $m'$, and central multiplication gives the last formula.
For any unchanged contact Gram the new contraction is $v'=v(z^\dagger\ot1)$ by \eqref{eq:cup} or by commuting $z$ on the regular input through the Gram.
For the latter, $z$ is multiplication by a central element and $v^\dagger v$ is linear over the free left action.
Thus all contact tests remain valid.
On a wall, right linearity gives $v'(z_B\ot z_A)=z_Av$, so $a'z_B=z_Aa$.
On a point use the identity on the point register and transport its regular neighbors.
The comparisons satisfy $z_{23}z_{12}=z_{13}$ by cancellation of the common Gram.
This proves independence for every passing system.
For a point contact one invokes the action law only after the triangle test has identified the restriction.

\subsubsection{From contacts to sewing}\label{sec:products}
A seam between two nonregular sites is determined by a regular site inserted between them.
For the recovered right and left actions $w,v$ the two bond Grams on $XTY$ commute.
Deleting the regular leg on the right by $1\ot v$ compresses their product to
\[
 (1\ot v)(w^\dagger w\ot1)(1\ot v^\dagger)
 =E_T(X,Y)^\dagger E_T(X,Y)=E_T(X,Y).
\]
Deleting on the left gives the same projection by Lemma~\ref{lem:bond}.
Consequently removing a horizontal seam gives $M\ot_{A_2}N$ and removing a regional seam gives $M\ot_{B_2}P$.
Their new contacts are the outer actions and \eqref{eq:stackl}--\eqref{eq:stackr}, respectively.
Appendix~\ref{app:desc} verifies the mixed laws, both matches and normalization, so the quotients again pass the tests.
Proposition~\ref{pr:vert} computes the change of order on exactly these projections.
\step{Nonzero walls}
Write $d(X)$ for the positive spherical dimension of $X$.
For connected $B$, the partial traces over $X,Y$ of right and left actions on $X,Y$ are $d(X)\eta_B^\dagger/\|\eta_B\|^2$ and $d(Y)\eta_B^\dagger/\|\eta_B\|^2$, by connectedness and evaluation at the unit.
Closing \eqref{eq:bond} gives $d(X\ot_B Y)=d(X)d(Y)/\|\eta_B\|^2$.
Setting $X=Y=B$ gives $\|\eta_B\|^2=d(B)$.
Thus two nonzero walls stack to a nonzero wall.
This argument need not apply along a decomposable wall.
Two junctions supported on different summands of $\field\oplus\field$ have zero product over that wall.

\begin{cor}[Spin realization and all exterior maps]\label{cor:spin}
In the string-net presentation the recovered contacts have simultaneous spin representatives and the local map spaces coincide with all exterior operations on point disks.
\end{cor}
\begin{proof}
For interval input, decompose a product of slots by the two-slot splitting bases, rebracket by the three-slot overlaps and take the vacancy component to compute each site space of Definition~\ref{df:spin}.
For disk input use the given vacuum presentation.
In the sewn chart the regular tests are action Grams and the remaining bonds are the preceding compressions.
Proposition~\ref{pr:spin} verifies overlapping supports on the full tensor product.
The open probes of \S\ref{sec:disk} detect exactly the recovered maps, which exhaust \eqref{eq:op} by Lemma~\ref{lem:ops}.
This constructs a common array of spins.
It does not assert that arbitrary overlapping compressed matrices already commute on the original microscopic tensor factors.
\end{proof}
\subsection{Coherence under changes of exterior}\label{sec:coherence}

The adjoint of a normalized quotient identifies its target with a constrained subspace.
It cannot by itself serve as an associator between walls, since the latter is a 2-cell.
We give the comparisons at their actual dimensions.
In graph formulas suppress the shared label, writing $X\odot Y=X\otc{A}Y$ along a wall and $X\star P=\vfus{X}{\otc{B}}{P}$ across a region.
Keep the normalized insertions with regular cells.
One may use all solutions, or choose representatives and transport via the unitaries above.
Keep all junctions.
In particular we do not divide a hom category by its invertible objects.

\subsubsection{The hom bicategories and stacking}
For fixed $B_1,B_2$ the objects of the hom bicategory are rows.
Its arrows are the point replacements and its maps the local operations.
An uninterrupted row supplies its identity arrow, since setting $X=A$, $D_{\rm W}=D_{\rm E}=P_A$ with the existing contacts passes the point tests.
For a chain, either iterated quotient is universal for maps balancing each interior seam.
Indeed a map balanced on the first seam descends, and the second relation descends with it by the mixed law and surjectivity.
Induction removes all seams.
For two bracketing maps $s,t$ from the raw word the associator is $ts^\dagger$.
Both Grams project onto the orthogonal complement of the same kernel, so this is unitary.
Unitors are the actions on a regular neighbor, with inverse induced by the unit insertion.
The pentagon agrees on the raw word, and the triangle reduces to the two balanced actions.
This proves the bicategory axioms.

The identity wall on $B$ repeats $P_B$ with both contacts $P_B$.
Thus it is recovered by continuing the bulk through the proposed row.
Its identity point is obtained in the same way.
Stacking is a homomorphism of hom bicategories.
Its composition constraint is \eqref{eq:chi}, and its identity constraint identifies the stacked regular points with the regular point of \eqref{eq:wall}.
Take the same splitting for these occurrences or use the unique unitary comparing them.
The associativity constraint for this homomorphism is the $2$-by-$3$ shuffle equality proved below.
Its two unit conditions follow from inserting regular units into \eqref{eq:stackl}--\eqref{eq:stackr}.
Identities of maps are unchanged.

\subsubsection{Graph bi-bimodules and changes of wall}
Stacking three walls or inserting the identity wall gives two presentations of the same balanced word.
The argument for chains applies to these quotients too, since the surviving outer contacts are on the outermost factors.
The comparison $f:A_1\to A_1'$ is an algebra isomorphism preserving both incidences.
Indeed pull multiplication back to two copies of the raw stack.
On either bracketing it first shuffles the two copies into ordered pairs, then multiplies at each level.
Expanding a block crossing by the hexagon gives the same shuffle.
The corresponding assertion for the unit and incidences follows by unit insertion.
The comparisons are unitary for the chosen splittings.

For such an $f$ use the register $A_1'$ with right regular contact and left contact Gram of $m_{A_1'}(f\ot1)$.
Denote the corresponding bi-bimodule by
\[
 \Gamma_f={}_f {(A_1')}_{A_1'}:A_1\Rightarrow A_1'.
\]
Its underlying bimodule implements extension of scalars \cite[Prop.~2.36]{XY}.
It passes the triangle tests since $f$ preserves both incidences.
In particular the component of the stack associator is $\Gamma_f$, and both unitors are graph bi-bimodules of the appropriate collapse.
If $g:A_1'\to A_1''$, the map
\begin{equation}\label{eq:graph}
 \Gamma_f\odot\Gamma_g \longrightarrow\Gamma_{gf},
 \qquad [x,y]\longmapsto g(x)y
\end{equation}
is induced by the regular action.
The element notation abbreviates precomposition with the raw quotient.
It is a unitary intertwiner, with inverse induced by inserting the middle unit on the left.
This gives the inverse equivalence $\Gamma_{f^{-1}}$ with both triangle laws by multiplication.
The stack $\Gamma_f\star\Gamma_g$ for vertically composable changes identifies with $\Gamma_{f\star g}$ by \eqref{eq:stackl}--\eqref{eq:stackr} and \eqref{eq:wall}.
This time $f\star g$ is induced by the two maps on raw columns.

\step{Pseudonaturality}
For $X:A_1\Rightarrow A_2$, $X':A_1'\Rightarrow A_2'$, let $f:A_1\to A_1'$, $g:A_2\to A_2'$ be the wall comparisons and $t:X\to X'$ the unitary change of bracket or deletion of a regular level.
On representatives \eqref{eq:stackl}--\eqref{eq:stackr} give
\[
 t\circ l_X=l_{X'}(f\ot t),\qquad t\circ r_X=r_{X'}(t\ot g).
\]
There is a specified 3-cell
\begin{equation}\label{eq:pseudo}
 \Gamma_f\odot X' \ \xrightarrow{\ \sim\ }\ X\odot\Gamma_g .
\end{equation}
Identify both sides with $X'$ with left action pulled back along $f$.
On the left use $l_{X'}$, on the right use $r_{X'}(t\ot1)$.
These descend to unitaries by the regular Gram formula.
This specifies \eqref{eq:pseudo} and its inverse without comparing ill-typed junctions.
Naturality in local operations follows from intertwining.
We verify the composition and unit laws for these comparisons below.

\subsubsection{Modifications and coherence}

We verify that the graphs give the associativity and unit constraints for the positive interchange of \cite[Thm.~3.20, (24)]{XY}.
We use the tricategory axioms in \cite[Def.~3.1.1]{Guthmann}, reading a stack from top to bottom.
The unit homomorphism from the terminal bicategory at $B$ selects the wall $B$, its regular point and the identity map.
Its identity constraint is the identity, and its compositor $B\ot_B B\to B$ is induced by multiplication.
Its two laws follow from associativity and unitality.

Write $e_{f,g}$ for \eqref{eq:graph} and $s_{f,g}:\Gamma_f\star\Gamma_g\to\Gamma_{f\star g}$ for the stacked identification.
Evaluate any parenthesized expression $p$ of graph bi-bimodules recursively by $e$ and $s$.
This gives a unitary $E_p:p\to\Gamma_{f_p}$, where $f_p$ is the corresponding composite wall map.
The graph of the identity is the regular point.
For $\Gamma_f$ take the adjoint inverse $\Gamma_{f^{-1}}$, with unit $e_{f,f^{-1}}^{-1}$ and counit $e_{f^{-1},f}$.
Use the inverse change of presentation in \eqref{eq:pseudo} for the inverse equivalence.

Write $a$ for the stack associator from left to right bracketing and $l,r$ for the two unit collapses.
In the following display a single index $i$ denotes $A_i$, a pair $ij$ denotes $A_i\star A_j$, and $I$ denotes the identity wall at the indicated level.
Read $\odot$ from left to right.
The pentagonator and three unit modifications compare the paths
\[
\begin{aligned}
 \pi:\quad & a_{12,3,4}\odot a_{1,2,34}
 &&\Longrightarrow (a_{1,2,3}\star1_4)\odot a_{1,23,4}\odot(1_1\star a_{2,3,4}),\\
 \lambda:\quad & a_{I,1,2}\odot l_{12}
 &&\Longrightarrow l_1\star1_2,\\
 \mu:\quad & a_{1,I,2}\odot(1_1\star l_2)
 &&\Longrightarrow r_1\star1_2,\\
 \rho:\quad & a_{1,2,I}\odot(1_1\star r_2)
 &&\Longrightarrow r_{12}.
\end{aligned}
\]
The two wall maps in each line agree.
On the original word they give, respectively, the fourfold quotient, the upper action, the two equal maps at the balanced middle seam and the lower action.
For each displayed $p\Rightarrow p'$ use $E_{p'}^{-1}E_p$.
In the convention with the inverse right unitor one takes mates using the unit and counit above.
For example, $\mu$ then compares $(r_1^{-1}\star1_2)\odot a_{1,I,2}\odot(1_1\star l_2)$ with $1_{12}$.

\begin{lem}[Coherence of the graph comparisons]\label{lem:coh}
With the normalized quotients and insertion maps above, these constraints satisfy the tricategory axioms.
\end{lem}
\begin{proof}
The essential compatibility concerns two successive changes in each of two rows.
Write $A_1\xrightarrow{f} A'_1\xrightarrow{f'} A''_1$ above $A_2\xrightarrow{g} A'_2\xrightarrow{g'} A''_2$, separated by $B$.
We can evaluate the graph bi-bimodules by columns, or first apply interchange and then evaluate by rows.
We claim that the following diagram commutes.
\[
\begin{tikzcd}[column sep=1.65em,row sep=2.1em]
 (\Gamma_f\star\Gamma_g)\odot(\Gamma_{f'}\star\Gamma_{g'})
 \arrow[rr,"{\chi}"] \arrow[d,"{s_{f,g}\odot s_{f',g'}}"'] &&
 (\Gamma_f\odot\Gamma_{f'})\star(\Gamma_g\odot\Gamma_{g'})
 \arrow[d,"{e_{f,f'}\star e_{g,g'}}"]\\
 \Gamma_{f\star g}\odot\Gamma_{f'\star g'} \arrow[dr,"{e_{f\star g,\,f'\star g'}}"'] &&
 \Gamma_{f'f}\star\Gamma_{g'g} \arrow[dl,"{s_{f'f,\,g'g}}"]\\
 & \Gamma_{(f'f)\star(g'g)} &
\end{tikzcd}
\]
Write $q'':A''_1 A''_2\to A''_1\ot_B A''_2$ for the final wall quotient.
The two paths have the same target since $(f'\star g')(f\star g)$ and $(f'f)\star(g'g)$ both descend from $q''(f'f\ot g'g)$ on $A_1 A_2$.
Precompose both paths with the column quotient out of $A'_1 A'_2 A''_1 A''_2$.
On the left expand the product by \eqref{eq:wall} and move $g'$ through the crossing by naturality.
On the right use \eqref{eq:chi} and \eqref{eq:graph}.
Both give
\[
 q''\big(m_{A''_1}(f'\ot1)\ot m_{A''_2}(g'\ot1)\big)
 (1\ot\beta_{A'_2,A''_1}\ot1).
\]
Since the column quotient is epic, this proves the identity with both exterior actions.
The same calculation with a column of arbitrary points in place of the second or first graph column gives the left or right action by \eqref{eq:stackl} or \eqref{eq:stackr}.

For three successive changes $f,g,h$ in one row both evaluations give $h(g(x))h(y)z$.
In particular the alternating triples for $f,f^{-1}$ give the two adjunction triangles.
With a point present the two reductions are action associativity on one side and mixed associativity on opposite sides.
An identity graph acts by the regular unitor.
On stacked graphs rebracketing and unit collapse act on the target registers by the corresponding wall maps, since $s$ uses the same quotient as the wall product.

To check \eqref{eq:pseudo} on composites, let $F,G$ be the two ways of bracketing a stack or keeping and deleting an identity level.
Write $t_X:F(X)\to G(X)$ for the change on point registers and $c_F,c_G$ for the composition constraints.
Under the two identifications in \eqref{eq:pseudo}, moving the graph past two consecutive points $X,Y$ in one step or two reduces to
\[
 t_{X\odot Y}c_F=c_G[t_X,t_Y],
\]
where the bracket denotes the induced map of quotients along the intervening wall isomorphism.
Indeed insert the graph unit on the left, retaining arbitrary point inputs.
In the resulting quotient the comparison \eqref{eq:pseudo} sends $[1,x']$ to $[t^{-1}(x'),1]$ by the two regular unitors.
The unit passes through crossings by naturality.
The resulting equality for rebracketing is exactly the $3\times2$ shuffle of \S\ref{sec:coh}, while the compositor law itself is the $2\times3$ shuffle.
For a unit level insert the regional unit in each column, a section of the vertical unitor, leaving the same maps on the remaining rows.
For identity points the comparison reduces to the regular actions.
This proves the composition and identity laws for pseudonaturality.
For any path of changes the same argument leaves the composite change of point registers.
The two paths for each of $\pi,\lambda,\mu,\rho$ agree by the chain and unit calculations of \S\ref{sec:coh}, and inverse changes cancel.
This proves naturality of the modifications, including the adjunction maps.

Finally, on graphs $X=\Gamma_k$, $X'=\Gamma_{k'}$ in \eqref{eq:pseudo} we have $k'f=gk$ and $t=g$ on target registers.
The entire final regular factor is retained, since the maps are right linear.
The two evaluations are precisely $e_{f,k'}$ and $e_{k,g}$.
Consequently every elementary constraint $d:p\to p'$ in a diagram of graphs satisfies $E_{p'}d=E_p$.
This remains true inside a larger expression by composing evaluations with $e$ or $s$, and changing their order uses the interchange identity just proved.
The equality also holds for inverses and hence for mates.
Both pastings in the five-wall equation therefore telescope to $E_{\rm out}^{-1}E_{\rm in}$.
The two remaining equations use the words $(A_1,I,A_2,A_3)$ and $(A_1,A_2,I,A_3)$.
Besides $\pi$ they involve $\lambda,\mu$ and $\mu,\rho$, respectively.
Balance identifies the two deletions at each internal seam, so the same cancellation proves both equations.
\end{proof}

\subsection{Proof of the reconstruction theorem}
Send a regular bond to its recovered product, a row to the product with its two incidences, a point to its horizontal actions and a local operation to its matrix on the registers.
Fix the same normalized insertions and splittings of the constrained ranges in both presentations.
By \S\ref{sec:products} the seam contractions then give the very quotients used in the algebraic products.
The regular points, graph actions, \eqref{eq:graph}, \eqref{eq:pseudo} and the evaluations of Lemma~\ref{lem:coh} are preserved by this assignment.
Thus the structural comparisons can be taken to be identities in these presentations.
For other splittings and isomorphic presentations $s_X$, the comparison $c$ is uniquely determined by $c\,q'(s_X\ot s_Y)=s_{X\ot_T Y}q$.
The same equations follow by precomposition with the quotient maps.

By Corollary~\ref{cor:recognition} the functor on each category of points is fully faithful and essentially surjective.
Every separable wall between normalized regions has a normalized representative with the incidences transported along the algebra isomorphism.
Its graph and inverse graph still give an equivalence even when that isomorphism is nonunitary.
This proves local biequivalence.
Finally every condensable region has a normalized representative.
A region isomorphism $f:B\to B'$ gives the regular wall $B'$ with incidences $f,1$ and the inverse wall $B$ with incidences $f^{-1},1$.
Their stacks collapse by the regular actions, giving the required equivalences via graphs.
This proves essential surjectivity up to equivalence of objects and hence the linear triequivalence.
\hfill$\square$

A 3-isomorphism is an invertible intertwiner.
A junction equivalence has an inverse under the wall seam, witnessed by 3-isomorphisms to the uninterrupted rows.
Region equivalence is witnessed by walls in both directions and junction equivalences from their stacks to the identity walls.
These are tests by sewing, with the witnesses retained.
Taking isomorphism classes at each step would remove the very automorphism groups that the higher theory records.

\subsection{Compatibility with module realization}\label{sec:triangle}
\providecommand{\LMod}{\operatorname{LMod}}
Use the braided category $\CC$ recovered with its orientation.
Restrict $\mathrm{Mod}_2$ of \cite[Thms.~3.61 and~3.62, Def.~3.15]{XY} to the separable part of $\Mrt_{E_2}(\CC)$ with condensable regions and separable walls.
Here $\LMod^{\mathrm{fin}}(\CC)$ uses finite left $\CC$-module categories and right exact module functors.
In particular $\CC_B$ denotes all right $B$-modules, including those that are not local.

\begin{cor}[Module realization]\label{cor:triangle}
Let $R$ be reconstruction for the complete vacuum experiment and $L$ a choice of inverse realization.
The following triangle commutes up to coherent equivalence.
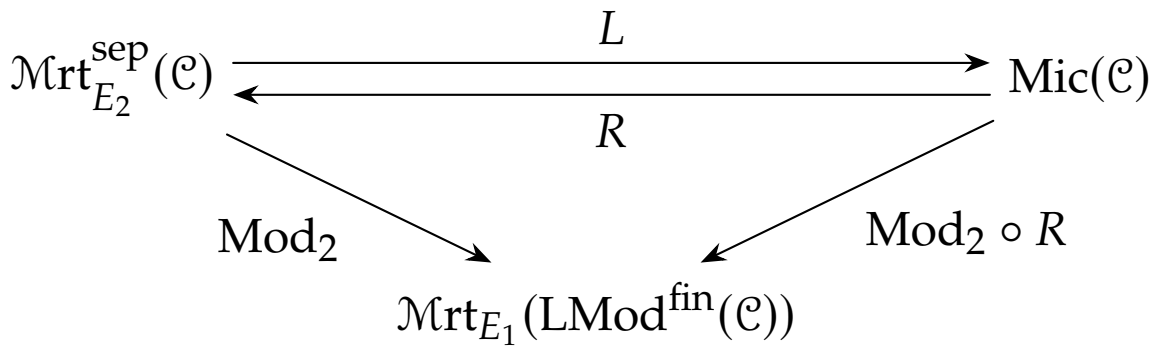
\[
\begin{tikzpicture}[baseline=(current bounding box.center)]
\node (a) at (-3.2,0) {$\Mrt_{E_2}^{\mathrm{sep}}(\CC)$};
\node (b) at (3.2,0) {$\Mic(\CC)$};
\node (c) at (0,-1.55) {$\Mrt_{E_1}(\LMod^{\mathrm{fin}}(\CC))$};
\draw[->] ([yshift=3pt]a.east)--node[above]{$L$}([yshift=3pt]b.west);
\draw[->] ([yshift=-3pt]b.west)--node[below]{$R$}([yshift=-3pt]a.east);
\draw[->] (a)--node[below left]{$\mathrm{Mod}_2$}(c);
\draw[->] (b)--node[below right]{$\mathrm{Mod}_2\circ R$}(c);
\end{tikzpicture}
\]
The lower arrows take values in the representable part with the ambient $\CC$-action and both endpoint actions.
\end{cor}
\begin{proof}
Apply $\mathrm{Mod}_2$ to the comparison $RL\simeq 1$.
Explicitly $B$ gives $(\CC_B,\ot_B)$, $A:B_1\to B_2$ gives the $\CC_{B_1}$--$\CC_{B_2}$ bimodule category $\CC_A$, and $M:A_1\Rightarrow A_2$ and $f:M\to N$ give $-\ot_{A_1}M$ and $-\ot_{A_1}f$.
For $U\in\CC_A$ the upper and lower restrictions are $r_U(1\ot i_1^A)\beta^{-1}_{U,B_1}$ and $r_U(1\ot i_2^A)$.
Horizontal composition is the associator of the two successive relative products.
For $M:A_1\Rightarrow A_2$ above $P:A_4\Rightarrow A_5$ with shared region $B_2$, put $A_{ij}=A_i\ot_{B_2}A_j$.
The wall comparison $\CC_{A_1}\boxtimes_{\CC_{B_2}}\CC_{A_4}\simeq\CC_{A_{14}}$ sends $U\boxtimes V$ to $U\ot_{B_2}V$.
Under this comparison and its counterpart for $A_{25}$ the map of right $A_{25}$-modules
\[
 (U\ot_{B_2}V)\ot_{A_{14}}(M\ot_{B_2}P)
 \xrightarrow{\ \sim\ }(U\ot_{A_1}M)\ot_{B_2}(V\ot_{A_4}P)
\]
is induced by $1_U\ot\beta_{V,M}\ot1_P$ \cite[Prop.~3.70 and proof of Thm.~3.61]{XY}.
Thus the same positive interchange descends through both balances.
Naturality and the hexagons preserve the ambient and endpoint actions, with the mixed square given by the braid relation.
Regular insertions give the unitors, and the graph of a wall isomorphism acts by extension of scalars.
The higher comparisons are the images of the reconstruction comparisons under the same $3$-functor.
\end{proof}
The direct comparison for finite-width walls in Corollary~\ref{cor:fold} concerns the hom bicategory at the unmodified vacuum and composition along the wall.
The triangle uses reconstruction for the full specified experiment.
\section{Bounded representatives and finite-width walls}\label{sec:bounds}

The completion can be generated with a bound on the registers used to find basic cells.
Until \S\ref{sec:finitewidth}, dimensions refer to the positive spherical dimensions in $\CC$.
Put
\[
 \Omega=\bigoplus_{i\in\Irr\CC}i,\qquad
 W=\bigoplus_{i\in\Irr\CC} i^{\oplus\lfloor d_i\rfloor}.
\]
To compute $\Omega$ in the interval experiment one need not guess a maximum amplification in \eqref{eq:transport}.
Form the induced register of the sum of the vacuum edge simples using \cite[Theorem 8.2]{Kir}.
Its underlying object is $\bigoplus_{i,j\in\Irr\CS}i j i^*$.
By adjunction every central simple is a summand.
Split the finite algebra of transport-preserving endomorphisms, once per simple block.
In the disk experiment the full opening plays the same role.
The fusion matrices give the positive dimensions.

\begin{thm}[Bounded representatives]\label{thm:bounded}
Every region is supported on a summand of $W$.
Every nonzero wall is equivalent by invertible bi-bimodules to a finite block sum of walls each supported on a summand of $W$.
For fixed $A_1,A_2$ every simple bi-bimodule occurs inside $A_1\Omega A_2$ with its free horizontal contacts.
A finite-dimensional $C^*$-algebra constructed from those contacts and the endpoint tests recovers the point category with all multiplicities.
\end{thm}
\begin{proof}
For a connected separable $B$ the right regular module is simple since its endomorphisms are $\Hom(\one,B)$.
By free adjunction $\dim\Hom(i,B)$ is the multiplicity of $B$ in $iB$ as right module.
Taking dimensions in $\CC$ bounds this multiplicity by $d_i$.

\step{Reducing a wall}
Use the internal endomorphism construction of module category theory \cite{Ost}.
We detail its compatibility with both incidence maps.
The right $A$-modules are finite semisimple by the free splitting in Lemma~\ref{lem:dag}.
Group the simple modules into components under taking summands of $iP$ for $i\in\Irr\CC$.
Rigidity makes adjacency symmetric.
The regular right module splits as $\bigoplus_j A_j$ by these components.
Each $A_j$ is a right ideal and $m_A(A\ot A_j)$ lies in $A_j$ because it is a module image from the same component.
Thus the summands are two-sided ideals, cross products vanish, and the projections of the unit give their units.
Every component occurs because free modules generate.
Projecting the incidences gives the block wall structures.
The multiplication section restricts to each block.

Work in a single block and again call it $A$.
Choose a simple right module $P$.
Every right module is a summand of $YP$ for some $Y\in\CC$ by the component condition.
Represent the functor $Y\mapsto\Hom_A(YP,N)$ by $[P,N]$ in $\CC$, explicitly the direct sum of the simples with these multiplicity spaces.
Let $T=[P,P]$, with multiplication by composition, and let $Q=[P,A]$.
Evaluation makes $P$ a $T$--$A$ module and $Q$ an $A$--$T$ module.
The maps
\[
 [P,N]\ot_T P\longrightarrow N,\qquad
 N\ot_A Q\longrightarrow [P,N]
\]
are isomorphisms.
For the first, use $N=YP$, where $[P,YP]\simeq YT$ by rigidity and the map is the regular algebraic unitor.
Pass to retracts.
For the second use the map adjoint to action after evaluating $QP\to A$.
It is the same rigidity identification for $N=YA$, and again pass to retracts.
Thus $Q\ot_T P\simeq A$ and $P\ot_A Q\simeq T$ as bimodules by naturality and the two actions.
This argument uses ordinary algebraic coequalizers.
Conjugating by $P,Q$ gives inverse equivalences between the $A$- and $T$-bimodule categories by associativity of the quotients.
The former is semisimple.
Hence the epimorphism $m_T$ splits as a bimodule map, so $T$ is separable.
Its multiplicity of $i$ is $\dim\Hom_A(iP,P)\le d_i$ by simplicity of $P$ and positivity of dimension.
It is connected.

\step{Transporting an endpoint}
Fix $s$, write $B=B_s$, $c=c^s$ and $a=a_A^s$.
On any right module $N$ define
\[
 b_N=r_N(1\ot a)c_N:BN\longrightarrow N .
\]
It is right $A$-linear with the ordinary right action on $BN$.
Indeed after moving $B$ past $N$ the claim reduces to $m_A(1\ot a)c_A=m_A(a\ot1)$.
It is natural for module maps.
Its unital action law follows by expanding $c_{BN}$ and using commutativity of $B$ to exchange the two multipliers.
For a spectator $Y$ it satisfies
\[
 b_{YN}=(1_Y\ot b_N)(c_Y\ot1_N).
\]
Represent $b_P$ by $a_T:B\to T$.
The action law and the definition of composition in $T$ make $a_T$ an algebra map.
Apply naturality to $\mathrm{ev}:TP\to P$ and use the spectator formula.
By representability this gives $m_T(a_T\ot1)=m_T(1\ot a_T)c_T$.
The equality $\mathrm{ev}(a_T\ot1)=b_P$ is exactly matching on $P$.
For $Q$ compare its routes after evaluating on $P$.
The left route gives $b_A(1\ot\mathrm{ev}_{Q})$ for $\mathrm{ev}_{Q}:QP\to A$, while the right gives $\mathrm{ev}_{Q}(1\ot b_P)(c_Q\ot1)$.
Naturality makes them equal.
Representability then proves matching on $Q$.
This works for both signs on the same inverse pair.
The two evaluation isomorphisms are bimodule maps, so they are 3-isomorphisms in the required hom bicategory.
Normalize as in \S\ref{sec:normal} and take the block sum of the equivalences.

\step{Finding every point by one finite calculation}
For the given exterior form $F=A_1\ot\Omega\ot A_2$ and solve the two horizontal intertwining equations for the finite $C^*$-algebra $D=\End_{A_1\text{-}A_2}(F)$.
Split one minimal projection from each simple block.
On its image test the two triangles, or use the unique candidate from Proposition~\ref{prop:triangle}.
Keep the full central support of precisely the passing blocks, say $z\in D$.
The test is invariant under bimodule isomorphism by naturality of the two routes.
Every simple horizontal bimodule is a summand of $F$, since free adjunction gives a nonzero map from $A_1 i A_2$ for a constituent $i$ of its underlying register.
Matching is inherited by summands and sums, so simple matched objects are precisely the passing horizontal simples.
Consequently $\Jcat$ is equivalent to the category of finite right modules over $zD$, via $\Hom_{A_1\text{-}A_2}(zF,-)$.
The zero algebra gives just the zero object.
\end{proof}

\noindent In particular, the same register $W\Omega W$ bounds the search for individual simple points between the reduced wall blocks.
For direct sums of walls, splitting by the left and right block units decomposes a point into its matrix of block components.
Repetitions of one block only enlarge those matrices.
The bound is on sizes of representatives up to the stated completions.
It neither discretizes the entries of projection matrices nor bounds the length of a circuit that compiles a given extended sample.

This supplies an explicit finite algorithm for given algebras and incidence maps.
A size bound alone supplies neither a discrete list of unknown matrices nor a procedure recognizing arbitrary Hamiltonians.
\subsection{Completeness of a restricted collection of defects}
Fix an oriented complete reference theory.
Suppose a smaller collection of experiments comes with compatible maps to this theory, is closed under the required compositions and includes the structural comparisons.
For its comparison to be a triequivalence the following conditions are necessary and sufficient.
\begin{enumerate}
\item Every reference region is equivalent by inverse walls to one in the collection.
\item For each represented pair of regions, every wall between their images is equivalent by inverse junctions to a represented wall.
\item For each represented pair of parallel walls, the point functor reaches every point up to isomorphism and is bijective on every vector space of local maps.
\end{enumerate}
This follows by applying the local biequivalence criterion successively.
The order matters.
An unobserved region equivalent to an observed one can be harmless.
Omitting witnesses or restricting maps between the surviving representatives can change the theory.

In a semisimple exterior the admitted probes, after sums and splittings, suffice exactly if their total support meets every simple block, provided all their corner maps are retained.
Indeed a nonzero projection in a full matrix block generates every finite module of that block by amplification and splitting.
A missing block has zero maps from every admitted probe.
This is a central support test on the \emph{full} rim algebra.
Its center by itself retains only the block names.
For instance the same simple appearing once or twice has the same support but endomorphism spaces of dimensions one and four.
Adding complete layers, changing complete rims by the bimodules of operations between them and changing orthonormal bases preserve the result.
The composition maps of the two rim bimodules are isomorphisms by matrix evaluation on each block.
No preferred matrix sizes follow.

\step{Dependence on the allowed modifications}
Even over the trivial reference $\CC=\mathrm{Hilb}_{\rm fd}$, observing only the identity wall and closing its points under sums and splittings leaves a single wall up to equivalence.
This smaller collection does not allow block sums of walls.
Allowing the regular bond of $\field\oplus\field$ adds a wall inequivalent to it.
Its identity point has a two-dimensional endomorphism algebra, versus one dimension for the trivial wall.
An equivalence of walls would preserve this invariant.
The vacuum data alone therefore do not specify which wall completion is available.
\step{Equivalence of presentations}
Isomorphic algebra presentations need not be unitarily isomorphic.
Give $M_2(\field)$ the metric $\langle x,y\rangle=\operatorname{Tr}(H x^*y)$ with positive diagonal entries $h_i$ and $\sum_i h_i^{-1}=1$.
Then $m^\dagger E_{ij}=\sum_k h_k^{-1}E_{ik}\ot E_{kj}$ is a bimodule section.
The metrics $H=\operatorname{diag}(2,2)$ and $\operatorname{diag}(3,3/2)$ give special presentations with squared unit norms $4$ and $9/2$.
There is no unitary unital algebra isomorphism between them.
This freedom changes the Gram data, unlike changing the insertion for one fixed Gram.

A unitary identification of the ordered compressed algebras preserving their embeddings transports the vacancy equations, the register transport and all subsequent tests.
For a different choice of solution, Theorem~\ref{thm:threeintervals} gives a monoidal equivalence of the resulting fusion categories.
Its induced braided equivalence carries the oriented tests into one another.
If $q,q'$ split the same projection, $q'q^\dagger$ is the unique unitary taking one quotient map to the other.
Together with the change of insertion and \eqref{eq:pseudo}, this proves independence up to triequivalence.
There need not be a preferred equivalence.
For example, in a vacuum with a nontrivial symmetry permuting sectors, naming one sector can break that symmetry.
Nor is a circuit between two states by itself an identification of all ordered compressed algebras and allowed modifications.

\subsection{Finite-width walls}\label{sec:finitewidth}

Ma, Yue and Lan construct a fusion spin chain from a $Q$-system and specify a boundary by a right $Q$-module in a module category \cite[Defs.~4.2 and~4.10]{MYL}.
Here we start with the local projections of a strip and ask when they determine a regular wall algebra without a given insertion or deletion.
Counting states on a closed wall can miss what happens on an open segment.
For example, the commuting constraint allowing binary pairs $00,01,11$ has two configurations on any ring but $n+1$ on an interval of length $n$.
Every position of the step from zero to one survives arbitrarily long extensions.

Keep the square-lattice string net of $\CS$ unchanged on both sides of a straight bi-infinite strip of bounded width.
Assume uniformly bounded spin dimensions, interaction range and local term count, commuting orthogonal projections and nonzero joint ranges on all finite windows.
Compress the two exteriors separately, retaining their actions on the strip.
The boundary calculation of \cite[Thm.~4.8 and Rem.~4.9]{JNPW} gives a chain in $\CD=\CS^{\mathrm{rev}}\boxtimes\CS$, with tensor order reversed on the upper side.
After blocking and imposing the checks internal to each cell, we have objects $X_i$ of bounded dimension and commuting bonds $P_i\in\End_{\CD}(X_iX_{i+1})$.
For an interval $I$ let $K_I$ be the image of the product $\Pi_I$ of its internal bonds.
Its positive categorical dimension counts multiplicities in $\CD$ with fixed weights, excluding the spectator bulk.

Add $r$ cells at both ends of $I$ to form $I^{+r}$.
The supports of $\tr_{\mathrm{buffers}}\Pi_{I^{+r}}$ decrease with $r$ and stabilize on each finite $I$.
Their limiting images $K_I^\circ\subseteq K_I$ retain the support of arbitrarily long extensions.
Support is uniform if one buffer size suffices for all $I$.
Then adjoining the buffers to $K_I^\circ$ and imposing the original checks meeting either buffer recovers the raw space $K_{I^{+r}}$.

\par\smallskip
\noindent\textbf{Strip criterion} (Theorem~\ref{thm:strip}).
For a periodic strip the supports stabilize uniformly, and
\[
  \sup_I d(K_I)<\infty
\]
is necessary and sufficient for the supported system, after a finite blocking, to have a single regular bond $m^\dagger m$ for a special dagger Frobenius algebra in $\CD$.
The identification preserves all aligned interval inclusions.
Without periodicity, assuming uniform support, the same bound characterizes reduction to regular stretches with finitely many point replacements by bounded local splittings and regroupings retaining the end factors.
The choices of these local moves can depend on the entire strip.
The bound alone does not guarantee uniform support.
Impose equality of neighboring bits and pin spins to zero with unbounded gaps.
All open dimensions are at most two, but a one in the middle of a gap survives until the buffer reaches a pin.

\smallskip
To see why, first observe that tracing the two buffers changes the support only through restrictions at the two ends.
By \eqref{eq:trim} these restrictions come from decreasing sequences of projections at single sites.
Periodicity leaves finitely many such sequences, hence a common stabilization depth.
To prove the dimension criterion, Appendix~\ref{sec:strip} counts the ways a segment can continue.
At a cut take the module category generated by the last supported cell under left tensoring and splitting projections, retaining the arrows intertwining the outgoing bond.
Appending a cell and projecting onto the bond image gives a module functor.
Both marginals of the supported bond are faithful, so its multiplicity matrix has no zero rows or columns.
The entry sum of a product of successive matrices counts paths and is bounded by $d(K_I^\circ)\sum_{s\in\Irr(\CD)}d(s)$ on the corresponding interval.
Branching increases the path count, and reversing the count detects mergers.
Thus only finitely many steps can fail to be equivalences.
Between exceptions we can transport all cuts to a common module category.
Splitting each cell at a fixed reference cut and regrouping across the old cuts then leaves copies of one regular algebra between the two end factors.

For a periodic strip there are no exceptions.
Block one period into a cell.
The powers of the resulting module autoequivalence have constant endomorphism dimension in a finite semisimple category, hence finitely many isomorphism classes.
Some power $q>0$ is therefore isomorphic to the identity.
Taking $q$ periods per block identifies the constrained space of two blocks with one block, and the inclusion into the tensor product gives $m^\dagger$.
Naturality, also on adjoints, gives associativity and the Frobenius law, and the faithful marginals supply the unit.
Conversely iterated multiplication identifies each regular interval with one copy of the algebra.
Incomplete blocks, finitely many fixed junctions and the uniform end buffers change the dimension bound by at most a fixed factor.

The open-interval bound has an equivalent formulation in terms of measurements.
For some fixed $r$, or equivalently for every fixed $r$, the compressions of $\End_{\CD}(K_I)$ to $K_{I^{+r}}$ must span spaces of uniformly bounded dimension.
Scalar compression also forces uniform support.
For ordinary spin chains even with noncommuting interactions, scalar compression forces commuting supported projections after blocking (Theorem~\ref{thm:scalar}).
A spectral gap alone cannot replace this exact condition (Proposition~\ref{prop:gapped}).

To recover $\M(\fZ(\CS))(\one,\one)$ take \emph{all} periodic strips satisfying the bound with their supported interiors, arbitrary finite commuting replacements between regular leads, and all folded local intertwiners, allowing changes of presentation, finite sums and summands.
Capping with the two regular units identifies the replacements with bimodules and the maps with bimodule intertwiners.
Composition along the strip is the relative tensor product.
Morita duality between $\CD$ and $\fZ(\CS)$ then gives the claimed hom bicategory (Corollary~\ref{cor:fold}).
The comparison keeps both exterior vacua fixed.
\section{The microscopic meaning of matching centers}\label{sec:centers}
Fix a physical junction and vary the charge approaching it through either adjacent wall.
Fix condensable algebras $B_1,B_2$ and separable wall algebras $A_1,A_2:B_1\to B_2$ in compatible normalized presentations.
The input is a physical junction $J$ specified by its local constraints.
Only the proof uses its bi-bimodule $M\in\Jcat$ and its action maps.

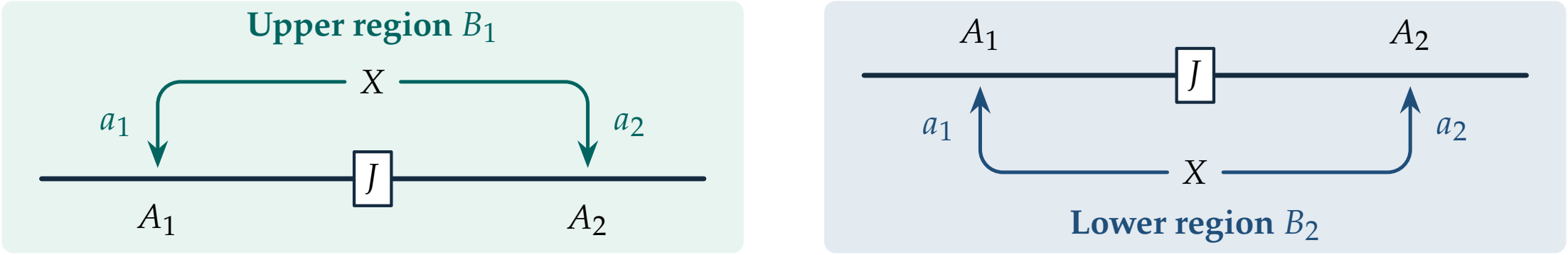
\figstart
\begin{tikzpicture}[x=1cm,y=1cm]
\foreach \off/\sign/\col/\txt/\b/\bg in {0/1/sea/Upper/1/mist,7.65/-1/hmLineGreen/Lower/2/{hmLineLightBlue!25}}{
\begin{scope}[shift={(\off,0)}]
\fill[\bg,rounded corners=3pt] (-3.45,-1.17) rectangle (3.45,1.17);
\draw[wall](-3.08,{-0.48*\sign}) -- (3.08,{-0.48*\sign});
\node[port] at (0,{-0.48*\sign}) {$J$};
\node[\col,font=\bfseries\small] at (0,{.92*\sign}) {\txt\ region $B_{\b}$};
\node at (0,{.42*\sign}) {$X$};
\foreach \sg/\ind in {-1/1,1/2}{
\draw[->,draw=\col,line width=.94pt,rounded corners=6pt] ({.26*\sg},{.42*\sign})--({2*\sg},{.42*\sign})--({2*\sg},{-.38*\sign});
\node[\col] at ({2.39*\sg},{0.02*\sign}) {$a_{\ind}$};
\node at ({2*\sg},{-.86*\sign}) {$A_{\ind}$};
}
\end{scope}}
\end{tikzpicture}
\figend
\noindent
In each panel one charge has two routes to the same final patch with the same exterior.

\begin{dfn}[Absorptions and the two routes]\label{mc:d:test}
Use complete free cuts and aligned patches with a tested collar and a spare layer.
Use the operations of \eqref{eq:op}.
Use $s=l$ above and $s=r$ below, with $B_l=B_1$, $B_r=B_2$.
The homogeneous probes form $\CD_s=\CC_{B_s}^{\loc}$, the braided fusion category of local right modules with unit $B_s$ \cite[\S3.5]{DMNO}.
Let $I_i$ be an unbroken segment of wall $A_i$.
For a probe $X\in\CD_s$ write $X\rgt N$ for stacking $X$ above a patch $N$ and $N\lft X$ for stacking it below.
Set
\[
 \W_i^l(X)=\LL(X\rgt I_i,I_i),\qquad
 \W_i^r(X)=\LL(I_i\lft X,I_i).
\]
Keep regular rows on the output so the exterior matches.
Starting opposite $J$ in the row adjacent to $I_1,J,I_2$, move $X$ to $I_i$ and apply $a_i\in\W_i^s(X)$ there.
With regular neighbors understood, the resulting $R_i^s(a_i)$ maps $X\rgt J$ or $J\lft X$ to $J$.
Retain the space of compatible pairs
\begin{equation}\label{mc:eq:kernel}
 \Pairs_J^s(X)=\{(a_1,a_2)\in\W_1^s(X)\oplus\W_2^s(X)\mid R_1^s(a_1)=R_2^s(a_2)\}.
\end{equation}
\end{dfn}
A ribbon is a sequence of constrained operations along an aligned strip.
We allow coherent comparison and postselection.
We do not claim unitary string operators commuting with every Hamiltonian term on the full spin space.

The ordinary center $Z(\TT_a)$ of the tube algebra $\TT_a=\LL(\PP_a,\PP_a)$ records sector blocks of a patch $\PP_a$ with one opening (\S\ref{sec:states}).
The Drinfeld center $\fZ(\CS)$ supplies the ambient charges and braiding.
The two matching centers retain the compatible wall endpoints in that category.
\begin{thm}[Matching centers from absorptions]\label{mc:thm:main}
For the experiment of Definition~\ref{mc:d:test} the contravariant linear functors $\W_i^s,\Pairs_J^s$ on $\CD_s$ are represented by commutative algebras $\Wh_i^s,\Ph_s$.
The coordinate maps of \eqref{mc:eq:kernel} induce algebra maps $\widehat p_i^s:\Ph_s\to\Wh_i^s$.
With the given realization of the probes, the following diagram of algebras over $B_s$ in $\CC$ commutes.
Its vertical arrows are canonical isomorphisms.
\begin{equation}\label{mc:eq:answer}
\begin{tikzcd}[column sep=3.6em,row sep=2em]
 \Wh_1^s \arrow[d,"\sim"'] &
 \Ph_s \arrow[l,"{\widehat p_1^s}"'] \arrow[r,"{\widehat p_2^s}"] \arrow[d,"\sim"] &
 \Wh_2^s \arrow[d,"\sim"] \\
 Z_1^s(A_1) & S^s(M) \arrow[l,"{p_1^s}"] \arrow[r,"{p_2^s}"'] & Z_1^s(A_2)
\end{tikzcd}
\end{equation}
Here $S^s(M)$ is the matching center of \cite[Def.~3.6]{XY}.
The data are one complete collar test per operation, the two transports and sewing with all simple probe splittings.
The diagram is invariant under the complete enlargements and aligned refinements of \S\ref{sec:limits}.
\end{thm}

\subsection{Measuring the two paths}
By Lemma~\ref{lem:ops} and the homogeneous reduction in \S\ref{sec:coh}, complete homogeneous openings with finite sums and projection splittings realize all local probes and their maps.
Here locality is exactly the condition $l_X=r_X\beta_{B_s,X}=r_X\beta^{-1}_{X,B_s}$.
For a composite patch use the projection on a finite sum of open collars supplied by Proposition~\ref{pr:core}.
Thus \eqref{eq:op} applies also to sectors selected by these projections.
An unbroken wall supplies the regular object by \eqref{eq:unit}.

To move a probe by one cell, use the regular unitors
$X\T B_s\to X\to B_s\T X$, or the inverse, in the homogeneous row.
They are the regular strip reductions of \S\ref{sec:disk}.
Their composition fixes the phase of the move, using only the homogeneous region.
For every replacement satisfying \eqref{eq:op}, both $O\ot1$ and $O^\dagger\ot1$ preserve the respective extended subspaces.
Beyond the collar all further checks are on untouched spins.
Substitution therefore implements the move and the two absorptions on the same larger sample by Proposition~\ref{pr:sub}.
This also proves naturality under precomposition by a probe map.
The triangle identities give the same transport after subdividing a regular segment.

\step{A ribbon with a retained partner}
One may start with the regional vacuum.
Above $J$, create $X^\vee\T X$ using a coevaluation $b:B_s\to X^\vee\T X$, transport $X$ and keep the other charge.
A route $O:X\rgt J\to J$ now gives
\[
 J\xrightarrow{b\rgt1} X^\vee\rgt(X\rgt J)
       \xrightarrow{1\rgt O}X^\vee\rgt J .
\]
Act on this map with $X$ and contract $X\T X^\vee\to B_s$.
The triangle identity recovers $O$.
Below $J$ use $X\T X^\vee$ on the right and the opposite duality maps.
These creations and contractions are homogeneous operations by the same completeness result.
Consequently the ribbon comparison is faithful even with no incoming charge at the outer cut.

Solve \eqref{eq:op} on each wall separately.
For a simple $x$ put $O_x(a)=R_1^s(a_1)-R_2^s(a_2)$.
The quadratic form $a\mapsto\Tr(O_x(a)^\dagger O_x(a))$ on pairs of solutions, traced over the full constrained input, has null space $\Pairs_J^s(x)$.
It tests relative phases as well as multiplicities.
The only operation inserted at $J$ is the identity.

For the inclusions $i_P,i_Q$ of constrained spaces into their patch spin spaces, $i_Q O i_P^\dagger$ realizes $O$ locally.
For the two histories $H_i=R_i^s(a_i)$ choose $c>0$ bounding both norms.
Each $C_i=H_i/c$, extended by zero, is a contraction.
It can be realized with a success flag and failure operator $(1-C_i^\dagger C_i)^{1/2}$.
Control the histories by a qubit prepared in $|+\rangle$ with the same successful output space.
On an input state $\rho$ the probability of success and the $|-\rangle$ outcome is
\[
 \frac{\Tr\bigl(O_x(a)\rho O_x(a)^\dagger\bigr)}{4c^2}.
\]
Thus a full-support input detects every nonzero difference.
Only the successful branches enter the comparison, and they obey the collar equation.
\subsection{Sewing absorptions}
For $F=\W_i^s$ or $\Pairs_J^s$ take
\begin{equation}\label{mc:eq:sum}
 H_F=\bigoplus_{x\in\Irr(\CD_s)} F(x)\ot_{\field}x .
\end{equation}
Here the vector spaces specify multiplicities.
For $t:X\to x$, send $v\ot t$ to $F(t)v$ to obtain $\Hom_{\CD_s}(X,H_F)\to F(X)$.
This is an isomorphism on simples and hence on all sums and retracts.
This gives $\Wh_i^s=H_{\W_i^s}$ and $\Ph_s=H_{\Pairs_J^s}$, with the two legs given by coordinate projection on each multiplicity space.

For $a\in\W_i^s(X)$ and $b\in\W_i^s(Y)$ use the following absorptions of $X\T Y$, with associators understood.
\begin{equation}\label{mc:eq:sew}
 a*b=
 \begin{cases}
 a(1_X\rgt b),&s=l,\\
 b(a\lft 1_Y),&s=r .
 \end{cases}
\end{equation}
The nearer probe is $Y$ above the wall and $X$ below it.
For pairs, sew on each wall separately.
Indeed substituting the two absorptions in column $i$ and transporting the probe bundle gives $R_i^l(a)(1_X\rgt R_i^l(b))$ above and $R_i^r(b)(R_i^r(a)\lft1_Y)$ below.
Transport of the pair splits into two unit moves by the triangles.
Apply naturality of interchange in the two stacked rectangles to slide the farther move past the nearer absorption (\S\ref{sec:coh}).
Thus equality of the two routes for each factor implies equality for the product.
Associativity follows by nesting three absorptions in the same order, and both routes for regular absorption of $B_s$ are identities by the unit laws.
For every fusion basis map $t:z\to x\T y$ the matrix coefficient of multiplication in \eqref{mc:eq:sum} is $F(t)(a*b)$.
This determines the product, including its phases, and makes the two legs unital algebra maps.

\begin{lem}[One wall]\label{mc:lem:wall}
The wall representative $\Wh_i^s$ identifies with $Z_1^s(A_i)$ as a local $B_s$-algebra, with its prescribed map from $B_s$.
\end{lem}
\begin{proof}
Write $A=A_i$, $m=m_A$, $h=h_A$, and $j:B_s\to A$ for the incidence.
By Lemma~\ref{lem:ops} and \eqref{eq:stackl}--\eqref{eq:stackr} the maps solving \eqref{eq:op} are exactly the wall bimodule intertwiners of the stack.
Both regional actions are restrictions of the wall actions, so every such intertwiner preserves them simultaneously.
Pulling back along the vertical quotient $q$ gives
\begin{equation}\label{mc:eq:wall}
\begin{array}{c|c|c|c}
 s & a q & \text{other wall action} & \text{balance}\\ \hline
 l & m(f\ot1) & m(f\ot1)\beta_{A,X}=m(1\ot f) & f r_X=m(f\ot j)\\
 r & m(1\ot f) & m(1\ot f)\beta_{X,A}=m(f\ot1) & fl_X=m(j\ot f).
\end{array}
\end{equation}
Indeed the untwisted action is on the right above and on the left below.
Inserting $h$ on that side gives $f:X\to A$ and forces the displayed form of $a q$.
The other action crosses $A$ past $X$ above, and $X$ past $A$ below.
Evaluating its intertwining equation and the balance on the regular unit gives the last two columns.
Conversely multiplying back the regular input proves both equations by associativity.
Below, $l_X=r_X\beta_{B_s,X}$ and centrality of $j$ turn the balance into $f r_X=m(f\ot j)$.
The middle identities in \eqref{mc:eq:wall} are the test-object conditions for $f$ to factor uniquely through $Z_1^s(A)\hookrightarrow A$ \cite[(6), Prop.~2.39 and Lemma~4.10]{XY}.
Indeed transposing the two sides gives an equalizer, closed under the unit and product by associativity and the hexagon.
The balance says precisely that the factor is $B_s$-linear, since the inclusion preserves the $B_s$-action and is monic.
The center is local over $B_s$ since its multiplication is commutative and $j$ factors through it.
Evaluating \eqref{mc:eq:sew} on $h$ gives $m(f\ot g)$ in both cases, with $g$ the map for $b$, and regular absorption gives $j$.
The product thus descends along $X\T Y$ and agrees with the center multiplication over $B_s$.
\end{proof}

\begin{proof}[Proof of Theorem~\ref{mc:thm:main}]
Now use the reduction to $M$ to identify the result of the spin experiment.
Write $l_M,r_M$ for its two wall actions and $f_i:X\to A_i$ for the maps of Lemma~\ref{mc:lem:wall}.
With $q$ the quotient onto $X\T M$ above or $M\T X$ below, the four routes are
\begin{equation}\label{mc:eq:routes}
\begin{array}{c|c|cc}
  &\text{input}&R_1^s(a_1)q&R_2^s(a_2)q\\ \hline
 l&X M& l_M(f_1\ot1)& r_M(1\ot f_2)\beta^{-1}_{M,X}\\[2pt]
 r&M X& l_M(f_1\ot1)\beta^{-1}_{X,M}&r_M(1\ot f_2).
\end{array}
\end{equation}
To see the crossings, remove the unused column and write the two rows before absorption.
For the upper left and right routes, then the lower left and right routes, the four squares are
\[
 \begin{pmatrix} X&B_1\\ A_1&M\end{pmatrix},\quad
 \begin{pmatrix} B_1&X\\ M&A_2\end{pmatrix},\qquad
 \begin{pmatrix} A_1&M\\ X&B_2\end{pmatrix},\quad
 \begin{pmatrix} M&A_2\\ B_2&X\end{pmatrix}.
\]
Start in row coordinates and insert the regular units as representatives of the unitors.
Pass to columns by inverse interchange \eqref{eq:chi}.
For southwest entry $P$ and northeast entry $N$ this applies $\beta^{-1}_{P,N}$ to $NP$.
Naturality removes crossings with inserted units, leaving exactly the two inverse braids in \eqref{mc:eq:routes}.
Absorbing the wall unit gives $f_i$, followed by the indicated horizontal unitor.

The comparison is faithful by Lemma~\ref{lem:ops}, and $q$ is epic.
Precompose the lower comparison by $\beta_{X,M}$ so both inputs read $XM$.
With the conventions $\beta^l_{X,M}=\beta^{-1}_{M,X}$ and $\beta^r_{X,M}=\beta_{X,M}$ of \S\ref{sec:matches}, the common test becomes
\begin{equation}\label{mc:eq:match}
 l_M(f_1\ot1)=r_M(1\ot f_2)\beta^s_{X,M}.
\end{equation}
The internal end $Z_0^l(M)$ represents $X\mapsto\Hom_{\CC}(XM,M)$ in $\CC$.
By \cite[Def.~3.6, Thm.~3.11, (20)--(23)]{XY} the test is exactly the equality of the transposed maps into $Z_0^l(M)$ used to define $S^s(M)$.
The pullback is taken on the underlying objects.
Each wall center acts from the left on $M$, with the right action turned by $\beta^s$ using commutativity and the hexagon.
Consequently the transposes are algebra maps for composition, and the matching pairs are closed under componentwise multiplication and the unit.
The prescribed endpoint maps lift to $\theta_s:B_s\to S^s(M)$ by the same theorem.
Since $S^s(M)$ is commutative, its induced $B_s$-module is local.
A matching pair of $B_s$-linear maps into the wall centers lifts uniquely to a map $X\to S^s(M)$ in $\CC$.
The lift is $B_s$-linear because both projections are $B_s$-linear and jointly monic.
This argument requires no local module structure on $Z_0^l(M)$.
Thus
\[
 \Pairs_J^s(X)\simeq\Hom_{\CD_s}(X,S^s(M))
\]
naturally, with the indicated legs.
The legs jointly detect multiplication and unit, so Lemma~\ref{mc:lem:wall} identifies the sewn product with that of $S^s(M)$.
Testing both legs after the local braiding proves commutativity.
Under the refinements of \S\ref{sec:limits}, extension and substitution intertwine the same moves and absorptions, preserving the diagram.
\end{proof}

\begin{cor}[Universal compatible actions]\label{mc:cor:univ}
For a commutative algebra $T$ in $\CD_s$, pairs in $\Pairs_J^s(T)$ whose absorption respects multiplication and unit correspond naturally to algebra maps $T\to\Ph_s$.
\end{cor}
\begin{proof}
The two tests on $a\in\Pairs_J^s(T)$ are $\Pairs_J^s(m_T)a=a*a$ and $\Pairs_J^s(h_T)a=\text{regular absorption}$.
By \eqref{mc:eq:sew} these say precisely that the representing map preserves multiplication and unit.
\end{proof}

\subsection{The two maps to the wall centers}
With the prescribed endpoint maps fixed, the microscopic site projectors select the summand of an ordinary bimodule on which the two comparisons agree by Proposition~\ref{pr:match}.
Here $J$ stays fixed and the probe and both absorptions vary.
The original matching equations are \eqref{mc:eq:match} at $X=B_s$ with the regular absorptions.
They specify the unit of the represented algebra in $\CD_s$, with $p_i^s\theta_s$ the given map $B_s\to Z_1^s(A_i)$.
\begin{cor}[Ambient probes]\label{mc:cor:ambient}
Let $U_s:\CD_s\to\CC$ forget the module structure.
For $V\in\CC$ let $L_s(V)$ be the largest local summand of the free right module $V B_s$.
Then
\[
 \Pairs_J^s(L_s(V))\simeq\Hom_{\CC}(V,U_s\Ph_s).
\]
The same formula holds for the two wall functors.
\end{cor}
\begin{proof}
On $V B_s$ let $r=1_V\ot m_{B_s}$ and take the left action $r\beta_{B_s,V B_s}$.
The homogeneous site projectors of Proposition~\ref{pr:match} retain exactly the local summand.
Every right module map to a local module factors through this summand by semisimplicity.
Thus $L_s$ is left adjoint to $U_s$ by free module adjunction, which proves the formula.

For a represented algebra $H$ the ambient product and unit are
\[
 U_sH\ot U_sH\xrightarrow{q}U_s(H\T H)\xrightarrow{U_s m_H}U_sH,
 \qquad \one\xrightarrow{h_{B_s}}B_s\xrightarrow{U_s h_H}U_sH .
\]
For the adjunction unit $\eta$, the map $q(\eta_V\ot\eta_W)$ has mate $L_s(VW)\to L_s(V)\T L_s(W)$.
Precomposition by this mate gives the displayed product on ambient probes, and $L_s(\one)=B_s$ gives the unit.
\end{proof}
Thus the algebra test of Corollary~\ref{mc:cor:univ} also works for any commutative parameter in $\CC$ using this precomposition.
The projection matters because $L_s(V)$ can vanish.
The identification in $\CC$ uses the fixed realization $U_s$ of the regional probes.

\begin{expl}[The toric code]\label{mc:ex:toric}
Take $\CC=\fZ(\mathrm{Vec}_{\mathbb Z_2})$, $B_1=B_2=\one$, $A_1=A_2=A=\one\oplus e$.
For $M=J_{\alpha,t}$ use $|v_k|=m^\alpha e^k$, $L_e v_k=v_{k+1}$ and $R_e v_k=(-1)^t v_{k+1}$, with the common normalization suppressed.
Both wall centers are $A$ by commutativity.
In the $e$ channel write $x,y$ for the two wall amplitudes.
Since $\beta_{e,m}=1$ and $\beta_{m,e}=-1$, \eqref{mc:eq:routes} gives
\[
 x=(-1)^{\alpha+t}y\quad\text{above},\qquad x=(-1)^t y\quad\text{below}.
\]
The spin constraints give the same signs.
Microscopically, multiply the two faces on each side of Figure~\ref{fig:paths}.
The path eigenvalues on $J_{\alpha,t}$ are $W_u=(-1)^{\alpha+t}$ and $W_d=(-1)^t$, hence precisely the two factors relating $x$ to $y$.

For $J_{0,0}\oplus J_{1,1}$ the two upper signs agree and the lower signs disagree, giving $(S^l(M),S^r(M))=(A,\one)$.
For $J_{0,0}\oplus J_{1,0}$ the answer is $(\one,A)$.
Both have the same vacuum test $x=y$ and the same tube algebra at a fixed rim.
The charged tests distinguish them.
\end{expl}

In $\CC=\mathrm{Vec}$ take $B_1=B_2=\one$, $A_i=\field\oplus\field$ and $M=\field$ with both actions through the first coordinate.
Equation~\eqref{mc:eq:match} retains $((a,b),(a,d))$, an algebra $\field^3$.
The common junction operation remembers only $a$.
Conversely an arbitrary exterior-compatible operation need not come from absorption on a wall.
With all four algebras trivial in the toric code and $M=\one\oplus e$, $eM\simeq M$ by exchange of summands, yet neither wall absorbs $e$ by Lemma~\ref{mc:lem:wall}.

\section{Junctions in two quantum doubles}\label{sec:doubles}
In the toric code, contracting a boundary segment and contracting an exchange wall impose different balances and leave different exterior actions.
In the double of $S_3$, an internal symmetry can remain detectable at its endpoint even after closing the wall.

\subsection{Fusion and exchange in the toric code}\label{sec:example}
We compare a point on a rough boundary with the endpoint of an electric--magnetic exchange wall on that boundary.

\subsubsection{Boundary changes}\label{sec:tc}

Return to $\CC=\fZ(\mathrm{Vec}_{\mathbb Z_2})$ with $x=m^{\alpha_x}e^{k_x}$, $\beta_{x,y}=(-1)^{\alpha_x k_y}$, $f=me$ and $D=\{1,e,m,f\}$.
Use Pauli matrices $X,Y,Z$ with $Y=iXZ$.
The upper region is $\one$ and the lower one is $B_e=\one\oplus e$.
The lower region is the vacuum, $\CC_{B_e}^{\loc}\simeq\mathrm{Vec}$, since monodromy with $e$ forces $\alpha_x=0$ and multiplication by $e$ then identifies the two fibers.
Use the rough, exchange and smooth walls, respectively,
\[
 A_e=B_e:\one\to B_e,\qquad A_f=\one\oplus f:\one\to\one,\qquad
 A_s=\vfus{A_f}{\otc{\one}}{A_e}:\one\to B_e .
\]
The transparent wall and $A_f$ both have trivial one-sided centers, although $A_f$ interchanges $e$ and $m$ \cite[\S4.1.1, Table~1]{XY25}.
Our grade and character labels $e,m$ correspond to $m,e$ there.
For a lattice realization of the exchange wall $A_f$ see Yue, Wang and Lan \cite[\S II B]{YWL}.
We leave the vacuum side unshaded and retain the label $B_e$ to specify the lower incidence.
In a group basis $u_x$ we write the unscaled products and actions.
For a group of order $h$, multiply each by $h^{-1/2}$ and the unit by $h^{1/2}$ in the normalized presentation.
Since $\beta_{e,f}=1$, \eqref{eq:wall} makes $A_s=\field[D]$ with ordinary multiplication.
The lower incidence includes the $e$ subgroup, with factor $\sqrt2$ after normalization.

\figstart
\begin{tikzpicture}[x=1cm,y=1cm,every node/.style={font=\small},
 dot/.style={draw=ink,line width=1pt,circle,fill=white,inner sep=2.8pt}]
\foreach \a/\title in {0/{Bare boundary},5.26/{Incoming wall},10.52/{Folded point}}{
\begin{scope}[shift={(\a,0)}]
\node[text=ink] at (2,2.33){\bfseries\title};
\fill[mist] (0,0) rectangle (4,1.93);
\node[text=sea] at (.39,1.60){$\one$};
\node[text=hmLineGreen] at (.44,-.42){$B_e$};
\draw[upper,line width=1.45pt](0,0)--(2,0);
\node[above,text=sea] at (.9,.05){$A_e$};
\end{scope}}
\foreach \a in {0,5.26}{
\begin{scope}[shift={(\a,0)}]
\draw[upper,line width=1.45pt](2,0)--(4,0);
\node[above,text=sea] at (3.1,.05){$A_e$};
\end{scope}}
\draw[lower,line width=1.15pt](7.26,1.93)--(7.26,0);
\node[right,text=hmLineGreen] at (7.28,1.61){$A_f$};
\draw[->,ink,line width=.8pt](6.45,1.05) node[left]{$m$}--(8.09,1.05) node[midway,fill=white,draw=hmLineMidBlue,circle,inner sep=1.1pt]{} node[right]{$e$};
\draw[->,ink,line width=.8pt](8.85,1.05)--(8.85,.07);
\draw[->,ink,line width=.8pt](3.61,1.08) node[above]{$e$}--(3.61,.07);
\draw[->,ink,line width=.8pt](14.13,1.08) node[above]{$m$}--(14.13,.07);
\draw[lower,line width=1.45pt](12.52,0)--(14.52,0);
\node[above,text=hmLineGreen] at (13.62,.05){$A_s$};
\foreach \xx/\what in {2/{R_0,\ R_1},7.26/{T},12.52/{M}}{
\node[dot] at (\xx,0){};
\node[below] at (\xx,-.11){$\what$};}
\draw[gridline,->] (4.17,.38)--(5.09,.38);
\draw[gridline,->] (9.43,.38)--(10.35,.38);
\end{tikzpicture}

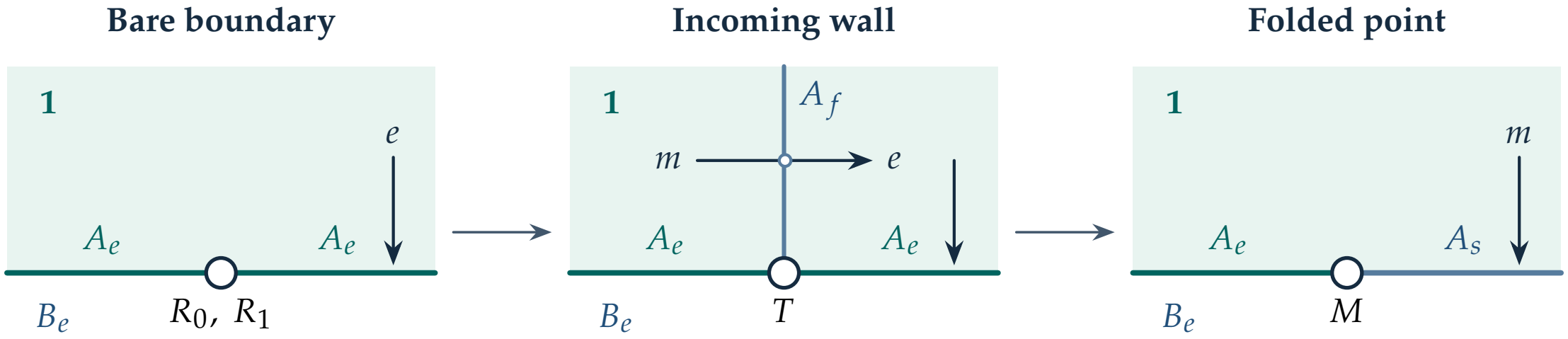
\captionof{figure}{An incoming $m$ crosses the exchange wall as $e$ and can end on the right rough boundary.
Folding $A_f$ into that boundary lets $m$ end there directly.
Forgetting the north action on $T$ gives both bare sectors on the left.}\label{tc:fig}
\figend

\begin{prp}[Boundary points and their fusions]\label{tc:boundary}
The categories of points on $A_e$ and $A_s$ are tensor equivalent to $\mathrm{Vec}_{\mathbb Z_2}$ and $\mathrm{Rep}(\mathbb Z_2)$, respectively.
The upper anyons absorbed by these boundaries are generated by $e$ and $m$, respectively.
There is one simple $M\in\profile{A_e}{\one}{B_e}{A_s}$ and one reverse simple $N$.
Writing $R_j$ and $S_\pm$ for the rough and smooth sectors with units $R_0,S_+$ gives
\begin{equation}\label{tc:fuse}
 M\otc{A_s}N\simeq R_0\oplus R_1,\qquad N\otc{A_e}M\simeq S_+\oplus S_- .
\end{equation}
\end{prp}
\begin{proof}
Write $L_x,R_x^{\rm act}$ for left and right shifts by a group element.
Lower matching \eqref{eq:lower} imposes $L_e=R_e^{\rm act}$.
For two rough sides the orbits are $R_j=m^j A_e$, with no further action to choose.
With a smooth side its shifts identify all fibers freely.
Thus $M,N$ are $A_s$ with the rough action restricted.
On two smooth sides the remaining choice is the involution $L_m R_m^{\rm act}$ on the unit fiber.
The eigenspaces yield the regular module with right action twisted by $\tau_\pm(u_x)=(\pm1)^{\alpha_x}u_x$.
This classifies intertwiners as well, since the value at one fiber determines them and must preserve this splitting.
The underlying right module categories $\CC_{A_e},\CC_{A_s}$ alone have two and one simple objects, by the same orbit argument.
For the alternative smooth exterior $B_m=\one\oplus m$, the regular wall $B_m:\one\to B_m$ has point orbits $e^kB_m$ by the lower match.
Its point labels add, and the upper bulk label $x$ acts by $k_x$.
Thus after identifying the two lower \emph{local} categories with $\mathrm{Vec}$, the simple boundary labels and upper fusion rule agree via $e^kB_m\mapsto S_{(-1)^k}$.
The lower condensates remain distinct in the parent.
In particular $A_s=B_m\ot B_e$ as a wall algebra with the indicated lower inclusion since $\beta_{e,m}=1$.

Rough labels add under multiplication.
For smooth labels the map $a\ot b\mapsto a\tau_\pm(b)$ with the twist of the first factor multiplies the signs.
After normalization these maps descend to unitaries, and associativity on triples follows from ordinary multiplication and composition of the twists.
This gives the stated tensor equivalences, using the two characters for the smooth labels.
By \eqref{eq:stackl}--\eqref{eq:stackr}, placing $x$ above a regular boundary gives $R_{\alpha_x}$ or $S_{(-1)^{k_x}}$.
For the exchange wall the simple objects of $\hind{A_f}{\CC}{A_f}$ are classified by a support coset and an eigenvalue of $L_f R_f^{\rm act}$, again by translation to one fiber.
Both bulk actions realize all four choices once, with tensor constraints from interchange with the regular point.
Thus $xA_f$ and $A_f y$ are isomorphic as wall bimodules precisely when their supports and eigenvalues agree.
These conditions are $xy\in\{1,f\}$ and $k_x=\alpha_y$, giving the exchange $\Phi_{em}(x)=m^{k_x}e^{\alpha_x}$.

The two quotient maps for \eqref{tc:fuse} send $u_x\ot u_y$ respectively to
\[
 \tfrac12 u_{xy}\ \in R_{\alpha_x+\alpha_y},\qquad
 \tfrac12\big(u_{xy},(-1)^{\alpha_y}u_{xy}\big)\ \in S_+\oplus S_- .
\]
They intertwine the outer shifts and hence the lower incidence.
The rows are orthonormal, and the two resulting source projections average the simultaneous shifts by $D$ and by $\{1,e\}$ respectively, exactly \eqref{eq:bond}.
\end{proof}

\begin{expl}[A three-row Hamiltonian]\label{tc:disk}
Use \eqref{eq:H} on $3\times n$ sites with zero exterior bits, top row $\one$ and bottom row $B_e$.
After link matching there is one bit per edge.
The parity at a site is its grade, so the top row has even parity.
At middle site $i$ let $a_i$ be the character bit, free at $A_s,M,N$ and fixed to $j$ at $R_j$.
Write $n_i$ for the edge immediately north of this site.

The nontrivial checks on matched links are as follows.
Each face $F$ carries $\tfrac12(1+(-1)^{a_{\rm SE}}X_{\partial F})$ with the southeast index zero on the bottom row.
Each middle or bottom horizontal edge and each lower vertical edge carries $\tfrac12(1+X_l)$.
On a middle edge over $A_s$ multiply this last projector by $\tfrac12(1+G_i)$, where
\[
 G_i=Z_{n_i}X_{a_i}X_{a_{i+1}} .
\]
Indeed the $e$ transfer flips only the edge, while the $m$ transfer changes both character bits and crosses the source north slot in Lemma~\ref{lem:local}.
The face sign comes from the southeast slide in Definition~\ref{df:face}.
As usual a bond or face vanishes on a failed match in its support.

\begin{center}\small
\begin{tabular}{@{}lccc@{}}\toprule
Middle row & Free indices & Smooth bonds & Constrained dimension by channel\\\midrule
$A_e,R_j,A_e$ & 0 & 0 & $1$\\
$A_e,M,A_s$ & 2 & 1 & $2$\\
$A_e,M,N,A_e$ & 2 & 1 & $1+1$\\
$A_s,N,M,A_s$ & 4 & 2 & $2+2$\\\bottomrule
\end{tabular}
\end{center}
There are $5n-3$ links and $n$ independent top parities.
The $3n-2$ edge flips and the $n-1$ upper face flips are independent since each upper face has a private top edge.
Lower faces are products of edge flips.
Each $G_i$ adds an independent translation on the free indices, as the smooth bonds form a forest.
Commuting signed involutions with independent translations have a one-dimensional invariant subspace on each orbit, spanned by the projection of any representative.
With $r$ free indices and $s$ smooth bonds this gives dimension $2^{r-s}$.
For the rough exterior measure $Z_{a_2}Z_{a_3}$ and for the smooth exterior measure $G_2$, the lift of $L_m R_m^{\rm act}$ on the pair over $A_e$.
The first measures the total character bit and the second supplies an independent commuting translation.
Indeed $L_m R_m^{\rm act}$ shifts the two middle indices simultaneously and the same north slide contributes $Z_{n_2}$.
Both split the dimension equally, in agreement with \eqref{tc:fuse} and \eqref{eq:disk}.
In particular the two states at one change belong to a single simple point.
\end{expl}

\subsubsection{An incoming exchange wall}
For the middle panel of Figure~\ref{tc:fig}, the northwest, northeast, southeast and southwest regions are $\one,\one,B_e,B_e$.
The west, north, east and south walls are $A_e,A_f,A_e,B_e$, with the identity in the south.
The paths of \cite[\S3.1.4, Prop.~3.22]{XY} are therefore $A_e$ and $A_s$.
Use the algebraic fold with those two paths, so the unique simple point $T$ corresponds to $M$ by Proposition~\ref{tc:boundary}.
We verify its spin realization below on a specified patch with open north legs.
In the four-action description its west, east and south $e$ shifts agree, and its north action of $A_f^{\mathrm{op},-}$ is
\[
 u_f v_{a,k}=(-1)^a v_{a+1,k+1}.
\]
Here $v_{a,k}$ has label $m^a e^k$.
Turning the right $f$ shift to the left contributes $\beta_{M,A_f}^{-1}$.
This shift squares to $-1$ and commutes with all three $e$ shifts, as required.
Removing the north action leaves $R_0\oplus R_1$.
Without the attachment either simple can occur separately, and two such points fuse by addition.

\begin{prp}[Two attachments]\label{tc:pair}
Join two copies of $T$ across their common rough segment, retaining both incoming legs in order.
The folded composite has two distinct simple summands, which become $R_0,R_1$ after canceling the pair of exchange walls by a matrix algebra equivalence.
On the three-row patch with trivial exterior slots and one or two incoming legs the constrained dimensions are $2$ and $2+2$, respectively.
\end{prp}
\begin{proof}
The right path is $A_{ffe}=A_f A_f A_e$ with the stacked product \eqref{eq:wall}.
Its generators $p,q,z$ have labels $f,f,e$, square to $1$, and $pq=-qp$ with $z$ central.
The left path is $A_e$.
In the $A_e$ quotient of the two points write $[a,c;k]$ for character bits $a,c$ and total grade $k$.
The right $p$ shift toggles $a,k$ with sign $(-1)^c$ from crossing the second point, the right $q$ shift toggles $c,k$, and both outer $e$ shifts toggle $k$.
To verify these actions stack the first incoming wall over the second point and balance over $A_s$.
Equip the right side below with the three indicated shifts.
In unscaled notation the comparison and its inverse are
\[
 M\otc{A_s}\left(\vfus{A_f}{\otc{\one}}{M}\right)\ \simeq\ (M|_{A_e})\otc{A_e}(M|_{A_e}),\qquad
 [v,h,w]\longmapsto [vh,w],\qquad [v,w]\longmapsto [v,1,w].
\]
Associativity gives $A_f$ balance and $\beta_{e,f}=1$ gives $A_e$ balance.
For $p$ the crossing in \eqref{eq:stackr} gives the indicated sign.

The assignment $[a,c;k]\mapsto p^a q^c z^{k+a+c}$ identifies this with the regular right module and left $z$ action.
Its bimodule endomorphisms are left multiplications of label $\one$, spanned by $1,pq$.
Thus left multiplication by $i p q$ gives the two simple channels.
On $V=\one\oplus f$ take $p=X,q=-Y$ with the usual Pauli matrices.
They generate the internal matrix algebra $V V^*$ and $i p q=Z$.
Consequently $A_{ffe}=(V V^*) A_e$ with commuting factors.
Tensoring over this algebra with $V A_e$ sends the channels to $A_e,f A_e\simeq m A_e$, respectively.
This cancellation has inverse given by the dual row module, since $V V^*$ is the matrix algebra and $V^*\ot_{(V V^*)}V=\one$ by the matrix units.
The $e$ action passes through these maps unchanged.

For the lattice check place one or two $T$ sites between two $A_e$ sites in the middle row.
The first two disks compare a smooth segment with two incoming walls.
The last panel shows the exchange segment contracted below.
Blue marks the additional balances, and dashed lines denote identity walls.
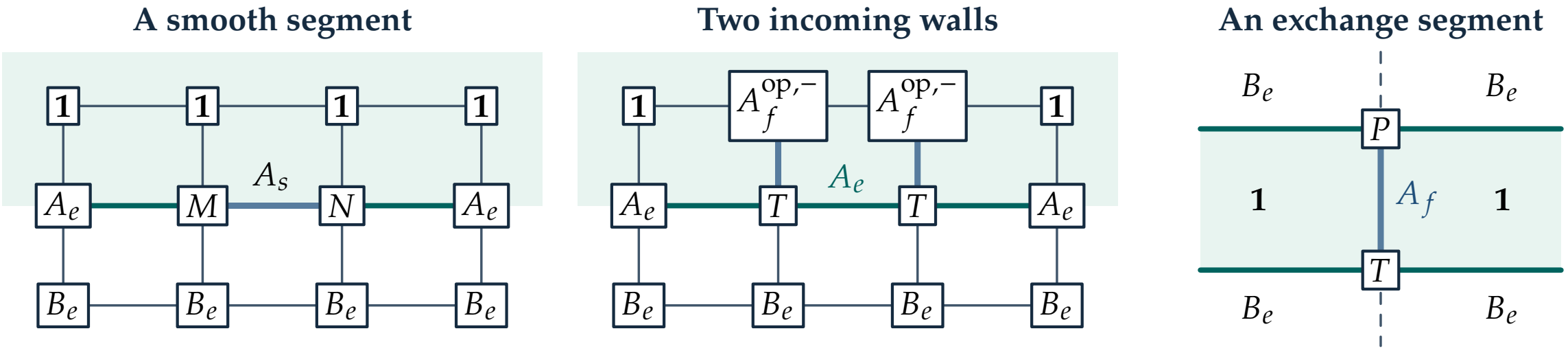
\figstart
\begin{tikzpicture}[x=.84cm,y=1cm,every node/.style={font=\small}]
\foreach \d/\title in {0/{A smooth segment},5.55/{Two incoming walls}}{
\begin{scope}[xshift=\d cm]
\fill[mist](-.7,0) rectangle (5.5,1.48);
\node[text=ink,font=\small\bfseries] at (2.4,1.76){\title};
\foreach \x in {0,1.6,3.2,4.8}{
\draw[gridline](\x,-.96)--(\x,.96);}
\foreach \y in {-.96,0,.96}{\draw[gridline](0,\y)--(4.8,\y);}
\draw[upper,line width=1.45pt](0,0)--(4.8,0);
\ifdim \d pt=0pt
\draw[lower,line width=1.7pt](1.6,0)--(3.2,0) node[midway,above]{$A_s$};
\foreach \x/\u in {1.6/M,3.2/N}{
\node[port,inner sep=2pt] at (\x,0){$\u$};
\node[port,inner sep=2pt] at (\x,.96){$\one$};}
\else
\foreach \x in {1.6,3.2}{
\draw[lower,line width=1.7pt](\x,0)--(\x,.96);
\node[port,inner sep=2pt] at (\x,0){$T$};
\node[port,inner sep=2pt] at (\x,.96){$A_f^{\mathrm{op},-}$};}
\node[above,sea] at (2.4,0){$A_e$};
\fi
\foreach \x in {0,4.8}{
\node[port,inner sep=2pt] at (\x,.96){$\one$};
\node[port,inner sep=2pt] at (\x,0){$A_e$};}
\foreach \x in {0,1.6,3.2,4.8}{\node[port,inner sep=2pt] at (\x,-.96){$B_e$};}
\end{scope}}
\begin{scope}[xshift=11.15cm]
\node[text=ink,font=\small\bfseries] at (1.85,1.76){An exchange segment};
\fill[mist](-.22,-.62) rectangle (3.92,.74);
\draw[gridline,dashed](1.85,1.48)--(1.85,-1.35);
\draw[lower,line width=1.7pt](1.85,.74)--(1.85,-.62) node[midway,right,text=hmLineGreen]{$A_f$};
\foreach \y/\pt in {.74/P,-.62/T}{
\draw[upper,line width=1.45pt](-.22,\y)--(3.92,\y);
\node[port,inner sep=2pt] at (1.85,\y){$\pt$};}
\foreach \x in {.45,3.25}{
\node at (\x,1.14){$B_e$};
\node at (\x,.06){$\one$};
\node at (\x,-1){$B_e$};}
\end{scope}
\end{tikzpicture}
\figend
In the middle panel each regular mark $A_f^{\mathrm{op},-}$ is joined to the $T$ below it by the balance over this algebra.
All other top marks and top horizontal bonds are trivial.
Keep the same face and link rules.
Let $b_i$ be the top parity at an attachment and $w_i$ the top edge immediately west of it.
The top character is now $b_i$ and the extra vertical projector is
\[
 \tfrac12(1+T_i),\qquad T_i=Z_{w_i}X_{n_i}X_{a_i}.
\]
The opposite cup, regular right action and north action supply the exponent $1+b_i+a_i$.
The shifts of Lemma~\ref{lem:local} before and after transfer add the top north and east bits plus $n_i+a_i+1$.
By top parity the sum is $w_i$.
The sign changes at the northwest face of the point cancel each other, and all other checks commute directly.

Each $T_i$ toggles just its own $b_i$ among the top parities.
Restriction to $b_i=0$ times $\sqrt2$ is unitary on its positive eigenspace, with inverse $(1+T_i)/\sqrt2$ on that slice.
All old checks preserve the slice.
Doing this at every attachment gives exactly the rough disk with each $T$ restricted to $R_0\oplus R_1$.
Thus horizontal reduction on this slice gives the underlying point or pair quotient computed above, evaluated at exterior grade zero.
The single point therefore gives two states and the pair four by \eqref{eq:disk} or the orbit count in Example~\ref{tc:disk}.
On the pair the lift of left $i p q$ is $i X_{a_2} X_{a_3} Z_{a_2} Z_{n_2}$.
Indeed left multiplication toggles $a,c$ with coefficient $i(-1)^a$ and the horizontal slide contributes $Z_{n_2}$.
This operator commutes with both $T_i$ and pairs the character configurations without fixed points, giving rank two per sign.
\end{proof}
Retaining the incoming legs leaves a matrix factor absent in the rough output of \eqref{tc:fuse}.
This finite comparison requires no general microscopic folding theorem.

\begin{expl}[Contraction along a boundary or an exchange wall]\label{tc:segments}
Each end of the smooth segment in the first disk has one simple type, yet contraction gives two sectors.
The full $A_s$ actions, including the lower $e$ inclusion, are balanced.
Multiplication leaves $M\otc{A_s}N\simeq R_0\oplus R_1$ by \eqref{tc:fuse}, the two character parities giving $1+1$ states in Example~\ref{tc:disk}.
The middle disk contracts a rough segment between two copies of $T$, retaining the incoming walls until their matrix algebra is canceled (Proposition~\ref{tc:pair}).

In the last panel contract the exchange wall itself.
Above $T$ place $P$ with regions $(B_e,B_e,\one,\one)$ clockwise from the northwest.
Its west and east walls $A_1=A_3=B_e:B_e\to\one$ reverse the boundary orientation at $T$.
The north wall is the identity of $B_e$ and the south wall is $A_f$.
On $p_{a,b}$ of label $m^ae^b$ take $l_e=u_e=X_bZ_a$, $r_e=X_b$, $d_f=X_aX_bZ_b$.
Turning gives $t_e=X_b,s_f=X_aX_b$, verifying the pair laws and upper matches.
On $P$ the shifts $r_e,s_f$ commute and act freely and transitively on the four anyon labels, as do $l_e,t_f$ on $T$.
The matches fix the other actions, so each end again has one simple type.

The oriented common algebra is $A=A_f^{\mathrm{op},-}$.
The vertical product balances $d_f$ against $u_f$ \cite[Thm.~3.24, (32)--(34)]{XY}, giving
\[
 (-1)^b[p_{a+1,b+1},v_{c,d}]=(-1)^c[p_{a,b},v_{c+1,d+1}] .
\]
Each orbit has two members and the signs agree on going twice around, so use representatives $a=0,c=h$ of label $m^he^{b+d}$.
All four exterior regions are now $B_e$, with identity walls above and below.
Both side algebras are $B_e\ot_{\one}B_e$ with the two inclusions in order from top to bottom.
The exterior actions use the same crossings as \eqref{eq:stackl}--\eqref{eq:stackr}, giving
\[
 l_1=X_b,\qquad l_2=X_d,\qquad r_1=Z_hX_b,\qquad r_2=X_d .
\]
The sign is $\beta_{m^h e^d,e}$ from the lower mark.
Conversely the four matches force $r_1=Z_h l_1,r_2=l_2$ and determine both vertical actions.
Hence
\[
 P\ot_A T \ \simeq\
 \bigoplus_{h\in\mathbb Z_2,\ \eta=\pm1}
 (P\ot_A T)_{h,\,l_1l_2=\eta}.
\]
The involution $l_1l_2$ exchanges the two basis vectors at fixed $h$ and grade $b+d$.
Each summand is simple since $l_1$ exchanges its two one-dimensional grade spaces.
This exhausts the simples since at fixed $h,\eta$ the second shift is $\eta l_1$.
The west and east relative signs are $\eta$ and $(-1)^h\eta$, so retaining both embeddings distinguishes four sectors.

With all six exterior bits zero, link matching sets $b=d=x$ on the two spins.
The opposite cup gives $\tfrac12(1-d_f\ot u_f)$, conjugated by $(-1)^{cx}$ in the south chart of Lemma~\ref{lem:local}.
Since $1+x+c+cx+(c+1)(x+1)=0$ modulo two, the spin projection is $\tfrac12(1+X_aX_cX_x)$.
Its image consists of the four lines of grade zero, one per simple summand of the eight-dimensional quotient.

\emph{The action of the intermediate wall.}
In the boundary calculation the nontrivial smooth sector $S_-$ acts by the twist $\tau_-$ of Proposition~\ref{tc:boundary}.
Absorbing it on the two sides by $x\ot y\mapsto\tau_-(xy)$ and $y\ot z\mapsto y\tau_-(z)$ compares the two products by the parity of the character bits.
For the exchange segment the acting category is $\hind{A}{\CC}{A}$.
Let $v$ be $\mathrm i$ times the basis element of $A$ labeled by $f$, so $v^2=1$.
Each simple has basis vectors $w_z$ of label $m^j f^z$ and left and right $v$ shifts $X_z,(-1)^k X_z$, respectively.
Support and relative sign classify them by $j,k\in\mathbb Z_2$.
The balanced associative maps $w_z\ot w'_{z'}\mapsto(-1)^{kz'}w''_{z+z'}$ add the labels.
The two absorptions are determined by
\[
 p_{a,b}\ot w_0\longmapsto(-1)^{(k+j)a+jb}p_{a+j,b},\qquad
 w_0\ot v_{c,d}\longmapsto(-1)^{(k+j)c}v_{c+j,d}.
\]
Balance fixes the maps at $w_1$.
On $P$ flipping $b$ contributes $(-1)^j$, compensating the crossing in $r_e,t_e$ and the change of $Z_a$ in $l_e$.
The $e$ shifts on $T$ give no sign.
The simultaneous flips contribute $(-1)^k$ and $(-1)^{k+j}$ respectively, accounting for the right twist and, on $T$, the change in $Z_c$.
Comparing the absorptions at $a=0,h=c+j$ gives $Z_h^k$ for $j=0$ and $(-1)^{1+k}Z_h^k X_bX_d$ for $j=1$ by the displayed balance.
These span all four diagonal scalars.

Both bracketings of each triple impose the same two balances, and the hexagons in \eqref{eq:stackl}--\eqref{eq:stackr} preserve the exterior actions under reassociation.
For these actions the induced functors on balanced Deligne products give linear equivalences
\[
 \mathrm{Vec}\boxtimes_{\mathrm{Rep}(\mathbb Z_2)}\mathrm{Vec}\simeq\mathrm{Vec}^{\oplus2},\qquad
 \mathrm{Vec}\boxtimes_{\mathrm{Vec}_D}\mathrm{Vec}\simeq\mathrm{Vec}^{\oplus4}.
\]
Indeed a balanced functor is determined by one object for the simple pair and one balancing automorphism per intermediate simple.
The unit and associativity relations reduce each word to a scalar multiple of one arrow, and conversely these relations extend the balance to all sums.
Transformations intertwine these arrows.
The images of the arrows form bases of the output endomorphism algebras, giving full faithfulness on the generator.
Splitting idempotents gives all output simples.
\end{expl}

\subsubsection{Changing a single crossing}\label{sec:wrong}
To test the sign in Proposition~\ref{pr:vert}, use the character bit $a$ and grade $k$ of $m^a e^k$ as in \S\ref{sec:main}.
Writing $|a,k\rangle$ for a basis vector of this label gives
\[
 \beta\bigl(|a,k\rangle\ot |b,\ell\rangle\bigr)=
 (-1)^{a\ell}|b,\ell\rangle\ot |a,k\rangle.
\]
At each fixed grade retain both characters.
On $B_m=\one\oplus m$ put $P_{B_m}=(1+X\ot X)/2$, where $X$ flips the character bit.
The unit has both bits zero.
The normalized insertion is $\eta=\sqrt{2}|0\rangle$ up to phase.
Capping gives
\[
 m_{B_m}|a,b\rangle=2^{-1/2}|a+b\rangle .
\]
This is the regular algebra of the character subgroup, equivalently the function algebra in a Fourier basis.

\step{The missing condition in commutation}
Take $A_1=A_2=B_m:B_m\to\one$ with identity upper incidence, and a point $M$ of grade zero.
Use $l=v_M=m_{B_m}$.
Set $r=m_{B_m}(1\ot Z)$, where $Z|b\rangle=(-1)^b|b\rangle$.
On the three bits of the right test \eqref{eq:triR}, the two tree involutions are $-X_1X_2,X_2X_3$, while the last is $X_1X_3$ since all grades are zero.
They commute and the product of the first two is the negative of the third.
In the function basis the right action is twisted by translation, so the tree allows two assignments and the third edge rejects both.
For $r=m_{B_m}$ the third edge preserves both assignments.
The two cases have identical row dimensions.
The contact triangle detects the mismatch before the junction is declared admissible.

\step{An interchange where the crossing matters}
Use walls $A_1=A_2=A_3=B_m:\one\to B_m$ on the upper row and $A_4=A_5=A_6=B_m:B_m\to\one$ on the lower, with identity incidences at $B_m$.
In the character basis at grade $k$ both left actions have the matrix of $m_{B_m}$.
The right action is $m_{B_m}(1\ot Z^k)$ on the upper row and $m_{B_m}$ on the lower, as follows by moving the character register with \eqref{eq:routes}.
Use the quotient basis
\[
 q^j|a,b\rangle=2^{-1/2}(-1)^{jb}|a+b\rangle
\]
when the right action carries the twist $j$ and the left one is untwisted.
For $M,N,P,Q$ of grades $k_M,k_N,k_P,k_Q$, write $x,y,z,t$ for their character bits.
On the column word $x,z,y,t$ the column contraction has phase $(-1)^{k_Mz+k_Nt+k_M(y+t)}$.
The row contraction after the middle crossing has phase $(-1)^{zk_N+k_My+(k_M+k_N)(z+t)}$, the same sign.
Both output the sum of the four character bits with amplitude of modulus $2^{-3/2}$.
The range has dimension two out of sixteen.

Replacing just the middle crossing by $\beta_{N,P}^{-1}$ introduces the extra character $(-1)^{zk_N+yk_P}$.
It averages to zero on each fiber of fixed total character if $k_N$ or $k_P$ is nonzero.
Thus the erroneous comparison is zero in twelve of the sixteen grade assignments.
A consistent reversal of the entire experiment is a different convention from changing one crossing.

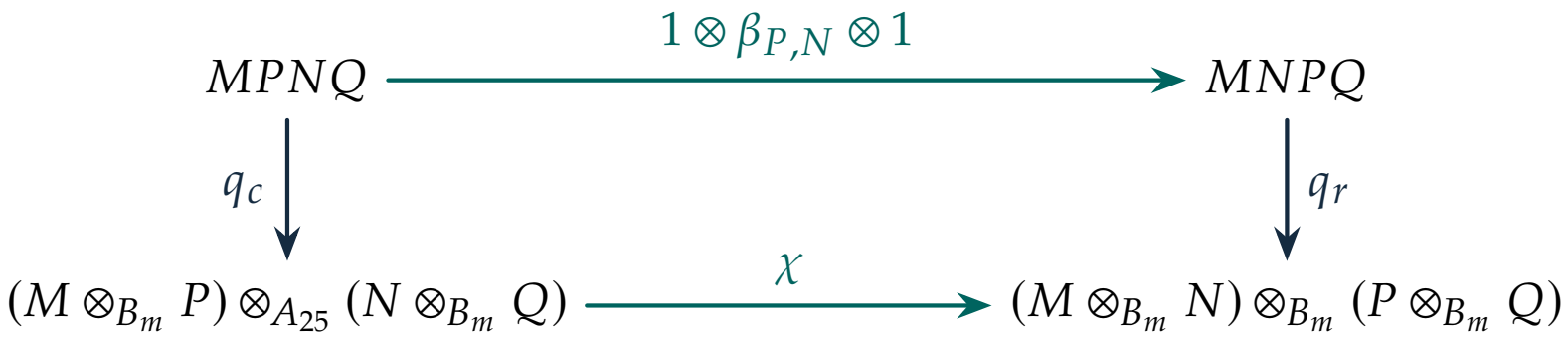
\begin{center}
\begin{tikzpicture}[x=1cm,y=1cm,>=Stealth,every node/.style={font=\small},line cap=round]
\node (a) at (0,1.5) {$MPNQ$};
\node (b) at (6.65,1.5) {$MNPQ$};
\node (c) at (0,0) {$(M\ot_{B_m} P)\ot_{A_{25}}(N\ot_{B_m} Q)$};
\node (d) at (6.65,0) {$(M\ot_{B_m} N)\ot_{B_m}(P\ot_{B_m} Q)$};
\draw[->,thick,sea] (a)--node[above]{$1\ot\beta_{P,N}\ot1$}(b);
\draw[->,thick,ink] (a)--node[left]{$q_c$}(c);
\draw[->,thick,ink] (b)--node[right]{$q_r$}(d);
\draw[->,thick,sea] (c)--node[above]{$\chi$}(d);
\end{tikzpicture}

\parbox{.9\linewidth}{\small\color{muted}Here $A_{25}=B_m\ot_{B_m} B_m$ as in Figure~\ref{fig:square}, and $\chi$ is the identity in the chosen bases.
Replacing the upper arrow alone can destroy the comparison on both character sectors.}
\end{center}
\subsection{Opening and closing in the double of \texorpdfstring{$S_3$}{S3}}\label{sec:s3}
We compute the effect of closing a wall on a square and compare two ways to reach the same final condensate.
We close the specified intermediate walls by vertical composition \cite[\S3.1.3, Props.~3.14 and~3.16]{XY}, using \cite[Prop.~4.9]{XY} for the automorphism twist.
A lattice opening in \S\ref{sec:collar} removes a patch and keeps its entire exterior.
An algebraic opening additionally requires a choice of intermediate material and a factorization.

Put $G=S_3$, $r=(123)$, $s=(12)$, $N=\langle r\rangle$, $K=\langle s\rangle$ and $\CC=\fZ(\mathrm{Vec}_G)$.
Sliding a vector of grade $g$ forward past $t$ gives a right action $v\mapsto v\cdot t$ of grade $t^{-1}gt$.
Thus $\beta(v\ot w_t)=w_t\ot(v\cdot t)$.
The letters in sums in Figure~\ref{sIII:fig} are anyons.
At grade $1$ label the trivial, sign and standard representations $A,B,C$.
At $s$ label the two characters of $K$ by $D,E$, trivial first.
At $r$ write $F,\mathrm G,H$ for the characters of $N$ with values $1,\omega,\omega^2$ on $r$, where $\omega=e^{2\pi i/3}$.
These fibers determine the simple objects by equivariance on each conjugacy class.

\figstart
\begin{tikzpicture}[x=1cm,y=.92cm,every node/.style={font=\small},
 block/.style={draw=sea,fill=mist,rounded corners=2pt,minimum width=3cm,minimum height=.78cm},
 last/.style={anchor=west,inner sep=2pt}]
\node[block,minimum width=1.25cm] (o) at (0,0) {$\CC$};
\node[block] (a) at (4,1.48) {$B_2^a=A+C$};
\node[block] (n) at (4,0) {$B_3=A+B$};
\node[block] (b) at (4,-1.48) {$B_2^b=A+F$};
\node[last] (l2) at (8.05,2.05) {$L_2=A+C+D$};
\node[last] (l1) at (8.05,.70) {$L_1=A+B+2C$};
\node[last] (l3) at (8.05,-.70) {$L_3=A+B+2F$};
\node[last] (l4) at (8.05,-2.05) {$L_4=A+D+F$};
\foreach \z in {a,n,b}{\draw[gridline,->](o)--(\z.west);}
\foreach \z/\w in {a/l1,n/l1,b/l3}{\draw[upper,->](\z.east)--node[fill=white,inner sep=1.1pt] {charge}(\w.west);}
\foreach \z/\w in {a/l2,n/l3,b/l4}{\draw[lower,->](\z.east)--node[fill=white,inner sep=1.1pt] {flux}(\w.west);}
\end{tikzpicture}

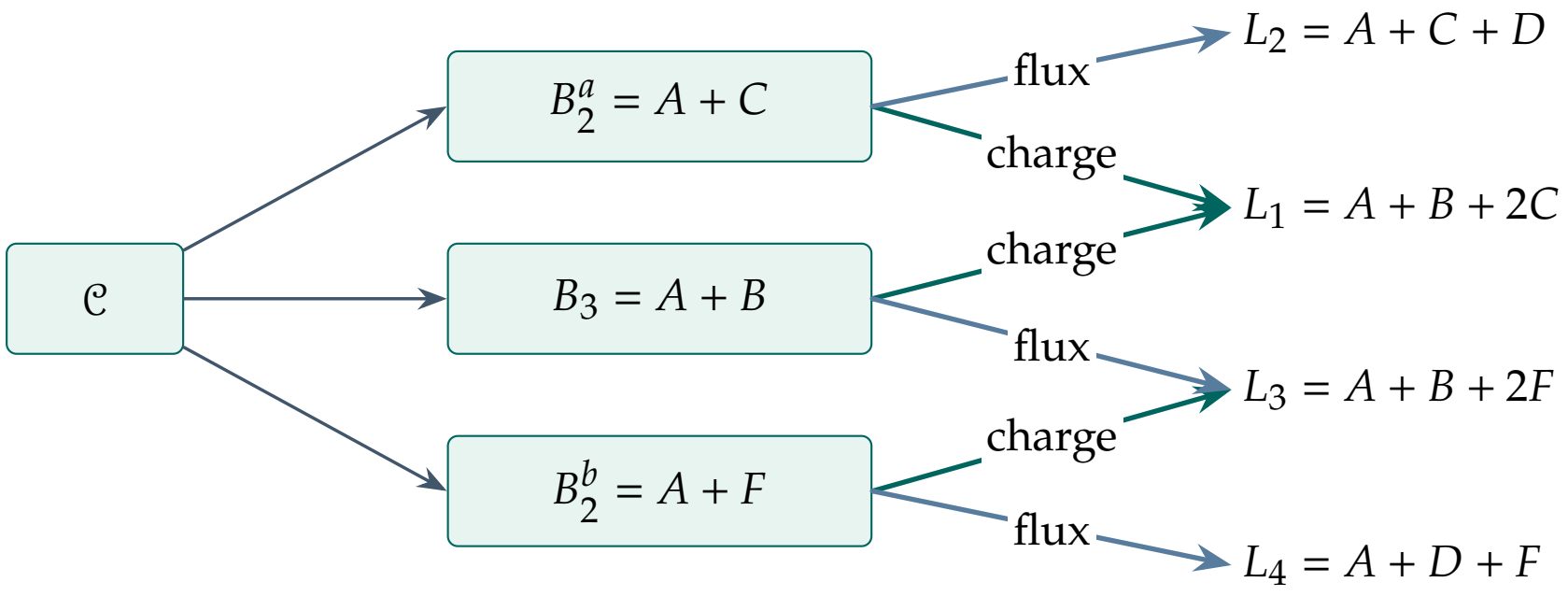
\captionof{figure}{Two-stage condensation.
The middle regions carry cyclic doubles of orders $2,3,2$, respectively.
The second step condenses a full charge or flux subgroup and leaves the vacuum.
The entries on the right give the composite algebras in the parent.}\label{sIII:fig}
\figend

\begin{prp}[The three branches]\label{sIII:branches}
Take $B_2^a=\operatorname{Fun}(G/K)$, $B_3=\operatorname{Fun}(G/N)$ in degree $1$, and $B_2^b=\field[N]$ with group grading and conjugation.
Their local modules and second condensations give Figure~\ref{sIII:fig}.
In particular the two paths to each of $L_1,L_3$ agree as algebras.
\end{prp}
\begin{proof}
Use ordinary products before normalization.
On each group algebra of order $n$ the bimodule section sends $u_g$ to $n^{-1}\sum_{ab=g}u_a\ot u_b$, and on function algebras it copies idempotents.
These sections preserve grades and equivariance.
For $\operatorname{Fun}(G/J)$, the idempotent $p_x$ of a coset $x$ acts on a fiber supported in its stabilizer, by locality.
At $x=J$ this gives a $J$-graded space with right $J$-action.
Translation reconstructs all fibers, balancing tensors equal cosets and the crossing restricts to the given action.
Thus the local category is $\fZ(\mathrm{Vec}_J)$.
For $\field[N]$ write $u_n$ for its group basis.
There is one simple for each grade $a$ and character $b$ of $G/N=\mathbb Z_2$.
With $\bar g$ denoting parity, it has basis
\[
 v_g\quad(\bar g=a),\qquad v_gu_n=v_{gn},\qquad
 v_g\cdot t=(-1)^{b\bar t}v_{t^{-1}gt}.
\]
Indeed right multiplication identifies the fibers of each parity.
Locality says $v_g\cdot n=v_g u_{g^{-1}n^{-1}gn}$, so on identifying these fibers the action factors through $G/N$.
Conversely these formulas give local modules.
The left action sends $u_n\ot v_g$ to $v_{ng}$.
Thus $v_g\ot v_h\mapsto v_{gh}$ on balanced products gives the cyclic tensor law and crossing $(-1)^{b\bar h}$.

Write $(a,b)$ in grade, character order.
In our toric code convention $(1,0)=e$, $(0,1)=m$.
The parent objects for the two toric codes are
\[
\begin{array}{c|cccc}
 & (0,0)&(0,1)&(1,0)&(1,1)\\\hline
 B_2^a&A+C&B+C&D&E\\
 B_2^b&A+F&B+F&D&E .
\end{array}
\]
Indeed induction from $K$ gives the permutation representation or its sign twist at grade $1$, and a single stabilizer line at $s$.
For the quotient branch restrict the displayed basis to $1,r,s$.
For $B_3$ the zero label gives $A+B$.
The two nonzero pure characters each induce $C$, and each nonzero pure flux has one line at $r$ with trivial character, giving $F$.
This proves both multiplicities.
In a cyclic double each axis algebra uses group multiplication, and locality after its condensation confines the support to that same axis, where multiplication identifies all fibers.
For the common charge endpoint $L_1$ the fiberwise character algebras are functions on the stabilizers by Fourier transform, giving $\operatorname{Fun}(G)$.
For $L_3$ both products give $\operatorname{Fun}(G/N)\ot\field[N]$, with pointwise and group multiplication, respectively.
Indeed the flux fibers over $G/N$ have basis indexed by their actual grades in $N$, while Fourier transform of the quotient characters gives the two coset idempotents.
Similarly $L_2$ is the sum of group algebras of the three conjugates of $K$ over their cosets, and $L_4=\field[G]$.
In each case the first algebra embeds by the coset idempotents or by $u_n$, and the second multiplication descends along the first balance.
\end{proof}

For a middle wall $A_0:B_i\to B_j$ insert the canonical walls $B_i:\one\to B_i$ and $B_j:B_j\to\one$.
The comparison on $B_i\ot_{B_i} A_0\ot_{B_j}B_j$ acts by $b\ot a\ot c\mapsto i_1^{A_0}(b)a i_2^{A_0}(c)$.
On a point use $u_M,d_M$ in the same order, and on maps retain the original intertwiner.
These are the vertical unitors, with the exterior incidences restricted to the unit.
For an algebra in the local category the resulting multiplication is its local product precomposed with the balance.
In particular all regular points close to regular points.

For $B_3=A+B$, the nontrivial algebra automorphism inverts both charge and flux in the $\mathbb Z_3$ double but leaves the closed wall class unchanged \cite[\S4.1.3, Rem.~4.9]{XY25}.
The same calculation identifies a nonlocal simple module with underlying object $D+E$.
By retaining the two lower incidences we can locate this module at the endpoint of the inversion wall and compute its fusion with the reverse point.

\begin{prp}[Internal walls and a point of inversion]\label{sIII:point}
On either toric branch the wall with local algebra $\one\oplus em$ exchanges $e,m$ and closes to the algebra on $B_2^a\oplus E$ or $B_2^b\oplus E$, respectively.
On the middle branch use $A_1=A_2=B_3$ with both upper maps the identity and lower maps $1,\tau$, where $\tau$ swaps the cosets.
The second wall implements $(a,b)\mapsto(-a,-b)$.
Closing gives identical wall algebras.
There is just one simple point $M:A_1\Rightarrow A_2$.
Its parent object is $D+E$ and fusion with the reverse point gives every simple local $B_3$-module once.
\end{prp}
\begin{proof}
In either toric code let $u_p$ span the summand labeled by $(p,p)$ in the wall, with $u_pu_q=u_{p+q}$.
For $x=(a,b)$ and $y=(b,a)$ the map
\[
 x\ot u_p\longmapsto (-1)^{ap}u_{p+a+b}\ot y
\]
identifies the two induced wall bimodules.
The left crossing on the source and right crossing on the target both contribute $(-1)^{at}$ for multiplication by $u_t$.
These signs give both intertwining equations.
Conversely the support forces $x-y$ diagonal and the two action equations force the character of $y$ to be $a$.
The closing rule and table give the stated parent algebras.

For $B_3$ changing coset conjugates $r$ by $s$, inverting both grade and character.
The two matching equations for a vector of grade $g$ with left and right cosets $x,y$ give $x=y$ and $y=\tau g^{-1}x$ in our forward slide convention.
Thus $g$ is odd.
The six pairs $(x,g)$ form one free orbit under $(x,g)\cdot t=(t^{-1}x,t^{-1}gt)$.
Its permutation space gives the unique simple, and at grade $s$ the stabilizer permutes two vectors regularly, giving $D+E$.
The reverse point has the same basis.
In the product over $B_3$ keep equal cosets.
At $x=N$ and any product grade $k\in N$ the three factorizations $gh=k$ into odd elements form a free transitive $N$-set under conjugation.
Each character therefore occurs once.
\end{proof}

\begin{cor}[Comparing the toric branches]\label{sIII:bridge}
The two toric codes agree as braided categories.
They differ over the fixed parent, in the sense that no tensor equivalence between them intertwines the two forgetful functors to $\CC$.
An explicit wall $A_{ab}:B_2^a\to B_2^b$ transmits equal labels, and stacking the exchange wall on its upper side transmits exchanged labels.
\end{cor}
\begin{proof}
The parent images of the units $A+C$ and $A+F$ are distinct.
Take $A_{ab}=B_2^a\ot B_2^b$ with the two factor inclusions.
The middle crossing with a function of grade $1$ is the flip, giving ordinary tensor multiplication.
The upper centrality law follows from this flip, and the lower one from commutativity of $\field[N]$ and its trivial $N$-action.
The tensor product of the two sections proves separability.

For label $(a,b)$ take on the upper side one line $v_x$ at each $x=tK$ in grade $h_x=ts^at^{-1}$, with coset permutation twisted by $\mathrm{sgn}^b$.
Use the quotient basis $w_g$ below.
The transmission map from the upper to the lower balanced product is
\[
 v_x\ot (p_x u_n)\longmapsto (p_x u_1)\ot w_{h_x n}.
\]
These are bases on both sides.
The map preserves grades and the signed permutation action.
Both function actions select $x$.
Left and right multiplication by $u_j$ on the source replace $n$ by $h_x^{-1}j h_x n$ and $nj$, respectively, by the upper crossing.
On the target they multiply the index $h_x n$ on the left and right by $j$, precisely the same result.
This proves transmission, and substitution with Proposition~\ref{sIII:point} gives exchange.
The closed composite has parent object $(B_2^a+E)\ot B_2^b=A+C+D+2E+F+\mathrm G+H$ by the regular unitor.
Indeed at $1$ one has the three cosets, at $r$ the same three permuted regularly by $N$, and at $s$ the three decompositions into an odd element times an even one, permuted by conjugation with a sign.
The latter action has trace $-1$, giving $D+2E$.
\end{proof}

\step{Ends of the exchange wall}
In either local toric code the two simple points from the identity to $A_{em}=\one+em$ are $M_z=z\ot A_{em}$ for $z=\one,e$.
Indeed the regular incidence gives a local module and multiplication by $u_1$ identifies the multiplicity spaces of the two labels in each coset of $\langle em\rangle$.
Against the reversed point $A_{em}\ot z'$ the quotient multiplies the middle factors, giving $zz'+zz'em$.
Closing keeps these actions and maps, sending the two points to $B_2^i+E$ and $D+B+C$ for $i=a$, or $B_2^i+E$ and $D+B+F$ for $i=b$.
The parent decompositions are read from the table with the right actions retained.

\begin{expl}[A square with two points]\label{sIII:square}
Take a $2\times2$ patch of \eqref{eq:H} with regular $B_3$ above $M$ and its reverse, and all exterior slots trivial.
The four spin dimensions are $12,12,36,36$ since one internal half-label per site is free.
Write $x,y,z,w$ for the cosets in row order and $g,h$ for the two odd grades.
If the northwest east slot is $i$, the link equations determine the other edge labels and give $h=i^{-1}g^{-1}i$.
There are $2^4\cdot6\cdot3=288$ matched states.
The eastward bonds impose $x=y$ and $i^{-1}z=w$.
The southward bonds give $x=z$ and $y=iw$.
Here the southeast north slot is $i^{-1}$, so sliding its mark forward replaces $(w,h)$ by $(iw,ihi^{-1})$.
This leaves $36$ basis states before the face test.
In the face chart the six choices of $i$ at fixed $x,g$ are averaged with equal weights, leaving six independent states, as predicted by the grade-$1$ part of the fusion.

The larger diagram records algebraic compositions, with this square as a finite Hamiltonian test.
\end{expl}
\section{The pointed invariant and quasi-local transport}\label{sec:phase}
A bulk vacuum, a specific boundary of that vacuum, and a rule for joining two samples are three different inputs.
The distinction persists even for a path of commuting Hamiltonians.
We first isolate the invariant determined by the vacuum, then give an obstruction to continuing a prescribed boundary.
In \S\ref{sec:transport} we transport a system of physical defects together with its sewing operations.

\subsection{An invariant of the oriented vacuum}
\begin{dfn}[Pointed completion]\label{df:pointed}
Let $\omega$ be a pure infinite-plane ground state.
Consider representations of the spin algebra that, for every cone, can be made equal to the vacuum representation outside that cone by unitary equivalence.
Use the intertwiners of representations.
Assume the transportable cone sectors have a unitary braided tensor category with the chosen orientation, and their finite sums of irreducibles form a fusion category $\CB_\omega$.
Define the \emph{pointed completion}
\[
    \mathfrak D(\omega)=\big(\M(\CB_\omega),\one\big).
\]
The point specifies the vacuum region.
A pointed triequivalence is complex-linear and includes a chosen equivalence from the image of this region to the target vacuum.
This includes all allowed separable condensations without choosing boundary Hamiltonians.
\end{dfn}
\begin{thm}[Invariance and detection]\label{thm:pointed}
A unitary braided equivalence of the finite sector categories induces an orientation-preserving pointed triequivalence of the completions, compatible with successive transports up to coherent comparison.
Conversely any such pointed triequivalence induces a braided equivalence of the finite sectors.
In particular the pointed completion is invariant along a bulk spectral flow under the following sufficient hypotheses of \cite[Theorem 6.1 and the end of its proof]{Ogata}.
\begin{enumerate}
\item The endpoints are pure gapped ground states of uniformly bounded finite-range interactions on the plane.
The initial representation has nontrivial sectors and approximate Haag duality.
\item The states satisfy $\omega_1=\omega_0\circ\alpha$ for an approximately factorizable automorphism in the sense of that theorem.
\end{enumerate}
The finiteness assumption on the sector category is needed at just one endpoint.
\end{thm}

\begin{proof}
The cited result gives the braided equivalence, including preservation of exchange in its proof.
An equivalence preserves irreducibility and finite sums.
Approximate factorization controls the action separately in a cone and its complement, allowing a correction near the cone boundary and a controlled inner conjugation.
This hypothesis is stronger than pointwise approximation of individual observables by local ones.
See \cite{NO} for factorization results for local dynamics.

For a braided equivalence $F$ use the tensorator $J_{X,Y}:FX\,FY\to F(XY)$.
Transport a product by $F(m)J$, an incidence by $F(a)$, each action by $F(l)J$ or $F(r)J$, and a local map by $F(t)$.
Naturality and braidedness preserve both signs of the contact laws, including the coincidence of the two restricted actions on each bi-bimodule.
Transport units using the unit constraint.
Separability sections transport as well.

For either direction of sewing let $q:XY\to X\ot_TY$ and $q'$ be the corresponding quotient after transport.
There is a unique comparison $c$ with
\begin{equation}\label{eq:flowq}
           c\,q'=F(q)J_{X,Y}.
\end{equation}
Indeed the right side is itself a coequalizer by equivalence, or a coisometry with the transported balance as Gram.
Thus $c$ is unitary in normalized coordinates.
For a stack of walls this is an algebra isomorphism preserving both incidences.
Its comparison at wall level is the \emph{graph bi-bimodule} $\Gamma_c$.
At a change of exterior the two actions identify the whiskered junctions exactly as in \eqref{eq:pseudo}.

Pull any comparison back along all the quotients in its input.
The resulting equation for rebracketing is the tensorator equation, and for interchange it is preservation of the oriented crossing.
The graph evaluations \eqref{eq:graph} reduce changes of exterior to the same equations with the outside actions attached.
Since the quotient maps are epic this also proves the modification equations.
For successive functors $F,G$ both ways of comparing a quotient pull back to $GF(q)G(J^F)J^G$.
This proves compatibility with composition and its associativity.
A braided quasi-inverse gives the inverse transport.

Conversely, take the endomorphisms of the identity wall on the distinguished region.
In \eqref{eq:chi}, inserting units at the northeast and southwest corners first identifies the two products with the ordinary tensor product.
Inserting units at the northwest and southeast corners then gives the braiding on the southwest and northeast entries in that order.
Whisker by the specified vacuum equivalence and its inverse.
The trifunctor unit comparison and the counit of the equivalence identify the identity walls.
Preservation of the interchanger and its unit specializations carries this construction to the one at the target.
Thus the induced functor $F$ on these endomorphisms, with tensor comparison $J$, satisfies
\[
 J_{Y,X}\,\beta'_{FX,FY}=F(\beta_{X,Y})\,J_{X,Y}.
\]
It is an equivalence since both the local comparison and the whiskering are equivalences.
\end{proof}
Appendix~\ref{app:proofs} gives the cone estimate for a rapidly decaying generator.
With bounded-spread Haag duality as in \cite[Assumption~1 and Thm.~1.1]{BK}, this invariant agrees for the square-lattice Levin--Wen vacuum with the reconstructed completion, as explained there.
No classification of bulk phases follows.
\subsection{An obstruction to transporting a boundary}\label{sec:nolift}
Sullivan, Wen and Potter \cite[\S IV B]{SWP} explain why an adiabatic loop exchanging $e$ and $m$ in the toric code exchanges the two gapped boundary types, obstructing a gapped boundary of the same period.
For a layer exchange in a bilayer toric code we give a finite-size gap bound for a prescribed boundary, allowing noncommuting repairs.
Work on the edges of a square lattice with a pair of qubits per edge.
Let $S_e$ swap that pair and set
\[
 U_s=\prod_e \exp\!\left(\frac{i\pi s}{2}(1-S_e)\right),\qquad 0\le s\le1.
\]
On the plane this denotes the on-site automorphism on local observables.
Take two identical toric codes and conjugate by $U_s$.
The bulk gap is constant and $U_1=S$ is layer exchange, a symmetry of the Hamiltonian.
Following this identification around the loop exchanges the two electric sectors, as detected by their distinct string operators.

On an $L$ by $L$ square of plaquettes let $H_L^0$ have the following checks, with energy $(1-g)/2$ for a stabilizer $g$.
Stars are products of $X$ on incident edges of the finite graph, faces are products of $Z$ around plaquettes.
\begin{itemize}[leftmargin=1.6em,nosep]
\item In layer one use all faces, only strictly interior stars, and $Z_e$ on every perimeter edge.
\item In layer two use all faces and all stars, including truncated boundary stars.
\end{itemize}
Thus a $Z$ string can end freely on the first boundary.
The two layers together give a fixed interface to the trivial exterior.

\begin{thm}[Obstruction to a gapped boundary lift]\label{thm:nolift}
There is no family of uniformly gapped Hamiltonian loops $H_L(s)$ based at $H_L^0$ that agrees term by term with the above bulk path off a fixed-width perimeter strip and has uniformly bounded finite-range $C^1$ interactions and first derivatives.
Boundary interactions may couple the layers and need not commute.
More precisely, writing $\gamma_L$ for the minimum gap above a simple ground state, and zero if simplicity fails, for every $\epsilon>0$
\[
                   \gamma_L=o\big(L^{-1/3+\epsilon}\big).
\]
The exponent is an upper bound on the gap.
No optimality is asserted.
\end{thm}
Moving the boundary with $U_s$ preserves the gap but exchanges the two boundary conditions.
Appendix~\ref{app:lift} detects the obstruction to returning by the unequal abilities of the two strings to terminate, allowing noncommuting boundary repairs.

\subsection{Quasi-local transport of physical sewings}\label{sec:transport}
Even when every sample admits a gapped deformation, a change of filling transforms as $T\mapsto U_bTU_a^\dagger$.
Separate Lieb--Robinson bounds for the two conjugations do not control this map, even for $T=1$.
We use local classical controls to treat them together.

\subsubsection{Operations on the endpoint bands}\label{sec:opt}
Use finite samples of scale $n$ on the square lattice or its periodic quotients, padded to common spin spaces with uniformly bounded site dimensions.
A pattern specifies local spins, interactions, cuts and boundary conditions, including intermediate stages of sewing.
Use a finite alphabet on each finite collection of experiments, with consistent local rules on overlaps.

Write $P_{a,e,n}$ for the chosen band projection for filling $a$ in an allowed exterior $e$.
A test $a\to b$ has a footprint $D_n$ containing the changed sites, of at most polynomial size.
All placements of the test have the same pair of patterns on the $c n$ neighborhood of $D_n$, for some $c>0$, after identifying those neighborhoods.
Outside $D_n$ the two patterns agree with each other.
A footprint may be an entire growing seam.
Nearby insertions must be tested together.

An operation is a uniformly bounded family $T_n$ supported on $D_n^{+r_n}$, $r_n=o(n)$, the same in all these placements, with
\begin{equation}\label{eq:leak}
  \sup_e\|P_{b,e,n}T_n-T_nP_{a,e,n}\|\longrightarrow0 .
\end{equation}
Allow uniform norm errors tending to zero in specifying the supports.
Identify two such families when their difference has
\begin{equation}\label{eq:null}
        \limsup_n\sup_e\|P_{b,e,n}T_n P_{a,e,n}\|=0 .
\end{equation}
The expression in \eqref{eq:null} before setting it to zero defines the operation norm.
The test includes the adjoint.
Products on successive patterns and adjoints descend by \eqref{eq:leak}.
Test any linear relation of pasted diagrams by \eqref{eq:null} on common outer samples, using the appropriate intermediate pattern at every step.
A disjoint union of independent samples uses their tensor product.
Require the exterior tests for each input to include \emph{every occurrence} of that input in the allowed diagrams, with its actual intermediate band.
This is essential because a distant boundary can select a sector.

Bounded sequences retain the scalars $\mathcal R=\ell^\infty(\mathbb N)/c_0$.
For complex scalars take a common fiber, replacing vanishing limits by limits along one free ultrafilter.
Synchronize $n$ across each diagram since reindexing can change the fiber.
For compact insertions one can instead require a single norm limit on the infinite exterior.

\subsubsection{One spectral flow for all changes of filling}
Assume the following conditions for $s\in[0,1]$.
\begin{enumerate}
\item With one range bound independent of pattern, exterior, size and parameter, each pattern has a finite-range Hamiltonian $H_{a,e,n}(s)$ with uniformly bounded $C^1$ interaction and derivative norms per site.
The term at a given location is determined by the pattern within a fixed radius there, throughout the path.
Identifications of common neighborhoods preserve these rules and their derivatives throughout the path, including at cuts and padded sites.
On independent disjoint components the Hamiltonian is the sum of the two Hamiltonians.
\item In each tested pattern a continuous spectral band $P_{a,e,n}(s)$ is separated from its complement by a common gap $\delta>0$, uniformly in size, context and parameter.
Test every intermediate pattern actually used in the diagrams, with the same gap bound and the same filter.
On independent components transport the product projection by tensoring the component flows, without requiring it to be an isolated band of the sum.
Band energies need not align across fillings.
\end{enumerate}

\begin{thm}[Simultaneous transport]\label{thm:simul}
With these hypotheses the endpoint operation spaces \eqref{eq:leak}--\eqref{eq:null} are isometrically isomorphic in both directions, with their adjoints, independent products, substitutions and all relations on common exterior tests.
One common quasi-adiabatic filter gives the isomorphisms.
For a contraction on a nonempty set $D$ containing the pattern change, a restriction of the flow computes its transported map to error
\begin{equation}\label{eq:rapid}
                     C_k |D|(1+r)^{-k}\qquad(k=1,2,\ldots)
\end{equation}
on the $r$ neighborhood, independently of the distant exterior.
The constants refer to the uniform local bounds and gap on the collection being transported.
With the same filter, path reversal gives the inverse and concatenation gives composition.

Consequently, if an initial physical realization of a defect tricategory uses these open tests and diagrams, its regions, walls, junctions, local operations and structural comparisons transport together.
A prescribed final sewing need not be its image.
\end{thm}
Appendix~\ref{app:flow} proves the theorem and the following corollary by a common controlled evolution.
\begin{cor}[No extra point intertwiners]\label{cor:pointflow}
At $s=0$ suppose the Hamiltonians have commuting local checks and the finite filled point openings have the stable complete-collar calculation of Corollary~\ref{cor:spin}.
At zero use the projections onto the full common kernels of the local Hamiltonian terms.
Keep a fixed pair of fillings $X,Y$ with common leads $A_1,A_2$ and regions $B_1,B_2$, with footprint inside a disk of radius $o(n)$ about the point.
Enlarge only unchanged surroundings.
Include complete exterior probes witnessing the norm of every local map for all sufficiently large $n$.
Then at either endpoint the space of point operations is isometrically
\[
             \mathcal R\ot_{\field}\Hom_{\Jcat}(X,Y).
\]
Here the right side means bounded sequences in the displayed finite-dimensional map space modulo norm-null sequences, with the limsup norm.
Each scalar fiber gives exactly the ordinary space of intertwiners.
For a fixed infinite exterior with a single norm-limit requirement the ordinary space is obtained directly.
\end{cor}
The conclusion holds on each finite diagram with the specified placements, uniform gaps and common filter.
For a family of diagrams require the markings, placements, size parameters and filter to agree on overlaps and use the same scalar fiber throughout.
Then the transports restrict to one another and give a triequivalence on the transported types.
This conclusion excludes growing holes with unbounded multiplicities and makes no completeness claim for new Hamiltonians at the endpoint.
Identifying the physical transport with a specified bulk equivalence additionally requires compatible charge insertions, including their absorption maps on walls.

\section*{Discussion}
\addcontentsline{toc}{section}{Discussion}
Both Morita compositions arise by sewing patches of the same spin system.
Complete cuts retain the multiplicities needed to detect intertwiners, while the spin inclusions fix the normalization of sewing.
On a common refinement one can compare the two orders of fusion with their relative phase intact.

The oriented vacuum determines the ambient braided category under the hypotheses of \S\ref{sec:registers}.
Which walls and junctions can be realized depends on the available modifications.
For a periodic strip, Theorem~\ref{thm:strip} answers the regularity question directly from open intervals, without a wall label.

The pointed invariant of Theorem~\ref{thm:pointed} requires only the sector hypotheses.
Transporting the actual sewing maps uses Theorem~\ref{thm:simul}, with truncation error controlled by \eqref{eq:worderror}.
The bulk gap alone guarantees neither a closed lift at a fixed boundary nor a path-independent identification of point channels.

The pointed separable $2$-Morita tricategory records charges and their condensations, but it does not determine the full invertible gravitational response.
In a bosonic phase, stacking an invertible $E_8$ layer increases the chiral central charge $c_-$ by eight and adds no nontrivial anyons \cite[arXiv p.~44, item~8]{K}.
Under the usual stacking rule the sectors become $\CB_\omega\boxtimes\mathrm{Vec}\simeq\CB_\omega$ as braided categories, so Theorem~\ref{thm:pointed} gives the same pointed completion.
\pdfbookmark[2]{Use of generative AI}{ai}
\subsection*{Use of generative AI}
The author conceived the main ideas of this work and directed the writing of the manuscript.
GPT-6.3 Astra contributed substantially to the development of the proofs.
The author takes full responsibility for the entire paper.

\clearpage
\appendix
\section{Local projections and sector measurements}
\subsection{Overlaps on the full tensor product}\label{app:local}
\begin{lem}[Common exterior charts]\label{lem:fill}
The vacuum projections are independent of the cut and commute with one another and with every represented edge or site endomorphism of the marks.
\end{lem}
\begin{proof}
We work on the required link matches as justified in Proposition~\ref{pr:spin}.
The two maps in \eqref{eq:fill} are adjoints for the trace metric, and $FF^\dagger=1$ since closing $i$ gives $d_i$.
At fixed perimeter labeling the filled evaluation has weight $\Tot^{-1}\prod_e\sqrt{d_{i_e}}$, the tree supplying all factors except the last.
Sphericality makes the order of final contraction immaterial.
In a tree chart in which the cut ends are adjacent the filling contracts with the unit vector
\[
 \xi=\Tot^{-1}\bigoplus_i\sqrt{d_i}\,\mathrm{coev}_i .
\]
The dual convention depends on the orientation of the cut.

We detail the simultaneous exits used in this argument.
Moving a mark across exterior slots merely changes the output basis of $F$.
A slide along an internal edge can be continued over the remaining slots of its incident vertex by naturality with the bent vertex tensor.
Thus passing a whole corner can equally be effected by the reverse path across its exterior complement with the framed full turn accounted for.
The difference after filling is an exterior unitary, by pivotal cyclicity, the hexagon and the unitary twist.
Replacing $F$ by $UF$ for such a unitary leaves $F^\dagger F$ unchanged.
More explicitly, for a bent corner $g:i\to W$ the relevant identity is
\[
 (g\ot1_{\bar X})\gamma_i^X=\gamma_W^X(1_{\bar X}\ot g).
\]
Factoring the right-hand crossing by the hexagon moves the entire corner to the boundary.
If the gap has gone once around the marked vertex, one retains the resulting twist on that exterior mark.
This argument compares filled contractions and never slides through an open hole.

For horizontally adjacent squares the southeast mark of the left square is the southwest mark of the right.
Continue its prescribed move across north also across east.
The second slide is exterior to the left face, and the two slides cross the full northeast corner at that vertex for the right face.
For vertically adjacent faces the upper southeast move passes a north leg exterior to the lower face.
At a diagonal intersection the same move at a shared southeast corner is exterior to the opposite face, or neither face needs a shared move.
Thus choose one unshared cut on each face with simultaneous exits.
The uncut union is a tree.
Its cut pairs occupy disjoint adjacent slots.
To verify the description for either contraction, sew that perimeter tree first and attach the remaining branches before or after closing its pair.
These other contractions and their weights are unchanged.
The two projections are consequently independent $\xi\xi^\dagger$ insertions in this chart.

Against a perimeter bond, cut elsewhere and sew that bond first.
Place the two marks outside as a pair.
In the shifts of Lemma~\ref{lem:local} the top and right pairs already exit.
On the bottom carry the pair forward across the southeast north leg, and on the left backwards over the northwest east leg.
The differences from the single-face exits are whole corners or exterior slots as above.
For a single shared vertex attach the extra edge as a branch.
For the edge map $b$ represented by $D_b$, naturality of the half-braiding for $b$ and $b^\dagger$ now gives
\[
 F D_b=b_{\rm out}F,\qquad F D_b^\dagger=b_{\rm out}^\dagger F
\]
with $b_{\rm out}$ independent of the cut label.
Taking the adjoint of the second identity proves commutation with $F^\dagger F$.
A single site uses the same argument with one mark.
\end{proof}

\begin{lem}[Three marked points]\label{lem:wedge}
For any two incident bonds the following table gives simultaneous coordinates after sewing their two-edge tree.
Write $X$ for the central mark.
Unlisted factors are untouched.
The letters $W,N,E,S$ in the table denote the neighboring marks.
\[
\begin{array}{c|c|l}
\text{directions}&\text{order}&\text{two actions at }X\\ \hline
\text{one of } W,N\text{ and one of } E,S&\text{incoming},X,\text{outgoing}
    & l\text{ or }u,\quad r\text{ or }d\\[2pt]
 W,N&W N X& (1_N\ot l)(\beta_{A_1,N}\ot1_X),\quad u\\[2pt]
 E,S&X S E& (r\ot1_S)(1_X\ot\beta_{S,A_2}),\quad d
\end{array}
\]
In the last two rows $N$ or $S$ may itself carry a nonregular action.
The listed lifted horizontal actions pass the exchanged algebra strand through that neighbor.
\end{lem}
\begin{proof}
Sew both edges by \eqref{eq:sew}.
All exterior slots can be carried outside the three marks by the hexagon and naturality, using the same moves for both operators.
In the first row the slots between the incoming and outgoing positions at $X$ are spectators.
No active strand is crossed.
For $W,N$ the west chart has order $W X N$.
Changing to the north chart crosses $X$ over $N$ by $1_W\ot\beta_{X,N}$ because the shift at the target changes from zero to one.
Transporting the west action gives
\[
 \beta_{X,N}(l\ot1_N)(1_{A_1}\ot\beta_{X,N}^{-1})
 =(1_N\ot l)(\beta_{A_1,N}\ot1_X).
\]
For $E,S$ the change from $X E S$ to $E X S$ crosses $X$ over $E$.
Carry $E$ back across the pair $X S$ by $\beta^{-1}_{X S,E}$.
The net change is $1_X\ot\beta^{-1}_{S,E}$.
By naturality with the south coupon this leaves the south test on $XS$ and gives the stated east action.
These moves require no full turn of any mark.
\end{proof}

\begin{prp}[Incident bonds]\label{pr:comm}
Incident bond projectors commute with one another and with both site projectors on an ordinary bimodule.
\end{prp}
\begin{proof}
It remains to check incident bonds on their required matches.
For a left and right pair at $X$ expand both by \eqref{eq:bond}.
The two cups and the two remote actions are independent.
At $X$ the two orders agree by the mixed action law.
For $u=u^l_X$ and $d=d^r_X$ this is just restriction of $l,r$ and includes all four choices of a left and a right direction.

In the $W,N$ chart the north balance on $N X$ is a left $A_1$-intertwiner for the lifted action.
In fact $u(1_{B_1}\ot l)=l(1\ot u)(\beta^{-1}_{A_1,B_1}\ot1)$ by \eqref{eq:slide}.
Moving $A_1$ past the north action on $N$ by naturality leaves the crossing with $B_1$ just canceled by this identity, since the two legs of $e_{B_1}$ cross together.
Thus moving the west action through the entire north balance preserves it.
For $E,S$ use
\[
 r(d\ot1_{A_2})=d(r\ot1_{B_2})(1_X\ot\beta_{B_2,A_2}),
\]
which follows by lower centrality and associativity.
The same two-leg cancellation makes the south balance a right $A_2$-intertwiner.
In either case the transverse projection then commutes with the horizontal balance by \eqref{eq:bond}.
This argument uses neither flatness nor endpoint matching.
Both $p_s$ are bimodule maps and preserve the restricted actions, so they commute with every incident bond projector.
On failed link sectors the argument of Proposition~\ref{pr:spin} applies.
\end{proof}

\begin{cor}[Keeping both routes]\label{cor:both}
For an ordinary bimodule $X$ between regular neighbors, let $u_i,d_j$ range over the upper and lower routes in \eqref{eq:upper}--\eqref{eq:lower}.
One may impose the four corresponding bond projectors in place of the two site penalties.
The enlarged list commutes and has the same joint range.
\end{cor}
\begin{proof}
Equation~\eqref{eq:slide} works for both routes, and $u_i,d_j$ commute for all $i,j$.
For $d^r_X$ this follows from the right identity of \eqref{eq:slide}.
For $d^{l,-}_X$ apply its left identity along $a_1^d$ and use
$\beta^{-1}_{B_2,B_1 X}=(\beta^{-1}_{B_2,B_1}\ot1)(1\ot\beta^{-1}_{B_2,X})$.
Hence the incident-bond proof still applies.
On each regular leg use \eqref{eq:over} and the fact that $p_s$ intertwines the actions.
\end{proof}

\subsection{Descent through a region}\label{app:desc}
\begin{lem}[Four balancing identities]\label{lem:desc}
The crossed actions in \eqref{eq:stackl}--\eqref{eq:stackr} descend through both indicated quotients and give a bi-bimodule.
For regular inputs they yield \eqref{eq:wall} with the stated incidences.
\end{lem}
\begin{proof}
Denote by $L,R$ the crossed maps on the right before $q$.
As in Figure~\ref{fig:square}, $B=B_2$.
Write $E,E_{ij}$ for the three $B$-balances.
We claim
\[
 EL=L(E_{14}\ot1)=L(1\ot E),\qquad
 ER=R(E\ot1)=R(1\ot E_{25}).
\]
For $L(E_{14}\ot1)$ move $d_{A_1}$ through $l_M$ and $u_{A_4}$ through $l_P$.
The identities used are
\[
 l_M(d_{A_1}\ot1)=d_M(l_M\ot1)(1\ot\beta_{B,M}),
 \qquad l_P(u_{A_4}\ot1)=u_P(1\ot l_P).
\]
The cup legs cross $M$ together and pass it by naturality.
For $L(1\ot E)$ use ordinary mixed associativity at $M$ and
$l_P(1\ot u_P)=u_P(1\ot l_P)(\beta_{A_4,B}\ot1)$, so the cup passes $A_4$.
For $R(E\ot1)$ use $r_M(d_M\ot1)=d_M(r_M\ot1)(1\ot\beta_{B,A_2})$ and mixed associativity at $P$.
For $R(1\ot E_{25})$ use
$r_M(1\ot d_{A_2})=d_M(r_M\ot1)$ and
$r_P(1\ot u_{A_5})=u_P(1\ot r_P)(\beta_{P,B}\ot1)$.
These are exactly the two signed restrictions and centralities.

Thus both quotients in each formula are respected, including for regular inputs.
Before quotienting, associativity uses the hexagon to cross a factor past a product.
For mixed associativity both orders cross $A_4$ past $M$ and $P$ past $A_2$ on disjoint pairs, then cross $A_4$ past $A_2$.
Both now act on $A_1 M A_2 A_4 P A_5$ by the two ordinary mixed laws.
The identities descend along epimorphisms.
The upper action is $q(u_M\ot1)$ and the lower $q(1\ot d_P)$ on representatives.
In the opposite descriptions the inverse upper crossing past $P$ cancels $\beta_{P,B_1}$ in \eqref{eq:stackr}, and the lower crossing past $M$ cancels the inverse in converting \eqref{eq:stackl} to a right action.
This proves both endpoint matches, also for the composite wall algebras.
Normalization is proved next.
\end{proof}

\subsection*{The product of parallel bonds}
The next calculation gives the normalization and the exact operator that replaces two parallel links.

\begin{lem}[Braided multiplication preserves the required dagger structure]\label{lem:prod}
For normalized algebras $A,A'$ let $R=A A'$ with multiplication $(m_A\ot m_{A'})(1\ot\beta_{A',A}\ot1)$.
Use $r_0,l_0$ for the two crossed actions of $R$ on $MP,NQ$ before any vertical balances.
Then
\begin{equation}\label{eq:identity}
 (r_0\ot1)(1\ot l_0^\dagger)
  = C^\dagger\big(E_A(M,N)\ot E_{A'}(P,Q)\big)C .
\end{equation}
$R$ is a normalized special dagger Frobenius algebra.
For wall algebras composable over $B$ the same holds for its coisometric algebra quotient $T=A\ot_B A'$.
The actions in Lemma~\ref{lem:desc} are normalized.
\end{lem}
\begin{proof}
Expand the right-hand side by the second expression in \eqref{eq:bond}.
Move $\beta_{P,N}$ through $l_N^\dagger$ by naturality.
It becomes the crossing of $P$ past $A$ and then past $N$.
Move the final inverse crossing through $r_P$.
It becomes the inverse crossings of $A'$ and $P$ with $N$.
The crossings of $P$ with $N$ cancel, leaving $\beta_{P,A}$ and $\beta_{A',N}^{-1}$ on disjoint slots, exactly the left side.
For regular inputs the right side equals $m_R^\dagger m_R$ and the left side equals $(m_R\ot1)(1\ot m_R^\dagger)$.
Taking adjoints supplies the second Frobenius identity.
Specialness follows from the unitary crossing and specialness of both factors.

Let $a:R\to T$ be the quotient and $J=a^\dagger a$.
The kernel is a two-sided ideal and is reducing by the free-module splitting argument of Lemma~\ref{lem:dag} applied to the regular $R$-bimodule.
Thus $Jm_R=m_R(J\ot1)=m_R(1\ot J)$.
The multiplication and its adjoint restrict to this summand, with unit $a h_R$, so the Frobenius and special identities persist.
Finally \eqref{eq:stackl} and \eqref{eq:stackr} express each descended action precomposed with a coisometry as a coisometry.
Hence the actions are coisometries and Lemma~\ref{lem:dag} gives their dagger identities.
\end{proof}

\subsection{Separability and commuting regular quotient projections}\label{app:scope}
\begin{prp}[Sharp regular-wall criterion]\label{th:sharp}
Let $A$ be any unital algebra in a unitary fusion category, with no separability assumption.
Put $\delta=m^\dagger$, $h=m\delta$ and $D=\delta h^{-1}m$.
This is the unique orthogonal projection onto $(\ker m)^\perp$, the regular two-site quotient.
Then
\[
 [D\ot1,1\ot D]=0
 \quad\Longleftrightarrow\quad
 (m\ot1)(1\ot\delta)=\delta m=(1\ot m)(\delta\ot1).
\]
Consequently some isomorphic presentation admits commuting regular quotient projections if and only if $A$ is separable.
\end{prp}
\begin{proof}
The unit gives a right inverse to $m$, so $h$ is invertible.
The intersection of the images of $\delta\ot1$ and $1\ot\delta$ equals the image of $(\delta\ot1)\delta$.
Indeed, after taking adjoints, a map out of $A^3$ factoring through multiplication on each adjacent pair factors through triple multiplication.
To see this, write $b=f(m\ot1)=g(1\ot m)$ and insert the unit in the first position to get $f=g(\eta\ot1)m$.
The converse follows from associativity.

If the projections commute, $(D\ot1)(1\ot\delta)$ has image in this intersection.
Write it as $(\delta\ot1)\delta T$.
Applying $m\ot1$ gives
\[
 (m\ot1)(1\ot\delta)=(h\ot1)\delta T .
\]
Postcompose with $1\ot\eta^\dagger$ to obtain $m=hT$.
Precompose the displayed equality with $\eta\ot1$ to obtain $\delta=(h\ot1)\delta h^{-1}$.
Substituting gives $(m\ot1)(1\ot\delta)=\delta m$.
Its adjoint gives the other Frobenius identity.

Conversely the Frobenius law makes $h$ bimodule linear, so $\delta h^{-1}$ is a bimodule section of $m$.
Using its value at the unit as separability element gives $D$ by the regular balance formula.
The two adjacent balances commute by associativity at the common site, as in Proposition~\ref{pr:comm}.
For the assertion up to isomorphism use \cite[Thm.~4.13]{GYZ}.
\end{proof}

\step{A nonseparable wall algebra}
In finite Hilbert spaces take $B_1=B_2=\one$ and $A=\field[\epsilon]/(\epsilon^2)$.
For any one-site metric choose orthonormal $x,y$ with $y$ spanning $\field\epsilon$.
Then $\ker m$ is spanned by $yy$ and $xy-yx$.
The projection of Proposition~\ref{th:sharp} fixes $xx$, kills $yy$, and averages $xy,yx$.
Thus $4[D_{12},D_{23}]yxx=xyx-xxy\ne0$.
This tests only the orthogonal regular quotients.

\subsection{Sector measurements}\label{app:paths}
We count the sectors at the empty rim of Figure~\ref{fig:paths} and then describe the measurements for a general junction.

\subsubsection{The empty toric-code rim}\label{app:empty}
Keep the eight sites with the center empty and test extension by one full layer.
Work with the equivalent parity, matching and flip constraints on the joint matched space.
Let $n$ be the number of uncondensed sides.
The constrained Hilbert space of the rim has three registers
\[
 I\ \text{(four inward bits)},\qquad O_{\rm ext}\ \text{(twelve outward bits)},\qquad h\ \text{($n$ path bits)}.
\]
Indeed the four edges on a condensed path are in equal superposition independently by the bond tests.
On any other path the three even parities propagate its first bit $h_s$ to determine the remaining edges for fixed $I,O_{\rm ext}$.
The word $W_s$ translates $h_s$.

Tracing out the new layer in the projector onto the enlarged constrained Hilbert space gives a scalar multiple of the rim projector.
To see this, expand the commuting parity and flip projectors in Pauli words.
Only products supported entirely on the rim survive the trace.
An outer parity uses a private external leg, so no new parity product survives.
The remaining new matching checks each use a distinct outer half-edge.
For the flip words, a face crossing the cut has a tangential edge on the new layer belonging to no other such face.
If it meets a unit site, one such edge touches a unit site as well and cannot be canceled by a bond.
Indeed the new sites across the top and bottom continue the respective region and those at the two wall ends continue the wall.
Every all-$B$ face is already a product of bond flips.
The remaining exterior bond flips have distinct edges.
This leaves precisely the internal constraints.
Here one may use the bare Pauli flips throughout, since imposing the matches first gives the identical joint projector.

For any crossing involution $R\ot S$ and operation $O$ satisfying \eqref{eq:op}, both $\psi$ and $(O\ot1)\psi$ are fixed by $R\ot S$ for every $\psi$ in the enlarged constrained Hilbert space.
Hence $([O,R]\ot S)\psi=0$.
Full support of the partial trace gives $[O,R]=0$ on the rim.
Conversely these commutations suffice.

The restrictions of matching checks measure every bit of $O_{\rm ext}$.
The crossing faces flip consecutive pairs of $O_{\rm ext}$ cyclically, possibly translating $h$ as well.
The two outward wall bonds flip single bits at the wall ends.
Along an uncondensed path take the four crossing faces sharing edges with it and the two touching its corners.
Their product flips that path and the two outward wall bits.
The end bonds cancel the latter, leaving the translation of $h_s$ alone.
Thus all translations of $O_{\rm ext},h$ occur, and none changes $I$.
The commutant is
\[
 \End(\field^{16})\ot\field[(\mathbb Z_2)^n]
 \simeq\bigoplus_{2^n}\Mat_{16}(\field).
\]
Its central characters are exactly the independent path signs in \eqref{eq:toric}.
The matrix size records the four inward bits.
The number of simple sectors is $2^n$.

\subsubsection{Buffered measurements and exact exterior states}\label{sec:states}
Consider finite-support operators commuting with every exterior check, modulo those that vanish on the constrained Hilbert space of a sufficiently large open collar, as in the logical-operator approach of \cite{Haa}.
The quotient is $\TT_a$.
Indeed restriction to a collar containing the support gives \eqref{eq:op}.
Further extension keeps exactly the same left matrix, proving stability of the null ideal.
Conversely extend $O\in\TT_a$ by zero off $\Hz(ab)$.
On a larger sample take
\[
 \widetilde O=(O\ot1)\Pi^{\rm spin}_{ac},
\]
where the second factor is the product of its spin checks.
The factors commute by the extension test.
Every check meeting the initial support is included if the extra layer is complete and fixes the projection on both sides.
Every other check commutes by locality and full commutation.
Thus this is a genuine local lift.

For a measurement supported between two complete buffers, compress to the constrained Hilbert space of the middle collar.
Testing a three-collar inclusion on both sides gives $T(yxz)=yO(x)z$ after absorbing the two weights into $y,z$.
Testing $x=E_{ij}$ with $y=E_{pi}$, $z=E_{jq}$ makes the corresponding entry independent of $i,j$ in a block.
Varying the tested row, column and block kills all other entries.
Conversely block scalars reduce both seams.
Lifting with buffers on both sides and leaving an unused layer at the hole gives exactly $Z(\TT_a)$, the ordinary algebra center.

\step{States}
Take an exhausting sequence of cuts and density matrices on $\Hz(ab)$ consistent under spin partial trace.
In \eqref{eq:blocks} the inclusion inserts the unit vector $\Omega_{b,\alpha}$ adjoint to the middle functional of Proposition~\ref{pr:sew}.
Tracing out the added collar kills cross-block terms by orthogonality and gives precisely
\begin{equation}\label{eq:state}
 \rho_{ab}=\bigoplus_\alpha \sigma_\alpha\ot
 \Tr_{V_{b,\alpha}}|\Omega_{b,\alpha}\rangle\langle\Omega_{b,\alpha}|,\quad
 \sigma_\alpha\ge0\text{ on }V_{a,\alpha},\quad \sum_\alpha\Tr\sigma_\alpha=1.
\end{equation}
Here $\sigma_\alpha$ is the outer partial trace of the larger diagonal block.
Iterating shows independence of the cut, and the formula conversely gives consistent families.
Common enlargements remove dependence on the exhaustion.
Extreme families have rank one in one block.
The lifted unitary group of that block, extended by identity on the complementary spin space, acts transitively.
Arbitrarily distant central tests distinguish different blocks beyond any finite support.
Thus the simple labels classify these extreme families up to finite-support check-preserving unitaries.

\section{Reconstruction from intervals and finite-width strips}
\subsection{Three intervals determine the fusion category}\label{sec:intervals}

An oriented cut recovers a fusion category whose center gives the ambient braided category.
The extra information is the placement of the interval algebras inside one another, including the identifications by translation.

For the translation-invariant square-lattice Levin--Wen model of \cite{JNPW}, write $P_D$ for the joint ground projection of the checks internal to a rectangle $D$.
Take a horizontal boundary with the material below it, and choose rectangles $R\subset D$ sharing precisely the boundary interval $I$, with a buffer on the other three sides.
Use the compressed operators
\[
 \mathcal I(I)=P_D\,\mathcal A(R)\,P_D\big|_{\operatorname{im} P_D},
\]
where $\mathcal A(R)$ is the full spin algebra on $R$.
In this model the space is an algebra.
Further compression identifies representatives at larger buffers.
Compute inclusions using a common buffer, and use translations to identify equal lengths.
These statements use \cite[Definition~2.10, Lemma~2.13, Construction~2.28, Theorem~4.8 and Remark~4.9]{JNPW}.
The choice of side matters in Remark~4.9.

Group $r$ consecutive sites into one slot, with $r$ sufficiently large for these local calculations.
Let $I_n$ be the algebra of $n$ slots.
For adjacent intervals write $a\otimes b$ for the product of their images in the algebra of the union.
The reconstruction uses the finite-dimensional $*$-algebras $I_1,I_2,I_3$ and their ordered interval embeddings, with translates identified.
In particular, $I_2\otimes 1$ and $1\otimes I_2$ lie in a common $I_3$ and share the middle copy of $I_1$.
For the model above, \cite{JNPW} gives the presentation in the following theorem with $X$ the $r$th power of the sum of the simples.

\begin{thm}[Three boundary intervals]\label{thm:threeintervals}
Suppose the ordered algebras $I_n$ for $1\le n\le 3$ admit simultaneous $*$-isomorphisms
\[
 I_n\simeq\End_{\CS}(X^{\otimes n})
\]
carrying juxtaposition to ordinary tensoring, for some unitary fusion category $\CS$ and an object $X$ containing every simple.
Then the algebras and embeddings determine $\CS$ up to unitary monoidal equivalence, and hence its center up to unitary braided equivalence.
Neither a presentation nor a projection selecting the tensor unit is supplied to the reconstruction.
\end{thm}

\begin{proof}
\textit{Finding a candidate for the empty slot.}
Write $1$ for the identity of $I_1$.
Search for a minimal projection $p\in I_1$ and a partial isometry $w\in I_2$ satisfying
\begin{align*}
 (p\otimes 1)I_2(p\otimes 1)&=p\otimes I_1,\\
 w^*w=p\otimes 1,\qquad ww^*&=1\otimes p,\qquad
 w(p\otimes p)=p\otimes p,\\
 w_n(p\otimes a)&=(a\otimes p)w_n
 \quad(a\in I_n,\ n=1,2),\\
 w_1=w,\qquad w_2&=(1\otimes w)(w\otimes 1).
\end{align*}
All tests are finite matrix equations, with the last intertwining test taken on a basis.
One may test a single minimal projection in each matrix block since simultaneous conjugation by tensor powers of a one-slot unitary transports solutions.
A copy of the actual tensor unit and its unit constraints give a solution.

\textit{Why every solution works.}
For the proof only, use a presentation from the hypothesis and suppress associators by coherence.
Denote the simple summand of $X$ selected by $p$ by $g$.
The corner equality implies that $g\otimes x$ is simple for every simple $x$, by cutting down further by a minimal projection for $x$.
Taking $x=g^*$ shows $g\otimes g^*\simeq\mathbf 1$, so $g$ is invertible.
The test for $n=1$ splits $w$ into unitaries $w_x\colon g\otimes x\to x\otimes g$, identical on repeated copies by the matrix units of $I_1$.
Write $w_{\mathbf 1}=\lambda\,1_g$.
For any $t\colon z\to x\otimes y$ between a simple and a product of simples, take the entry $z\otimes\mathbf 1\to x\otimes y$ of a matrix in $I_2$.
The test for $n=2$ gives
\[
 (1_x\otimes w_y)(w_x\otimes 1_y)(1_g\otimes t)
 =\lambda(t\otimes 1_g)w_z.
\]
Thus $\gamma_x=\lambda^{-1}w_x$ extends by direct sums to a natural unitary half-braiding on $g$.
Indeed the displayed equation on a complete family of simple inclusions gives its tensor law, and $\gamma_{\mathbf 1}=1_g$.

Let $h$ be the inverse of this central invertible object, and set $Y=X\otimes h$ in $\CS$, using the underlying object of $h$.
The unitary $D_n\colon Y^{\otimes n}\to X^{\otimes n}\otimes h^{\otimes n}$ moves each $h$ to the right past the subsequent copies of $X$ by its half-braiding, preserving the order of the $h$'s.
Then
\[
 a\longmapsto D_n^*(a\otimes 1_{h^{\otimes n}})D_n
\]
is a $*$-isomorphism onto $\End_{\CS}(Y^{\otimes n})$ because $h$ is invertible.
These maps respect juxtaposition.
For $m+n$ factors one first applies $D_m\otimes D_n$, then slides $h^{\otimes m}$ across $X^{\otimes n}$.
This last slide intertwines every endomorphism of the second $X$ block by naturality.
In this presentation $p$ selects $g\otimes h\simeq\mathbf 1$ and $Y$ still contains every simple.

There may still be phases in the transported $w$.
Repeating the two intertwining tests with $g=\mathbf 1$ gives $\lambda=1$ since $w$ fixes $p\otimes p$.
Under the unit identifications the transported $w$ is therefore $\chi_Y$ for a unitary monoidal natural automorphism $\chi$ of the identity.
Conjugate each algebra by $a\mapsto U_n a U_n^*$ with
\[
 U_n=\bigotimes_{j=1}^{n}\chi_Y^{\,j-1}.
\]
This too respects juxtaposition, since the extra factor on the second block of length $n$ after a block of length $m$ is $(\chi_{Y^{\otimes n}})^m$, central in its endomorphism algebra.
On the source $\mathbf 1\otimes Y$ of $w$ the operator $U_2^*$ acts by $\chi_Y^{-1}$, and on the target $Y\otimes\mathbf 1$ the operator $U_2$ acts by the identity.
Thus $w$ now moves an empty slot with the ordinary unit constraints.
These changes of presentation are used only to justify the calculation below.

\textit{Fusion spaces and associators.}
Choose one minimal projection $e_i$ in each block of $I_1$, taking $e_0=p$.
Choose orthonormal bases of
\[
 V_{ij}^{a}=(e_i\otimes e_j)I_2(e_a\otimes p),
 \qquad s^*t=\langle s,t\rangle(e_a\otimes p).
\]
Write $t_{ij}^{a}$ for a basis element, suppressing multiplicity indices.
Normalize $t_{i0}^i=e_i\otimes p$ and $t_{0i}^i=w^*(e_i\otimes p)$.
In $I_3$ form
\begin{align*}
 L&=(t_{ij}^{a}\otimes e_k)(e_a\otimes w^*)(t_{ak}^{d}\otimes p),\\
 R&=(e_i\otimes t_{jk}^{b})(t_{ib}^{d}\otimes p).
\end{align*}
The middle factor of $L$ moves the empty slot left across $k$.
The final splittings in $L$ and $R$ use the first and the last two slots, respectively.
The relative position of the two copies of $I_2$ in $I_3$ thus allows us to compute $R^*L$.
In the adjusted presentation, deleting the empty slots identifies $V_{ij}^a$ with $\Hom_{\CS}(a,i\otimes j)$ and $L,R$ with the two usual fusion bases of $\Hom_{\CS}(d,i\otimes j\otimes k)$.
Consequently the scalar entries of $R^*L$ on $e_d\otimes p\otimes p$ take left coordinates to right coordinates.
Use these matrices for the associator on the additive category of simple labels with tensor multiplicities $\dim V_{ij}^a$.
Sending each label to its summand in $Y$, with tensor identifications given by the chosen splitting bases, is fully faithful and essentially surjective.
The overlap formula is precisely its monoidal compatibility equation.
This proves the pentagon.
For every solution $(p,w)$ and choice of projections and bases, the resulting functor is a unitary monoidal equivalence with $\CS$.
Thus the output is independent of these choices up to unitary monoidal equivalence.
\end{proof}

Two intervals do not suffice in general.
For the pointed categories of $\mathbb Z_2$ with associators $1$ and $\omega(a,b,c)=(-1)^{abc}$, take $X$ to be the sum of the two simples.
Both have $I_1=\mathbb C^2$ and $I_2=M_2(\mathbb C)\oplus M_2(\mathbb C)$ with the same ordered embeddings, given by the two entries of each pair grouped by their sum.
The categories are inequivalent since a normalized coboundary takes value $1$ on $(1,1,1)$.
Thus the three-slot bound in Theorem~\ref{thm:threeintervals} is optimal for the stated input data.

\subsection{The roles of regularity and phase}
\step{Regularity}
On an ordinary qubit let $P$ accept $01,10$.
Its translates commute and each open chain of positive length has a two-dimensional constrained Hilbert space.
But $P(b\ot1)=P(1\ot b)$ implies $b=0$ by testing the two basis inputs.
It cannot be a regular bond in the one-site translation convention.
Blocking pairs gives the two words $01,10$ as new letters and equality as the bond, in agreement with Theorem~\ref{thm:strip}.

The dual-number example of Appendix~\ref{app:scope} separately tests the necessity of separability for regular quotient projections.

\step{Phases of sewing}
Keeping only the ordered tensor category of point sectors need not determine the exchange.
On strict $\mathbb Z_9$-graded Hilbert spaces the two braidings with phases $\exp(\pm2\pi i ab/9)$ have the same underlying tensor product and maps.
A braided equivalence would send the generator to a unit $k$ modulo nine with $k^2=-1\bmod 9$, impossible already modulo three by self-exchange.
This example concerns forgetting exchange in the register theory.
The oriented interval procedure retains enough data to compute it.
The example of \S\ref{sec:intervals} explains independently the loss of associators when the third interval is discarded.

\subsection{Reduction of finite-width strips}\label{sec:strip}

We prove the criterion of \S\ref{sec:finitewidth} directly from the strip Hamiltonian.
\subsubsection{Folding a microscopic strip}
Fix the square-lattice string net of \S\ref{sec:intervals} on both sides of a straight, bi-infinite strip of bounded width.
Change the spins and checks arbitrarily inside that width, allowing checks across its edges.
Assume uniformly bounded spin dimensions, interaction range and local term count, commuting orthogonal checks, and a nonzero common range on every finite window.
Equivalence preserves the constrained spaces and their inclusions for open intervals.
One can select any consistent joint eigenspace by choosing the corresponding spectral projections.
Minimizing a frustrated sum over competing eigenspaces is a separate problem.

Cut off the unchanged upper and lower half-planes.
Assign all terms meeting the remaining columns, including the original crossing terms, to the strip.
Compress the two half-planes separately on buffered rectangles, leaving the strip spins free.
Each strip check commutes with both exterior projections.
Hence compression preserves products and adjoints on the algebra of these checks.
Taking matrix entries on the strip, the boundary calculation of \cite[Definition 4.6, Lemma 4.7, Theorem 4.8 and Remark 4.9]{JNPW} puts every check in the product of the two interval algebras and the full strip matrix algebra.
Use common rectangles for overlaps.
Their faithful inclusions preserve commutation.

More explicitly, in left-to-right order this is a chain in
\[
 \CD=\CS^{\mathrm{rev}}\boxtimes\CS,\qquad
 T_i=(Y_+\boxtimes Y_-)^{\oplus f_i}.
\]
Here $\mathrm{rev}$ reverses tensor order.
The upper material presents its opposite algebra on its bottom edge.
The linear duality map $f\mapsto f^\vee$ reverses both composition and tensor order, so $Y_+$ is the dual boundary generator.
Equivalently on that edge use precomposition on the skein Hom space in place of postcomposition.
The complementary slots contain all simples, giving the same faithfulness.
The $Y_\pm$ are the corresponding blocked boundary generators, and $f_i$ is the column spin dimension.
The compressed algebra on an interval is $\End_{\CD}(\bigotimes T_i)$.
On common rectangles it acts by postcomposition on $\Hom_{\CD}(W,\bigotimes T_i)$ for the complementary boundary word $W$.
Changes of rectangle retain the unmodified exterior inclusions.
Thus we keep the two boundary actions.
Applying a tensor-product spin chain classification just to the bare strip spins would lose them.

Block past the horizontal check diameter, including the boundary footprints.
Restrict each cell to the joint image $X_i$ of its internal checks.
Multiply the remaining checks at each cut and restrict.
The result is
\begin{equation}\label{eq:chain}
 P_i\in\End_{\CD}(X_iX_{i+1}),\qquad
 [P_i\ot1,1\ot P_{i+1}]=0 .
\end{equation}
We have derived \eqref{eq:chain} without a wall label.
From now on $\CD$ can be any unitary fusion category.
The ordinary spin case has $\CD=\mathrm{Hilb}_{\rm fd}$, where the interaction algebra and periodic graph descriptions go back to \cite{BV,Beigi}.

\subsubsection{The criterion}
For $I=(a,b]$ let $K_I$ be the image of the product $\Pi_I$ of internal bonds in $X_{a+1}\cdots X_b$.
Keep the isometries $K_{(a,c]}\hookrightarrow K_{(a,b]}K_{(b,c]}$.
Write $d$ for positive categorical dimension.
This counts multiplicities with fixed positive weights after removing the spectator bulk.
The constrained space on the entire rectangle can have much larger dimension.

Let $I^{+r}$ add $r$ cells on each side.
The support of $\tr_{\rm buffers}\Pi_{I^{+r}}$ is the smallest projection on the middle word whose extension by identities dominates $\Pi_{I^{+r}}$.
These decreasing projections have a limiting support $S_I$ at each finite interval.
Call the system \emph{uniformly supported} if one finite $r$ gives $S_I$ for every $I$.
Write $K_I^\circ=\im S_I$.
With a uniform buffer the raw system is recovered on long intervals by intersecting the supported middle with all original tests meeting the two end buffers.
The extra support projection need not commute with the end tests separately.

\begin{thm}[Strip normal form]\label{thm:strip}
For \eqref{eq:chain}, with $\sup_i d(X_i)<\infty$ and nonzero common range on every interval, consider
\begin{equation}\label{eq:bound}
                            \sup_I d(K_I)<\infty .
\end{equation}
\begin{enumerate}
\item For a periodic strip, \eqref{eq:bound} is necessary and sufficient for one finite blocking of the supported system to have a single regular bond $m^\dagger m$ of a special dagger Frobenius algebra in $\CD$.
The identifications preserve every aligned interval inclusion.
The supports are automatically uniform.
\item For a uniformly supported strip, without periodicity, \eqref{eq:bound} is necessary and sufficient for a uniform reduction to regular stretches separated by finitely many point replacements.
Here one may split each bounded cell isometrically, regroup across the old cuts and keep the two end factors.
All register sizes and move ranges are bounded independently of the length of the sample.
Choices can depend on position.
\item Equivalently, \eqref{eq:bound} says that the space of compressions of \emph{all} interval operators to a fixed larger buffer has uniformly bounded dimension.
If these compressions are scalar, uniform support follows as well.
Thus exact local indistinguishability in a fixed buffer suffices even for a nonperiodic strip.
\end{enumerate}
\end{thm}

\noindent The local maps in (ii) exist, although choosing them can require information from the whole strip.
On a ring the closing map must also be retained.

\begin{proof}
\step{A local measurement of the bound}
For fixed $r$ consider the range of the linear map
\[
 \End_{\CD}(K_I)\longrightarrow\End_{\CD}(K_{I^{+r}}),
 \qquad f\longmapsto\Pi_{I^{+r}}(1\ot f\ot1)\Pi_{I^{+r}}
                  \big|_{K_{I^{+r}}}.
\]
This need not be an algebra.
It is the same range as for all operators on the middle word.
Bounded dimension of $K_I$ bounds its operator space.
Conversely split $1_{K_I}$ into simple-copy projections.
Each compressed projection has range of dimension at most $D^{2r}\max_s d(s)$, with $D=\sup_i d(X_i)$ and $s$ simple.
If the operator range has dimension at most $h$, at most $h$ such images span the identity.
Their ranges span $K_{I^{+r}}$, bounding its dimension.
Short intervals are already bounded.
In the scalar case the scalar functional cannot change upon further extension since the larger space is nonzero and the inclusion is isometric.
Its support is precisely $S_I$.

\step{Removing transient ends}
Let $L_i(k)$ be the support on $X_i$ obtained from $k$ sites to its left, and $R_i(k)$ the right analogue.
On $(a,b]$ the support with buffers of length $k$ is
\begin{equation}\label{eq:trim}
                     \Pi_I L_{a+1}(k)R_b(k).
\end{equation}
Indeed, trace the two exterior products first.
Their positive partial traces commute with the internal tests and with each other by \eqref{eq:chain}, including when the ends coincide.
Taking support gives the formula.
Each one-sided sequence decreases in a finite-dimensional algebra.
In the periodic case there are only finitely many sequences up to translation.
Thus their stabilization, and that of \eqref{eq:trim}, is uniform.

Put $S_i=L_i(\infty)R_i(\infty)$.
The supported system is again \eqref{eq:chain}, on the sites $S_iX_i$ with the restricted bonds.
In fact $S_I$ lies under every site support in $I$ by extending far enough.
Conversely the intersection of the internal tests with all those site supports lies under \eqref{eq:trim} for every $k$.
In particular the supported two-site projector is
$P_i(L_i(\infty)\ot R_{i+1}(\infty))$.
It is below $S_i\ot S_{i+1}$, and $P_i$ acts as that projection there.
The restricted bonds have faithful partial traces on both legs, since the one-site support of a supported pair is the stabilized one-site support.
The same holds across any longer split, by taking sufficiently large outside buffers.
For the rest of this proof $X_i,P_i,K_I$ denote the supported data unless otherwise stated.
When the buffer is uniform the original bound and the supported bound are equivalent, since at most $2r$ original end cells need to be restored.

\step{The module category at a cut}
Form a finite semisimple dagger category $\CN_i$.
Start with the words $Z X_i$, $Z\in\CD$.
Retain the maps $f:Z X_i\to Z'X_i$ satisfying
\[
           (f\ot1)(1_Z\ot P_i)=(1_{Z'}\ot P_i)(f\ot1).
\]
Take sums and split projections.
Tensoring on the left makes this a $\CD$-module category.
It is finite since the finitely many $sX_i$ for simple $s$ suffice before splitting and all endomorphism algebras are finite-dimensional.
Write $U_i$ for the faithful forgetful module functor to $\CD$ and $x_i$ for the object $X_i$.

Appending the next site and taking the outgoing bond image defines a module functor
\[
 E_i:\CN_i\longrightarrow\CN_{i+1},\qquad
 E_i N\ \xrightarrow{\ j_i(N)\ }\ U_i(N)x_{i+1}.
\]
For $N=ZX_i$ this inclusion is the range of $1_Z\ot P_i$.
It is a morphism at the new cut by \eqref{eq:chain}.
The map on arrows is restriction of $f\ot1$.
Thus $j_i$ is natural, also on adjoints, and $j_i(ZN)=1_Z\ot j_i(N)$ up to the module constraints.
Iteration from $x_i$ gives exactly the interval images and their inclusions.

Both faithful marginals matter.
The first makes $E_i$ faithful, since the partial trace over $X_{i+1}$ of each appended projection has full support on $U_iN$, also on retracts.
The second makes it dominant.
The map
\[
 X_i^* E_i x_i
   \xrightarrow{\,1\ot j_i(x_i)\,} X_i^* X_i x_{i+1}
   \xrightarrow{\,\mathrm{ev}\ot1\,} x_{i+1}
\]
has product with its adjoint equal to the other faithful marginal.
Thus $x_{i+1}$ is a summand of the image of $E_i$, and its left translates generate.

\step{Reversibility on long intervals}
Let $M_i$ be the nonnegative integer matrix of $E_i$ on simple objects, with source rows.
It has no zero row or column.
For any $i<j$ the sum of the entries of $M_i\cdots M_{j-1}$ is at most
\[
                     \sum_{s\in\Irr(\CD)} d(s)\,d(K_{(i-1,j]}).
\]
Indeed every source simple occurs in $\bigoplus_s sx_i$, whose image forgets to $\bigoplus_s sK_{(i-1,j]}$.
Each target simple contributes at least one unit of dimension.
Count the same sum as paths, including edge multiplicities.
At each step every vertex has already been reached.
The path count increases by at least the sum of the entries of $M_i$ minus its number of rows.
Reading backwards gives the same bound with columns.
Hence \eqref{eq:bound} allows only finitely many nonpermutation steps on the whole line.
A permutation step is a unitary module equivalence, by checking full faithfulness on simples and then taking sums.
In a periodic system every step is therefore an equivalence.

\step{Recovering the multiplication}
On a stretch of equivalences transport the cut categories to a common $\CN$, using unitary quasi-inverses along the line.
In these coordinates $E_b$ is the identity up to the chosen identifications.
For an ordinary cut $b$ in this stretch write $m_b=x_{b+1}$ in $\CN$.
We have module-natural isometries $j_b(N):N\to U_b(N)m_b$.
For any labels in the stretch, now allowing repetitions and arbitrary order, put
\begin{equation}\label{eq:relabel}
 H_{ab}=U_b(m_a),\qquad
 \Delta_{abc}=U_c(j_b(m_a)):H_{ac}\longrightarrow H_{ab}H_{bc}.
\end{equation}
For $a<b<c$ these are the actual intervals $(a,c]$ and their splitting at $b$.
The other orders are auxiliary maps constructed from the same data.
Their sizes are uniformly bounded.
Indeed $m_a$ has length at most $D$, and any simple at $b$ occurs in some $s x_b$, of dimension at most $d(s)D$ after forgetting.

Naturality of $j_c$ at $j_b(m_a)$ and at its adjoint, followed by $U_d$, gives
\begin{align}
 (\Delta_{abc}\ot1)\Delta_{acd}&=(1\ot\Delta_{bcd})\Delta_{abd},\label{eq:multia}\\
 (\Delta_{abc}^\dagger\ot1)(1\ot\Delta_{bcd})&=\Delta_{acd}\Delta_{abd}^\dagger .\label{eq:multif}
\end{align}
Here one uses $j_c(ZN)=1_Z\ot j_c(N)$.
In particular these are identities of maps, with their phases.

The two legs of $\Delta_{abc}$ have full support even for the auxiliary orders.
A projection on the first leg annihilating the image would already annihilate $j_b(m_a)$ by faithfulness of $U_c$.
This contradicts the first marginal argument above for a nonzero projection.
If a projection $p$ on the second leg kills the image, then $(1\ot p)U_c(j_b(N))=0$ for every $N$, by module naturality and generation by $m_a$.
Take $N=x_b$ and apply the evaluation used in the dominance argument.
The resulting split epimorphism after $U_c$ is killed by $p$, so $p=0$.

Set $A_b=H_{bb}$ and $m=\Delta_{bbb}^\dagger$.
Equations \eqref{eq:multia}--\eqref{eq:multif} give associativity and Frobenius, and $mm^\dagger=1$.
Even the unit follows.
Trace the first leg in $m^\dagger m=(1\ot m)(m^\dagger\ot1)$ to get an invertible $t=m(u\ot1)$, where $u:\one\to A_b$ closes the input of $m^\dagger$ against its first output.
Since $tm=m(t\ot1)$, $t^{-1}u$ is a left unit.
The other trace gives a right unit, necessarily equal.
Thus \eqref{eq:regular} has been derived.

The maps $\Delta_{aab}^\dagger,\Delta_{abb}^\dagger$ make $H_{ab}$ a normalized $A_a$--$A_b$ bimodule.
Associativity and commutation are \eqref{eq:multia}, and a unit acts identically by surjectivity of the action.
Equation \eqref{eq:multif} and its adjoint give the dagger module identities.
In particular
\[
 (\Delta_{abb}^\dagger\ot1)(1\ot\Delta_{bbd})
      =\Delta_{abd}\Delta_{abd}^\dagger
\]
is precisely the balance \eqref{eq:bond} at $A_b$.
Hence $H_{ab}\ot_{A_b}H_{bd}\simeq H_{ad}$.
Within this stretch $H_{ba}$ supplies a Morita inverse.

\step{Changing cuts at bounded cost}
Choose one reference cut $*$ in a stretch.
Split every original cell $H_{ab}$ at $*$ using $\Delta_{a*b}$, then regroup the touching factors $H_{*b}H_{b*}$ across each old cut by $\Delta_{*b*}^\dagger$ on the constrained subspace.
For $n$ cells the new open word is
\[
                 H_{a*}\ A_*^{\ot(n-1)}\ H_{*c}.
\]
For $n>1$ its bonds are the two end actions and the regular bond of $A_*$.
For $n=1$ the two factors carry a single balance.
Indeed splitting the original constrained interval into its cells and inserting the new cuts gives the iterated $\Delta$ for the interleaved list.
By \eqref{eq:multia} this is also obtained by splitting first at the new cuts and then inserting each old cut.
The balance identity identifies the full images at every split.
Thus the regroupings are isometric on the constrained spaces, and undoing a grouping at a comparison cut recovers the original inclusion.
This uses two layers of disjoint bounded operations.
Keep a finite neighborhood of each exceptional step together.

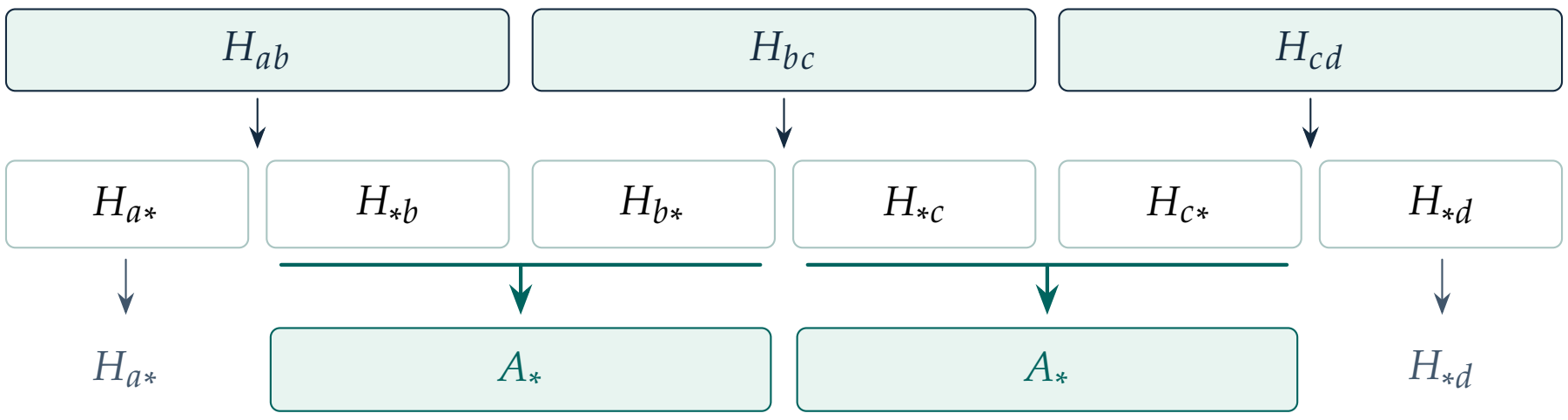
\begin{center}
\begin{tikzpicture}[x=1cm,y=1cm,>=Stealth,line cap=round,every node/.style={font=\small}]
\foreach \x/\f/\g in {0/a/b,4/b/c,8/c/d}{
 \draw[rounded corners=2pt,ink,fill=fog] (\x+.09,2.38) rectangle (\x+3.91,3.00);
 \node[ink] at (\x+2,2.69) {$H_{\f\g}$};
 \draw[->,ink] (\x+2,2.32) -- (\x+2,1.94);
 \draw[rounded corners=2pt,line] (\x+.09,1.19) rectangle (\x+1.93,1.85);
 \draw[rounded corners=2pt,line] (\x+2.07,1.19) rectangle (\x+3.91,1.85);
 \node at (\x+1,1.52) {$H_{\f *}$};
 \node at (\x+3,1.52) {$H_{*\g}$};
}
\foreach \x/\p in {4/b,8/c}{
 \draw[sea,thick] (\x-1.82,1.06)--(\x+1.82,1.06);
 \draw[->,sea,thick] (\x,1.06)--(\x,.68);
 \draw[rounded corners=2pt,sea,fill=fog] (\x-1.9,-.05) rectangle (\x+1.9,.58);
 \node[sea] at (\x,.27) {$A_*$};
}
\foreach \x/\l in {1/{a*},11/{*d}}{
 \draw[->,muted] (\x,1.1)--(\x,.68);
 \node[muted] at (\x,.27) {$H_{\l}$};
}
\end{tikzpicture}

\parbox{.94\linewidth}{\small\color{muted}Three cells with different cuts.
Each upper arrow inserts the same auxiliary cut $*$.
Each green arrow contracts across an old cut on the constrained subspace.
The outer factors retain the original ends.}
\end{center}

More explicitly, between successive stretches $s,t$ keep the composite module functor $F_{st}$ through the exceptional steps.
Absorb finite intervening stretches if necessary.
Use $F_{ss}=\id$ and compose for longer passages.
For a left cut $a$ in $s$ and a right cut $b$ in $t$ put $H_{ab}=U_b(F_{st}m_a)$.
To split at $b$ with the last cut $c$ in $v$ use $U_c F_{tv}$ on $j_b(F_{st}m_a)$.
These are again the interval inclusions by iteration.
Module naturality gives \eqref{eq:multia}--\eqref{eq:multif} in stretch order, with any repetitions inside a stretch.
In particular split the intervening $H_{ab}$ into $H_{a,*_s}H_{*_s,*_t}H_{*_t,b}$ by these isometries.
Keep the middle factor as the point, a bimodule with the same two end actions.
Invertibility across a point was never used.
This also treats any fixed finite cluster of exceptional steps.

\step{Periodic blocking without auxiliary cuts}
First take a period as one cell and rebuild the cut category for this blocked chain.
The single step $E$ is a module autoequivalence.
Its powers lie in a finite semisimple category of module endofunctors \cite[\S\S2.5--2.6]{DSPS}.
Since $\dim\End(E^k)=\dim\End(\id)$, their simple multiplicities are bounded.
Thus $E^q\simeq\id$ for some $q>0$, unitarily by polar decomposition.
Put $Y=E^{q-1}x$ and $A=U(Y)$.
Iterating $j$ gives a module-natural isometry
\[
                i_N:N\simeq E^qN\hookrightarrow U(N)Y.
\]
The image of $U(i_Y):A\to AA$ is the constrained subspace of two consecutive $q$-cell blocks.
Naturality at $i_Y$ and its adjoint gives \eqref{eq:multia}--\eqref{eq:multif} with all labels equal.
The two marginals are faithful by support reduction.
The unit argument now applies directly to this blocked bond.
All longer aligned spaces and inclusions follow by intersecting the same nearest-neighbor tests.

Conversely a regular stretch has constant interval dimension since its iterated multiplication is a coisometry onto one copy of the algebra and its Gram is the product of the bonds.
Bounded end factors, finitely many fixed point registers and bounded incomplete blocks preserve a uniform bound.
Restoring the original end buffers proves necessity for the raw system.
\end{proof}

\subsubsection{Changes of cuts and boundary data}

\step{Finite tests and changes of scale}
For a periodic input one can decide \eqref{eq:bound} using finite matrices.
Compute one-sided supports recursively, for instance
\[
 L_{i+1}(k+1)=\operatorname{supp}\tr_{X_i}\big((L_i(k)\ot1)P_i\big),
 \qquad L_i(0)=1 .
\]
Replacing a positive marginal by its support here is legitimate by upper and lower positive bounds on its range.
Stop when all residues stabilize for a step, trim, and test whether the multiplicity matrix of one period is a permutation.
Sufficiency follows since all products then have bounded entries.
The periodic proof provides a search for a blocking by testing the powers for a module isomorphism to the identity.
To disallow trimming entirely, require in addition a blocking with both bond marginals faithful.
This is necessary for a regular Gram by unitality and sufficient since such a chain is already supported, by the recurrence.
For example a bond fixing only the right half of its first cell and the left half of its second cell to prescribed pure states leaves free outer halves at every block size.
Discarding those halves would change the open experiment.

The blocking is uniform even over periodic inputs of bounded local size and fixed period in a fixed $\CD$.
Here is a coarse bound.
Let $D$ bound the dimension of a cell after grouping a period, before trimming.
Each one-sided support stabilizes within $\lfloor D\rfloor$ steps by the recurrence.
In the supported cut category let $T=[x,x]$ be the internal endomorphism algebra as in \S\ref{sec:bounds}.
Faithfulness of $U$ embeds its representing object in $X X^*$, so $d(T)\le D^2$.
The endofunctor category is presented by $T$-bimodules.
Its number of simples is at most
\[
 R=\left\lfloor D^4\sum_{s\in\Irr(\CD)}d(s)\right\rfloor ,
\]
since they all occur in the sum of the free $TsT$.
Every power of $E$ has endomorphism dimension that of the tensor unit of this multifusion category, at most $R$ since the unit has commutative endomorphisms.
The sum of its simple multiplicities is therefore at most $R$.
There are at most $\binom{2R}{R}$ such vectors, bounding the required $q$.
No bound on the period of the input follows from locality alone.

\step{Invariants of a cut}
On a stretch of equivalences the invariant is the module category $\CN_i$.
To see this directly, group an interval ending at $i$ into a new cell.
It defines an object of $\CN_i$ by iteration, and its translates generate since all steps in the interval are equivalences.
The test against the next block gives exactly the same arrows as the test against $P_i$.
Indeed the intertwining difference for the latter, tensored by identities, vanishes on the next block by the former test and commutation with internal bonds.
Tracing the remaining sites gives that difference times an invertible first-site marginal.
Thus reblocking gives a full generating subcategory before completion.
For a regular bond on $A$ the arrows are precisely right module maps between free modules, by capping the last leg and using the cup law for the converse.
Splitting gives all right modules.
Hence changes of ordinary cuts and blocking preserve the Morita class, even when the blocked algebras differ.

\step{The role of the end buffer}
For a positive test on $I$, call it lost at depth $k$ if its compression to $K_{I^{+k}}$ vanishes.
Uniform support is equivalent to a uniform bound on the first loss of every eventually lost test.
Indeed a positive test vanishes exactly when it annihilates the current support, and projections detect every strict drop.
Uniformity survives reversible local identifications of open tests with bounded propagation.
Explicitly, if each direction transports tests with at most $c$ cells of overhead and a blocking factor at most $l$, vanishing by depth $k$ in one presentation implies vanishing by $lk+c$ in the other, by applying the inverse identification on the enlarged sample.
This uses compatibility on open samples in both directions, including the end cells.
Similarly \eqref{eq:bound} survives such local isometric encodings, since fixed-size ends cost a bounded dimension factor.
An ancilla fixed in a product state contributes a factor of one to this dimension.

Consequently \eqref{eq:bound} and uniform support are jointly necessary and sufficient for the reduction with a fixed buffer that exposes the entire extendible interior, regular stretches and finitely many points.
If only the limiting supports are retained, the same proof gives the criterion $\sup_I d(K_I^\circ)<\infty$ there, with no bound on how far out those supports were determined.
This weaker equivalence can discard locally detectable information.

The two binary chains in \S\ref{sec:finitewidth} separate the obstructions.
In the first, any fixed buffer still sees all $n+1$ positions of the step, so bounded reversible changes of the cut cannot give a finite collection of regular stretches.
Tensoring with an unchanged string net preserves this obstruction.
In the second, the unique global configuration is constant even though no fixed buffer detects every pin.
A single point selecting a summand of a reducible wall can also affect arbitrarily distant supports.
One may specify the point and normalize the two tails independently in that case.

\subsubsection{Returning to the microscopic and Morita descriptions}\label{sec:foldback}
\step{Lifting the calculation}
We return to $\CD=\CS^{\mathrm{rev}}\boxtimes\CS$.
The bounded recodings are maps in the folded interval algebra.
Each boundary generator contains every simple.
Thus bounded factors can be placed on successive subcells after enlarging the block and adding bounded multiplicity spaces with a fixed ancillary state.
An isometry identifying two summands of the same type extends to a unitary on the padded word by matching complements simple by simple.
The boundary representation of \cite[Definition 4.6 and Lemma 4.7]{JNPW} realizes such a unitary on its corner, extended by the identity off the corner.
Color overlapping bounded footprints with finitely many colors within each disjoint logical layer.
The action on the common constrained exterior is unchanged by the coloring.

Now consider realizing a whole family of commuting folded constraints.
Place $X_i$ in $T_i$ by a site projection and extend the bond checks by zero off the two site summands.
Include the site tests.
The resulting checks commute by the decomposition into site corners.
Let $G_i$ be a local spin representative of a folded check, using the dimension-normalized boundary representation on both sides.
Choose a pair of exterior rectangles for each $i$ with joint exterior projection $p_i$.
Include all exterior checks meeting $G_i$ and, for every pair with overlapping representatives, a common smaller pair of test rectangles for both in each choice.
Bounded footprints allow a uniform enlargement.
The boundary calculation gives $[p_i,G_i]=0$ and a projection $Q_i=p_i G_i$.
Every exterior check either acts identically on $p_i$ or misses $G_i$, so commutes with $Q_i$.
Consequently
\[
                  Q_i Q_j=p_i p_j G_i G_j p_i p_j .
\]
Disjoint representatives commute.
For overlapping representatives the common smaller rectangles already give commutation on their common exterior range, which contains $\im(p_i p_j)$.
Thus the lifted checks commute on the entire spin space.
On larger buffered samples the added exterior tests are redundant and the folded checks are recovered faithfully.
The construction preserves the common ranges of the checks and their exterior comparisons.
The interaction footprints can grow by a bounded amount.

\begin{cor}[The fixed-background hom bicategory]\label{cor:fold}
Take periodic strips satisfying \eqref{eq:bound}, with their supported interiors, arbitrary finite commuting replacements between regular leads, and all folded local intertwiners, allowing sums and summands.
Use the changes of presentation of \S\ref{sec:coherence}.
Up to equivalence the resulting walls, junctions and maps with composition along the row give
\[
                         \M(\fZ(\CS))(\one,\one).
\]
Here the ambient material on both sides is the unmodified vacuum.
\end{cor}
\begin{proof}
In the folded description we have obtained special dagger Frobenius algebras in $\CD$.
Every such algebra occurs by the lifting construction.
For an arbitrary finite replacement keep one clean regular site $A_1,A_2$ on each side of its footprint.
Its joint internal projection $e$ on $A_1 F A_2$, with $F$ the finite middle, commutes with both outside Grams.
Capping the extra outside $A_1$ by $\eta_{A_1}^\dagger$ gives
\[
             (m_{A_1}\ot1)(1\ot e)= e(m_{A_1}\ot1)
\]
by Lemma~\ref{lem:reg}, and similarly on the right.
Thus the range is a summand of the free bimodule with the restricted actions.
Adding more clean sites gives the same bimodule by deletion.
The identical capping calculation on rectangular matrices, with its converse by the cup laws, identifies the local maps.
Every normalized bimodule gives such a replacement by its action Grams.
Composition is \eqref{eq:bond}.
This argument applies to arbitrary finite cores without asking for uniform support through the core.

Finally the bicategory of separable algebras, bimodules and maps in $\CD$ presents finite semisimple left $\CD$-module categories by taking right modules.
A bimodule acts by relative tensor product.
A module functor is recovered from its value on the free rank-one module by extending to free modules and then splitting projections, as are transformations.
Essential surjectivity is the module generator theorem \cite{Ost,DSPS}, with normalization as in \S\ref{sec:normal}.
Left $\CD$-modules are $\CS$-bimodule categories.
Morita duality through the regular $\CS$-bimodule takes these to $\fZ(\CS)$-modules by $\CN\mapsto\operatorname{Fun}_{\CD}(\CS,\CN)$, converting right to left with the braiding \cite{Greenough}.
Present by algebras again.
This gives the stated hom bicategory and its compositors.
\end{proof}

\noindent The comparison uses Morita duality.
The register categories need not be tensor equivalent.
Simultaneous transverse sewing of arbitrary microscopic strips and changes throughout a two-dimensional region require further input.

\subsection{Exact local indistinguishability and a gap}\label{sec:gapped}

For a finite-range frustration-free chain, block beyond the interaction diameter.
Take the common kernel $X$ of the internal positive terms of a block and the orthogonal projection $P$ onto the two-block common kernel inside $XX$.
The same construction works with varying sites.
The interval spaces are exactly the intersections of these pair ranges because each original term lies in at most two consecutive blocks.
Thus it suffices that the \emph{kernel projections} commute on overlaps.
The terms used to present the kernels can fail to commute.
For strips the reduction also needs the exterior compression to preserve the constraints, for example when they commute with the two unchanged half-plane systems.

For a periodic chain this gives an exact characterization for blocking alone, with no trimming or recutting.
Some aligned blocking gives a regular presentation of all open inclusions if and only if \eqref{eq:bound} holds on aligned intervals and some period blocking has commuting two-block kernel projections with faithful marginals.
Necessity follows by reading the one-, two- and three-block data of a regular presentation.
Sufficiency follows from Theorem~\ref{thm:strip} on the blocked kernels.
Passing to a further multiple is allowed.
The test concerns exact ground spaces.
There is a stronger conclusion for ordinary spins.

\begin{thm}[Exact local indistinguishability forces commuting supports]\label{thm:scalar}
Consider an ordinary bi-infinite spin chain with bounded site dimensions, finite-range positive interactions and nonzero common kernels on finite intervals.
Write $Q_I$ for their projections.
Suppose for some fixed $r$ every operator on $I$ compresses to a scalar on $\im Q_{I^{+r}}$, for every $I$.
No commutation or periodicity is assumed.
Put
\[
       S_I=\operatorname{supp}\tr_{\mathrm{buffers}} Q_{I^{+r}} .
\]
For consecutive intervals $A,B,C$ with $|B|\ge r$,
\begin{equation}\label{eq:markov}
 (S_{AB}\ot1_C)(1_A\ot S_{BC})=S_{ABC}=(1_A\ot S_{BC})(S_{AB}\ot1_C).
\end{equation}
Hence the supported interval system has the regular reduction of Theorem~\ref{thm:strip}.
The reduction can be taken without point replacements.
All the projections used are computed on finite windows.
\end{thm}
\begin{proof}
There is an infinite state annihilating every term, by compactness along growing intervals.
The scalar rule fixes its value on every local operator.
This state $\omega$ is pure, since every component in a convex decomposition also annihilates the positive terms.
Its density on $I$ is $\tr_{\mathrm{buffers}}Q_{I^{+r}}/\operatorname{Tr}Q_{I^{+r}}$.
Thus $S_I$ is the full extendible support.
The rank bound follows from the compression argument in Theorem~\ref{thm:strip}, which uses no commutation.

The restrictions to the rays $L,R$ outside $B$ are independent.
For a local observable on $L$ insert the projection of its buffered interval on both sides.
It fixes the state vector and misses any observable on $R$.
Scalar compression gives factorization, which extends by norm density.

Here is why independence splits the \emph{finite} middle.
In the cyclic representation of the pure state write the Hilbert space as $\HH_{B^c}\ot\mathcal H_B$.
The two rays together act irreducibly on $\HH_{B^c}$ since the spin algebra of $B$ is a full matrix algebra.
The cyclic space of the two rays is $\HH_{B^c}\ot K_B^\circ$ for $K_B^\circ=\im S_B$.
Indeed its projection is in $1\ot\End(\mathcal H_B)$ and is the smallest such projection fixing the vector.
Thus the commutant on this cyclic space is a full finite matrix algebra.

By independence the same cyclic representation is the tensor product of those of the two ray states.
Each ray commutant embeds in the joint commutant, and its center also belongs to the joint bicommutant.
Hence each is a finite matrix factor.
Split off its multiplicity space $K_L$ or $K_R$, leaving an irreducible representation on each side.
The two descriptions of the joint representation are now amplifications of equivalent irreducibles.
By Schur's lemma their identifying unitary factors as an intertwiner on the irreducibles and a unitary $K_B^\circ\simeq K_L\ot K_R$.
It sends the cyclic vector to the product of the ray vectors.
In these coordinates the reduction on $ABC$ is therefore a product on $AK_L$ and $K_R C$, with both middle marginals faithful.
Its support is the product of the two supports.
The supports for $AB$ and $BC$ act on disjoint factors inside $K_B^\circ$ and vanish off it.
This proves \eqref{eq:markov}.

Block to length at least $\max(1,r)$.
Equation \eqref{eq:markov} iterates, giving the whole supported system from its single cells and pairs.
In fact for two cells $X,Y$ split each one by the argument above.
Their density factors as
\[
             \rho_{X_l}\ot\rho_{X_r Y_l}\ot\rho_{Y_r}.
\]
The ranks of the outer factors are the matrix sizes of the commutants for the far left and far right rays respectively.
Apply the same cyclic-space argument with the pair as middle.
Its rank equals the product of these sizes by independence of the far rays.
Thus the inner density is pure.
The bonds fix independent pure links and local unitaries on the touching halves can send every link to a product.
To restore a raw interval, keep the two $r$-cell ends and intersect all original terms touching them with the supported middle.
The inclusion in each direction follows from the definition of $S_I$ and $S_I\le Q_I$.
\end{proof}

For example take a qubit pair projector with image spanned by $|00\rangle,|1+\rangle$, where $|+\rangle=(|0\rangle+|1\rangle)/\sqrt2$.
Its translates fail to commute.
In a triple satisfying both constraints a first bit of one would force the last bit to be simultaneously zero and plus, so only $|000\rangle$ survives.
A single buffer suffices to recover all supports.

The splitting argument also gives \eqref{eq:markov} directly for the reduced supports of any pure spin state with exact independence across a fixed separation.
This constructs a commuting parent for the state.
A specified Hamiltonian can carry additional open-end information.
Compare the tensor description of zero correlation length in \cite{CPSV}.
The argument here starts with local kernels and uses the full matrix algebra of an ordinary spin interval.
That step requires a separate argument for a general folded category.

\begin{prp}[A gapped path obstructing exact locality]\label{prop:gapped}
Even on a trivial background there are translation-invariant frustration-free projector Hamiltonians connected to a product Hamiltonian by a uniformly gapped path, with bounded open ranks, which admit no bounded-depth local conversion with product ancillas to commuting projector systems preserving the unique periodic ground spaces.
\end{prp}
\begin{proof}
On a ring of $n\ge4$ spins $s_i=\pm1$ take
\[
 \psi_J(s)\ \propto\ \exp\!\left(\tfrac J2\sum_i s_i s_{i+1}\right),\qquad
 p_i(u\mid s)=\frac{\exp(Ju(s_{i-1}+s_{i+1}))}{2\cosh(J(s_{i-1}+s_{i+1}))}.
\]
Conditioned on the neighbors let $P_i$ project spin $i$ onto the vector with entries $\sqrt{p_i(u\mid s)}$.
Then $H_J=\sum_i(1-P_i)$ annihilates $\psi_J$.
The single-flip amplitude ratios determine this vector up to scalar, and on an open interval determine one vector for each choice of the two end spins.
Thus every open rank for length at least two is four.

Conjugating by multiplication by $\psi_J$ gives $\psi_J^{-1}H_J\psi_J=n(1-K)$, where $K$ refreshes a uniformly random spin from $p_i$.
For two words differing at one site couple the choice of site and maximize the agreement of the refresh.
At the discrepancy the difference disappears.
At either neighbor it produces a new difference with probability $\tfrac12\tanh(2J)$ for $J\ge0$.
Elsewhere it cannot spread.
Hence the Lipschitz seminorm for Hamming distance contracts by at least the fraction $(1-\tanh(2J))/n$, by considering adjacent words.
Apply this to each nonconstant eigenfunction.
The gap is at least $1-\tanh(2J)$, uniformly positive on every $[0,J_0]$ with finite $J_0$.
At zero the state is a product.

For $J>0$ the connected diagonal spin correlation at separation $r$ is
\[
                     \frac{t^r+t^{n-r}}{1+t^n},\qquad t=\tanh J .
\]
Indeed in the expansion of $\prod_i(1+t s_i s_{i+1})$ the denominator keeps the empty and full cycles, and the numerator the two paths joining the spins.
Single-spin means vanish.
In a unique commuting-projector vacuum, two observables farther apart than the interaction diameter have zero connected correlation.
Insert the product of the local projections between them.
Each factor can be moved past at least one observable to the vacuum, and the product is the rank-one vacuum projection.
A bounded-depth circuit of bounded-range gates only increases the cutoff by twice its light-cone radius.
The displayed correlation is positive at arbitrarily large separations.
\end{proof}

The obstruction concerns exact finite radius.
The next question is whether a deformation can still carry operations with small tails, including comparisons between different Hamiltonians.

\section{Localization, boundaries and transport}
\subsection{Localization at a cone}\label{app:proofs}

For clarity, the factorization hypothesis applies in particular to a finite parameter evolution generated by uniformly rapidly decaying interactions on the plane, such as the spectral flow of \cite[\S6]{NSY}.
Here is the cone estimate, following the decomposition in \cite{NO}.
Write the generator as terms anchored at $x$ in balls of radius $j$ with summed norm at fixed $x,j$ bounded by $C_k(1+j)^{-k}$ for every $k$.
Work first in finite boxes, with propagator $V_s$.
Drop terms crossing the boundary of a cone $\Lambda$ to get $W_s$, a product evolution on the two sides.
If $B_s$ is the omitted interaction, $V_1 W_1^\dagger$ is generated on the same time interval by
\[
                       \operatorname{Ad}(W_1 W_s^\dagger)(B_s),
\]
as follows by differentiating $W_s^\dagger V_s$ and conjugating by $W_1$.

Expand each evolved term in successive ball restrictions about its anchor.
Lieb--Robinson locality leaves rapid decay in the enlarged radius $j$ and the anchor is within $O(j+1)$ of a boundary ray.
Retain the terms wholly in the angular $\delta$-neighborhood of the two rays.
Their evolution is the boundary automorphism.
Every remaining term has radius at least $c_\delta$ times its anchor's distance from the apex, up to an additive constant.
Hence the remainder is norm summable, with rapid tails about the apex, since only $O_\delta((1+j)^2)$ anchors can contribute at radius $j$.
In the interaction picture of the boundary evolution this remainder generates a unitary with the same rapid approximability about the apex, by locality and the integrated generator bound.
Moving the unitary to the left conjugates it once more by the boundary evolution, preserving this estimate.
Passing to the thermodynamic limit gives the product, boundary and inner factors of \cite[Definition 1.2]{Ogata}.
A ball of radius proportional to $t$ about the apex lies inside the suitably widened cone translated back by $t$, giving the required uniform inner approximation.
Reverse the evolution for the inverse.
This argument concerns the bulk automorphism.
Its existence and transport of the specified states must still be established for the path in question.

\step{Comparison with the microscopic input}
For the square-lattice Levin--Wen vacuum under the bounded-spread Haag duality hypothesis of \cite[Assumption 1 and Theorem 1.1]{BK}, the finite cone sectors are braided equivalent to $\fZ(\CS)$.
Use the same exchange convention, choosing the side of the forbidden direction accordingly.
The cone construction there uses locally normal extensions and exchange by a charge transporter.
In the bounded-spread case the extensions agree with those in \cite{Ogata} by normality on each allowed cone algebra and agreement on spins.
Moving the exchanged charge into a separated cone gives the same transporter formula, since separated extensions commute.
For Haag duality results see \cite{OPR}.
Thus wherever these hypotheses and the vacuum reconstruction apply, $\mathfrak D(\omega)$ agrees with the reconstructed completion.
Trivial finite sectors can also be treated directly if their preservation is known.
Theorem~\ref{thm:pointed} makes no assertion that the completion distinguishes all bulk phases.

\subsection{The boundary obstruction}\label{app:lift}
\begin{proof}[Proof of Theorem~\ref{thm:nolift}]
The endpoint has a unique ground vector $\Omega$.
In layer one the face and perimeter checks have rank $L^2+4L-1$ over $\mathbb F_2$, since cancellation of all interior edges forces the selected faces to be all or none.
There are $(L-1)^2$ independent interior stars.
In layer two the ranks are $L^2$ and $(L+1)^2-1$, the only star relation coming from the whole connected graph.
Each total is the number $2L(L+1)$ of qubits in that layer.
All checks commute and their positive signs are consistent.

Pass to the moving frame $\widetilde H_L(s)=U_s^\dagger H_L(s) U_s$.
Its derivative is confined to the perimeter strip, and the remaining interior is stationary and commuting.
For a sample with $\gamma_L>0$ let $V_s$ be spectral flow for this path.
Its generator is supported \emph{exactly} in a slightly wider strip.
Indeed every interior term disjoint from the variable terms commutes with those terms, their derivatives and all stationary checks, and drops out of the time evolutions in the generator.
Consequently
\[
                      \theta=\operatorname{Ad}(S V_1)
\]
preserves the vector state of $\Omega$ and acts by layer exchange alone in the interior.
This conclusion needs only the proposed lift, without any supplied maps of charge sectors.

Let $Z(\gamma)$ be a first-layer horizontal $Z$ string joining opposite sides halfway up the square.
It stabilizes $\Omega$ by multiplying the faces below it and the necessary perimeter checks.
Let $W$ be the product of second-layer stars on all vertices to the left of a vertical bisector.
It also stabilizes $\Omega$ and is supported just on the edges crossing the bisector.
Split $Z(\gamma)=T M$ into its two short tips $T$ in the enlarged strip and the middle $M$.
Then $\theta(M)$ anticommutes with $W$ at one crossing.
But $W$ commutes asymptotically with $\theta(T)$ for a uniform gap by spectral-flow locality \cite{BMNS,NSY}.
Hence
\begin{equation}\label{eq:nolift}
 2=\big|\langle\Omega,\{W,\theta(Z(\gamma))\}\Omega\rangle\big|
       \le \|[W,\theta(T)]\|=o(1),
\end{equation}
a contradiction.

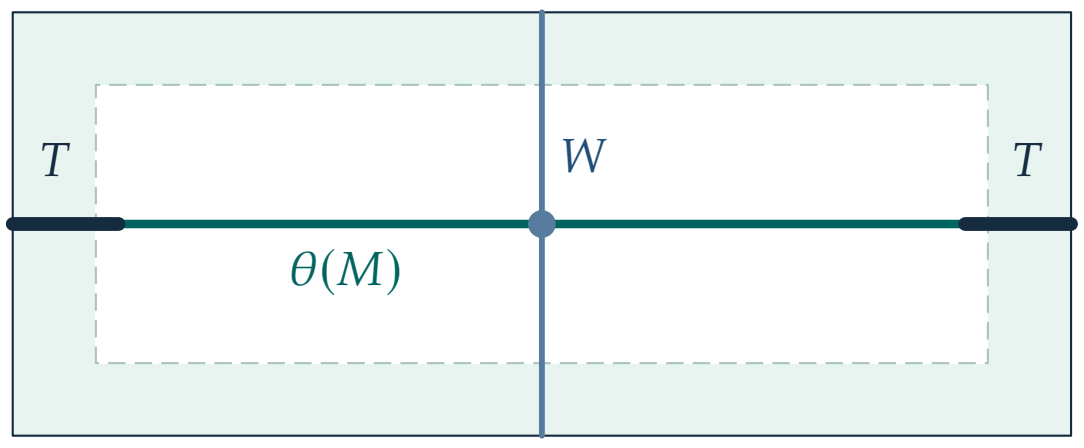
\begin{center}
\begin{tikzpicture}[x=1cm,y=1cm,>=Stealth]
\fill[fog] (0,0) rectangle (7,2.8);
\fill[white] (.55,.48) rectangle (6.45,2.32);
\draw[ink] (0,0) rectangle (7,2.8);
\draw[line,densely dashed] (.55,.48) rectangle (6.45,2.32);
\draw[hmLineMidBlue,line width=1.1pt] (3.5,0)--(3.5,2.8);
\draw[sea,line width=1.6pt] (.7,1.4)--(6.3,1.4);
\draw[ink,line width=2.6pt] (0,1.4)--(.7,1.4) (6.3,1.4)--(7,1.4);
\fill[hmLineMidBlue] (3.5,1.4) circle (2.6pt);
\node[above right,hmLineGreen] at (3.5,1.62) {$W$};
\node[below,sea] at (2.2,1.36) {$\theta(M)$};
\node[ink] at (.29,1.83) {$T$};
\node[ink] at (6.72,1.83) {$T$};
\node[anchor=west,text width=6.4cm,font=\small,text=muted] at (7.45,1.4)
{The shaded strip contains the moving-frame generator.
The middle of the string changes layers exactly.
Its one crossing with the cut gives a minus sign.
Compensating for that sign requires a tip to influence the distant cut.};
\end{tikzpicture}
\end{center}

For the rate, take $0<\epsilon<1/3$ and suppose $g=\min(1,\gamma_L)\ge aL^{-1/3+\epsilon}$ along a subsequence for some $a>0$.
Use an exact spectral-flow filter with cutoff $g/2$, hence time kernel $W_1(gt/2)$ of $L^1$ norm $O(g^{-1})$ and rapidly decreasing tails.
The generator is a sum over $O(L)$ derivative terms.
In each time integral truncate the physical dynamics to distance
\[
                  r=\left\lceil g^{-1}L^{\epsilon/2}\right\rceil
\]
along the strip from its term.
The error per term is bounded for every $k$ by
\[
             C_k g^{-1}\big(e^{-c r}+(1+g r)^{-k}\big).
\]
Indeed up to time $c' r$ use the finite-range Lieb--Robinson comparison with the restriction, taking $c'$ sufficiently small.
For later times integrate the filter tail.
These are the usual spectral-flow estimates \cite[\S6]{NSY} with the gap dependence displayed.
The total generator error decreases faster than any inverse power of $L$, and so does the propagator error by Duhamel's formula.

Group the strip into perimeter blocks of length comparable to $r$, also at corners.
The truncated generator has bounded range in blocks with interaction strength at most $Cr/g$ per block.
The finite-range Lieb--Robinson bound for parameter time one bounds the tip commutator by a polynomial prefactor times
\[
                        \exp(Cr/g-cL/r).
\]
Only the parts of the cut in the strip matter.
The ratio $r^2/(Lg)=O_a(L^{-2\epsilon})$ tends to zero.
This gives \eqref{eq:nolift} again, excluding every such subsequence.
Larger $\epsilon$ follow immediately.
\end{proof}

\subsection{Transport of open operations}\label{app:flow}
\begin{proof}[Proof of Theorem~\ref{thm:simul}]
Give each site a control space with orthogonal basis the possible local marks.
For each interaction term $\Phi_Z$ let $N(Z)$ be the bounded neighborhood on which its rule depends.
Use the Hamiltonian with terms
\[
 \widehat\Phi_Z(s)=
       \sum_{\eta\ \mathrm{on}\ N(Z)}
           |\eta\rangle\langle\eta|_{N(Z)}\ot\Phi_Z(s;\eta).
\]
Extend any missing local rules by zero.
This is an ordinary bounded finite-range interaction.
It is block diagonal on global control patterns.
A single control at a distant site selecting an entire wall would violate this property of the range.

Write $\tau_t^H(A)=e^{itH}Ae^{-itH}$.
Use the spectral-flow filter with the sign chosen so that $\partial_s\widehat U=-i\widehat D\,\widehat U$ transports the band forward.
The generator is
\[
    \widehat D(s)=\sum_Z\int_{\mathbb R}
       W_{\delta/2}(t)\,\tau_t^{\widehat H(s)}
             (\partial_s\widehat\Phi_Z(s))\,dt .
\]
Use a rapidly decreasing integrable filter with $\int W_{\delta/2}(t)e^{it\lambda}dt=-i/\lambda$ for $|\lambda|\ge\delta$, as in \cite[\S6]{NSY}.
In block $p$ this restricts to the generator $D_p$ for that pattern.
For any separated band a local Riesz contour makes $P$ differentiable.
In an instantaneous joint eigenbasis of $H,P$, differentiation of $[H,P]=0$ gives
$(E_i-E_j)\dot P_{ij}=-(p_j-p_i)\dot H_{ij}$.
The remaining entries vanish by $P^2=P$, so $\dot P=-i[D_p,P]$.
This argument also handles a disconnected spectral set.
For disjoint components the generator splits as a sum.
Thus $\widehat U(s)=\bigoplus_p U_p(s)$, and $P_p(s)=U_p(s)P_p(0)U_p(s)^\dagger$ for each tested $p$.
The spectral identity is used only in those blocks.
Other patterns may even be gapless.

\step{Locality of the off-diagonal maps}
For a fixed filling change lift $T$ on $D$ to
\[
              |b_D\rangle\langle a_D|\ot T
\]
with identities outside $D$.
In particular each control outside $D$ is left untouched.
The $(b,e),(a,e)$ block of its conjugate by $\widehat U$ is exactly
\begin{equation}\label{eq:twoflows}
          U_{b,e} T U_{a,e}^\dagger .
\end{equation}
Locality of this \emph{single conjugation} holds without a gap for the controlled Hamiltonian.
For detail, in the integral for a term at $Z$ restrict its dynamics to $Z^{+j}$.
A finite-range Lieb--Robinson comparison up to time $c'j$ and the filter tail afterwards give an error $O_k((1+j)^{-k})$ for every $k$.
Differences of successive restrictions therefore give a rapidly decreasing interaction for $\widehat D$, with polynomial volume factors absorbed by increasing $k$.
Each difference depends only on the local rules there.
The time-dependent Lieb--Robinson bound and restriction comparison now give \eqref{eq:rapid}.
These are the locality estimates of \cite[Theorems 6.3, 6.4 and 6.14, Corollary 6.15]{NSY}, with band transport and locality used separately.
Equivalently, truncate the generator interaction to terms within $D^{+r}$ and compare the two evolutions by Duhamel's formula, summing the decaying bound from each site of $D$.
Taking the required control block is contractive.
The approximation uses only the common neighborhood, so works simultaneously in all its placements.

For a family in \eqref{eq:leak}, start with its actual support, then add $\lceil\sqrt n\rceil$ sites of buffer.
The enlarged support is still within an $o(n)$ thickening and the approximation error tends to zero faster than any power for a polynomial-size support.
Before truncation both norms in \eqref{eq:leak}--\eqref{eq:null} are preserved exactly, since the differences or compressions are multiplied by the outside unitaries.
The reverse evolution gives surjectivity on \emph{all} endpoint operations.
For a fixed compact insertion and a fixed infinite pattern the same restriction estimate gives a norm limit from growing windows, also for the inverse by local approximation.

\step{Sewing and changing the exterior}
In a sequence of placements $p_0,\ldots,p_j$, including any changes of the exterior, multiplication gives the finite-volume identity
\begin{equation}\label{eq:telescope}
  (U_{p_j} T_j U_{p_{j-1}}^\dagger)\cdots
  (U_{p_1} T_1 U_{p_0}^\dagger)
           =U_{p_j}(T_j\cdots T_1)U_{p_0}^\dagger .
\end{equation}
On independent samples the generator splits as a sum, hence the propagator factors.
Restriction to a common neighborhood allows the same local arrow to be used inside a larger experiment with vanishing error.
These facts prove preservation and reflection of every finite pasted relation in the quotient.
They also prove the assertions about paths using the propagator equation and linearity of the generator in the derivative.

For example let $a$ denote the separate pieces and $b$ the joined sample.
If at the initial point $P_b=P_a Q$ for a commuting seam check $Q$, the inclusion $b\to a$ is represented by $Q$.
Its new representative is
\begin{equation}\label{eq:newseam}
                J_s=U_a Q U_b^\dagger,\qquad
                P_a(s)J_s=J_sP_b(s).
\end{equation}
On $P_b(s)$ it is an isometry.
The resulting seam projection on the pieces is the range of this restricted map.
The pieces use their product flow and the joined sample its own flow.
The two projections $P_a(s)$ and $P_b(s)$ in the bare spin coordinates need not be nested.

In particular the two orders of a rectangle, with their comparison, have the same outside factors in \eqref{eq:telescope}.
At a change of wall it is the whole opening containing the comparison junction that must be used as the intermediate pattern.
Inserting its unitary on one side only would leave an uncancelled factor.
Transport the two evaluations of that junction with its inverse, then the pseudonaturality maps and the pentagonator.
Their triangle, interchange and modification diagrams are all common-sample relations.
Thus this argument transports actual comparison cells at their own dimensions, including the intertwiners of the bi-bimodules.
It does not identify a change of wall with a scalar matrix element.
\end{proof}

\begin{proof}[Proof of Corollary~\ref{cor:pointflow}]
It suffices by Theorem~\ref{thm:simul} to work at zero.
Take an allowed representative $A_n$ with its sublinear halo.
Enclose it and the changed checks in a disk with a margin exceeding the check diameter, still inside the common collar.
Let $Q_X,Q_Y$ be the products of the internal projections there.
All checks remaining in a larger test form the same product $C$ on both sides.
It commutes through $A_n$ by separation and through the internal products by commutativity.
Thus
\[
  B_n=Q_Y A_n Q_X,\qquad
  P_Y B_n=B_n P_X=P_Y A_n P_X,\qquad P_i=Q_i C.
\]
In particular $B_n$ passes the exact extension test, including the first full exterior layer, and represents the same corner on every larger sample.
By \eqref{eq:leak} its action on incoming bands differs from that of $A_n$ by a vanishing error.
No lower bound on the nonzero singular values of the extension equations is needed.

The collar calculation identifies each such operation with a unique element of the same finite-dimensional Hom space, isometrically by the complete probes.
Conversely a fixed basis of local representatives realizes every bounded sequence of coefficients.
This proves the formula.
The unit ball is compact, so a scalar fiber takes a unique ultralimit in this space.
For a single quasi-local operator approximate it by local matrices and apply the same sandwich.
Its corner lies in the norm closure of the finite-dimensional space, which is already closed.
\end{proof}

\step{Existence if quasi-local parent Hamiltonians are allowed}
There is a useful consequence even when only a bulk path is given.
Start with a gapped laboratory at zero and a bulk spectral flow with a thermodynamic limit carrying the chosen vacuum.
Use its generator on the common padded lattice, acting trivially on ancillary factors.
On a cut geometry use the same filter on the reference interaction with the cut couplings omitted, independently on disconnected pieces.
Here only locality of this auxiliary evolution is needed, so the cut reference may be gapless.
Denote its propagators by $V_p(s)$.
Give each initial decorated Hamiltonian $K_p$ the new parent
\[
                  K_p^{\mathrm{dr}}(s)=V_p(s)K_p V_p(s)^\dagger .
\]
The spectra are unchanged.
Successive local approximations to each conjugated term decompose it into interactions with rapid tails and summable strength per site.
Far from any change the terms agree with the corresponding dressed exterior up to rapidly small errors by the restriction estimate.
The local-control proof applies to $V$ directly.
Thus this constructs a coherent quasi-local realization over the transported vacuum, without postulating gapped interpolations of the original physical walls.
The uncut infinite reference has the transported vacuum.
Its Hamiltonian density can differ from the specified final bulk interaction.
Requiring equality with a prescribed interaction or closing a prescribed boundary loop is a stronger task.

\subsubsection{Repeated sewing with a fixed buffer}
For contractions with supports $D_{i,n}$ replace the exact dressed maps in a word by contractive restriction approximants with additional buffers $r_{i,n}$.
Telescoping the difference of products gives the error bound
\begin{equation}\label{eq:worderror}
                 C_k\sum_i |D_{i,n}|(1+r_{i,n})^{-k}.
\end{equation}
For approximate initial relations or initial local approximants add the corresponding errors.
Polynomially many contractions of polynomial footprint admit vanishing total truncation error with any common additional buffer $n^\alpha$, $0<\alpha<1$, inside the available collars.
Truncate the individual transports in the common sample so that successive steps do not enlarge the buffer cumulatively.
A vanishing error with no rate in a single input relation by itself controls only fixed finite pastings.

\begin{prp}[A fixed buffer cannot control all repetitions]\label{prop:repeat}
On the rings of Proposition~\ref{prop:gapped} take $J>0$, $t=\tanh J$, $d=2r+1$ and circumference $3Md$.
Any state obtained from a product by a circuit of total light-cone radius $r$, even with product ancillas and discarding outputs, has trace distance (half the trace norm of the difference) from the target at least
\[
           1-\exp(-c_J M t^{2d}),\qquad
           c_J=\frac{(1-t^2)^2}{8(1+t^3)^2}.
\]
Thus a global error bounded strictly below one requires
$r\ge \log M/(4|\log t|)-O_J(1)$ for a fixed tolerance.
\end{prp}

\begin{proof}
Measure diagonal spins every $d$ sites.
The approximating law is a product because the backward cones are disjoint.
In the target, summing out intermediate spins replaces the Ising edge weight $1+txy$ by $1+qxy$, $q=t^d$, up to constants.
Condition on every third measured spin.
The $M$ remaining pairs are independent between successive anchors $u,v$, each with distribution
\[
        p_{uv}(x,y)=
        \frac{(1+qux)(1+qxy)(1+qyv)}{4(1+q^3uv)} .
\]
The root fidelity $\sum\sqrt{p p'}$ with any product law on a pair is bounded by the largest singular value of the entrywise square root of $p_{uv}$.
Its squared Frobenius norm is one and its determinant is
$q(1-q^2)/(2(1+q^3uv))$.
The larger singular value is therefore at most $\exp(-c_J q^2)$, using $1-\sigma_{\max}^2\ge|\det|^2$.
Multiply over pairs and apply Cauchy--Schwarz to the anchor probabilities.
Total variation is at least one minus root fidelity, and measurement cannot increase trace distance.
\end{proof}

\noindent This bound concerns simultaneous approximation by a single circuit with the stated light cones.
It does not exclude a fixed accuracy for individual observables, a deeper circuit whose total radius grows, or coherent quasi-local sewing in the quotient.

\subsubsection{Path dependence at a fixed opening}
Return to the two toric-code layers, now on large tori, with two separated star checks at vertices $v,w$ omitted in each layer.
Take the same loop $U_s$ as in \S\ref{sec:nolift}.
Both openings return to themselves and the spectral gap stays constant.
Write $P$ for the initial band.
Every nonidentity Pauli on one edge in a layer violates a retained check, since $v,w$ are not neighbors.
Hence
\[
        P S_e P=\tfrac12P,\qquad
        S_e=\tfrac12(1+X_e^1 X_e^2+Y_e^1 Y_e^2+Z_e^1 Z_e^2).
\]
The moving-frame connection $P U_s^\dagger\dot U_sP$ is scalar.
Kato transport therefore agrees with $U_s$ on the band up to phase.
The odd spectral-flow filter gives this same parallel transport there because the band is flat and the generator has zero band diagonal.

Let $A_v^i$ denote the omitted star in layer $i$.
The two projections $(1-A_v^i)/2$ are central in the local operation algebra at $v$.
Indeed $A_v^i P=A_w^i P$ by the product of all stars.
A map localized near $v$ commutes with the distant star at $w$ up to vanishing error, and \eqref{eq:leak} permits the substitution on both sides.
Take the separation proportional to the scale of the test.
The projections differ in norm by one on the band, witnessed by a $Z$ string joining the two omissions in just one layer.
The loop interchanges them.
An inner automorphism fixes the center.
Thus even at a single anchored opening the transport need not be naturally isomorphic to the constant transport.
A relabeling of the endpoint sectors is a genuine choice.

\step{Homotopies of paths}
Take compact insertions in a fixed infinite pattern, with the single norm-limit convention.
Suppose two paths are joined relative to their endpoints through local rules continuous together with their derivatives in the homotopy parameter, with common bounds and gaps.
For a given local input, the finite restriction approximants depend continuously on that parameter and converge uniformly by \eqref{eq:rapid}.
Approximation extends this continuity to every quasi-local input.
Distinct central projections have norm distance one, so the transport of each such projection is constant through the homotopy.
For the omitted stars above the second star recedes, but each fixed neighborhood of the first stabilizes.
Require the local rules and their path derivatives to be uniformly continuous in the homotopy parameter on these neighborhoods, uniformly in size.
The finite-radius approximants are then continuous in the sequence quotient by the uniform finite-volume bounds, and \eqref{eq:rapid} passes continuity to the limit.
The same central-projection argument obstructs a contraction of the swap in these pointed experiments.

For a finite collection of point replacements as in Corollary~\ref{cor:pointflow} there is more.
Put the Hom spaces into the blocks of one finite-dimensional linking $C^*$-algebra.
The continuous family of isomorphisms has constant permutation of its simple central blocks.
The relative automorphism is therefore inner by matrix units.
It fixes the object projections, so its implementing unitary is block diagonal by object and supplies the natural comparison.
This argument alone does not make the separate implementing unitaries compatible with changes of exterior or with stacking.

\renewcommand{\refname}{References}
\phantomsection

\end{document}